\pdfoutput=1
\documentclass[11pt]{article}
\usepackage[a4paper,margin=2.5cm]{geometry}
\usepackage[T1]{fontenc}
\usepackage{lmodern}
\usepackage{amsmath,amssymb,amsthm}
\usepackage{enumitem}
\usepackage{booktabs}
\usepackage{pgfplots}
\pgfplotsset{compat=1.18}
\usepackage[authoryear,round]{natbib}
\usepackage[colorlinks=true,linkcolor=blue,citecolor=blue,urlcolor=blue]{hyperref}

\numberwithin{equation}{section}
\newtheorem{theorem}{Theorem}[section]
\newtheorem{proposition}[theorem]{Proposition}
\newtheorem{lemma}[theorem]{Lemma}
\newtheorem{corollary}[theorem]{Corollary}
\theoremstyle{definition}
\newtheorem{definition}[theorem]{Definition}
\newtheorem{example}[theorem]{Example}
\theoremstyle{remark}
\newtheorem{remark}[theorem]{Remark}

\newcommand{\R}{\mathbb{R}}
\newcommand{\N}{\mathbb{N}}
\newcommand{\T}{\mathbb{T}}
\newcommand{\cA}{\mathcal{A}}
\newcommand{\cB}{\mathcal{B}}
\newcommand{\cD}{\mathcal{D}}
\newcommand{\cF}{\mathcal{F}}
\newcommand{\cM}{\mathcal{M}}
\newcommand{\cP}{\mathcal{P}}
\newcommand{\cQ}{\mathcal{Q}}
\newcommand{\cX}{\mathcal{X}}
\newcommand{\fB}{\mathfrak{B}}
\newcommand{\fF}{\mathfrak{F}}
\newcommand{\fG}{\mathfrak{G}}
\newcommand{\one}{\mathbf{1}}
\newcommand{\VaR}{\mathrm{VaR}}
\newcommand{\ba}{\mathrm{ba}_1}
\newcommand{\ca}{\mathrm{ca}_1}
\newcommand{\mg}{\mathrm{mg}}
\newcommand{\codim}{\operatorname{codim}}
\newcommand{\infconv}{\mathop{\square}}

\title{Choquet quantiles: minimal axioms, worst-case\\ representations and risk sharing}
\author{Hirbod Assa\\ {\normalsize University College Dublin, Ireland}}
\date{}

\begin{document}
\maketitle

\begin{abstract}
\noindent
A Choquet quantile is a Choquet integral with respect to a binary capacity. Liu, Mao and Wang characterised them by
ordinality, showed that every worst-case Value-at-Risk (VaR) is one, and that an inf-convolution of Choquet quantiles is
one or $-\infty$. We study three questions raised by their results. First, a
functional on the bounded measurable functions over any algebra is a Choquet quantile if and only if it commutes with
translations and with the clamps $X\mapsto X\vee c$ and $X\mapsto X\wedge c$; no monotonicity or continuity is assumed.
Second, with $\alpha$ the tail probability of the VaR, on a finite space the levels at which a Choquet quantile is a
worst-case VaR form an interval $(\alpha^*,1)$ or $[\alpha^*,1)$, with $\alpha^*$ and the endpoint given by linear
programmes; the least number of priors need not be monotone in $\alpha$. On general spaces, closedness from below is
necessary but not sufficient, and we give a per-set criterion for finitely additive priors. Third, the inf-convolution of
worst-case VaRs at levels $\alpha_i$ need not be one at level $\sum_i\alpha_i$, even with one prior per agent; on finite
spaces we give the exact level set, and on infinite spaces it can be a worst-case VaR at no level.
\end{abstract}

\begin{sloppypar}\noindent\textbf{Keywords:} Choquet quantile; Value-at-Risk; ambiguity; capacity; simple game;
inf-convolution; risk sharing.\end{sloppypar}

\section{Introduction}\label{sec:intro}

A regulator or a risk manager who does not trust a single probabilistic model often evaluates a loss $X$ by a
worst-case Value-at-Risk,
\[
\rho_{\cP,\alpha}(X)=\sup_{Q\in\cP}\VaR^Q_\alpha(X),\qquad \VaR^Q_\alpha(X)=\inf\{x\in\R:\ Q(X\ge x)\le\alpha\},
\]
where $\cP$ is a set of probabilities (priors) and $\alpha\in(0,1)$ is a \emph{tail probability}: $\VaR^Q_\alpha$ is the
lower (left) $(1-\alpha)$-quantile of the loss under $Q$, so a small $\alpha$ is a strict requirement and a large $\alpha$ a
lenient one. \citet*{LMW} showed that such functionals are \emph{Choquet quantiles}: Choquet integrals $I_v$ with
respect to a binary ($\{0,1\}$-valued) capacity $v$, equivalently quantiles with respect to a capacity. They
characterised Choquet quantiles by a single axiom, ordinality ($R(\varphi\circ X)=\varphi(R(X))$ for every increasing
continuous $\varphi$), proved that an inf-convolution of Choquet quantiles is again a Choquet quantile or $-\infty$, with
explicit optimal allocations, and remarked in their introduction that ``the inf-convolution of worst-case quantiles is
not necessarily a worst-case quantile''. This paper studies three questions raised by their results.

\paragraph{(Q1) Which axioms are needed?} Ordinality asks for commutation with every increasing continuous map.
\citet*[Remark~1]{LMW} note that commutation with two-piece linear maps suffices if $R$ is continuous for the
sup-norm. How small can the set of maps be made without any continuity assumption?

\paragraph{(Q2) Which Choquet quantiles are worst-case VaRs, at which levels, and with how many priors?} Every
worst-case VaR is a Choquet quantile, but not conversely \citep*[Example~2]{LMW}. Given a binary capacity $v$ and a
level $\alpha$, when is $I_v=\rho_{\cP,\alpha}$ for some set $\cP$, and how many priors does that need?

\paragraph{(Q3) Risk sharing.} For one atomless probability $P$, the inf-convolution of $\VaR^P_{\alpha_i}$ is
$\VaR^P_{\sum_i\alpha_i}$ \citep[Corollary~2]{EmbrechtsLiuWang2018}. Let the state space be finite, let
$\cP_1,\dots,\cP_n$ be finite nonempty sets of probabilities, and let $\alpha_i\in(0,1)$ with $\beta=\sum_i\alpha_i<1$. Is
the inf-convolution of the $\rho_{\cP_i,\alpha_i}$ a worst-case VaR at level $\beta$? If not, at which levels is it one?
And on general spaces, is it a worst-case VaR at some level at all?

\subsection*{Contributions}
\begin{enumerate}[leftmargin=*,label=(\arabic*)]
\item \emph{Minimal axioms} (Section~\ref{sec:axioms}). On the bounded measurable functions over any algebra, a map $R$ is
a Choquet quantile if and only if $R(X+c)=R(X)+c$, $R(X\vee c)=R(X)\vee c$ and $R(X\wedge c)=R(X)\wedge c$ for all
constants $c$ (Theorem~\ref{thm:T4}). No continuity, no monotonicity and no law invariance is assumed; each axiom is needed unless the
algebra is trivial (Proposition~\ref{prop:indep}). This gives a proof of \citet*[Theorem~1]{LMW} without continuity
arguments (Corollary~\ref{cor:T4}). We also describe the ordinal functionals that depend on $X$ only through its law
under a capacity $w$ (Theorem~\ref{thm:T5}).
\item \emph{Worst-case representations on finite spaces} (Section~\ref{sec:finite}). For each non-null set $A$ that is
minimal, let $\alpha_A$ be the least level at which a single prior gives every null set mass at most $\alpha_A$ and $A$
mass at least $\alpha_A$. The levels at which $I_v$ is a worst-case VaR form the interval $(\alpha^*,1)$ or
$[\alpha^*,1)$ with $\alpha^*=\max_A\alpha_A$ (Theorem~\ref{thm:T1a}); whether the endpoint is included is decided by
one linear programme per set (Theorem~\ref{thm:T1c}). The least number of priors needed need not increase with the
level: it can fall from $3$ to $2$, and from $4$ to $2$ at a single level (Proposition~\ref{prop:nonmono}), and it can
fall even when $v$ is a weighted majority game (Proposition~\ref{prop:cex7}). One prior just above $\alpha^*$ forces $v$
to be a weighted majority game, but not conversely, and we give an exact criterion (Proposition~\ref{prop:ii}).
\item \emph{General spaces} (Section~\ref{sec:general}). The set of admissible levels is always empty or an interval
ending at $1$ (Lemma~\ref{lem:upset}). Closedness from below of the null sets, the condition under which \citet*{LMW}
prove existence of optimal allocations, is necessary for a countably additive representation but not sufficient: the
meagre sets of $[0,1]$ give a coherent Choquet quantile that is closed from below and is a worst-case VaR at no level
(Proposition~\ref{prop:meagre}). For finitely additive priors we give a criterion, per non-null set, for
representability at a given level, and two examples showing that the uniform and the positive-margin readings of this
criterion are wrong (Theorem~\ref{thm:fa}).
\item \emph{Risk sharing} (Section~\ref{sec:sharing}). The answer to the level question in (Q3) is no, already on three
states with one prior per agent (Example~\ref{ex:3pt}). On finite spaces we give the exact level set
(Corollary~\ref{cor:levels}); its left end can exceed $\beta$ by almost $1$ with two agents (Example~\ref{ex:cycle}), and
failures also occur with a common single prior (Example~\ref{ex:common9}); we give positive cases
(Section~\ref{sec:positive}). On finite spaces a finite-valued inf-convolution of worst-case VaRs is always a worst-case
VaR at some level; on infinite spaces it need not be (Propositions~\ref{prop:rotation} and~\ref{prop:countable}). With
finitely many countably additive priors per agent, the null family of the inf-convolution is closed from below
(Proposition~\ref{prop:closed}), which proves a remark of \citet*{LMW}.
\end{enumerate}

\paragraph{Interpretation.} In risk-sharing terms, $\beta=\sum_i\alpha_i$ is the level at which, for a single atomless
model, the pooled capital requirement is again a VaR. When the agents use worst-case VaRs, the pooled requirement is
still a Choquet quantile, but describing it as a worst-case VaR over some set of scenarios may require a more lenient
tail probability $\alpha^*>\beta$; in such cases, at the natural level $\beta$ no set of scenarios reproduces it. A regulator who wants
the merged entity to be assessed by a worst-case VaR at a level of the same strictness as the members' levels therefore
cannot always have one: the pooled requirement is then not of the regulatory form at that level, although it remains a
Choquet quantile.

\subsection*{Relation to the literature}

\emph{Choquet quantiles and their axioms.} Our starting point is \citet*{LMW}; we use their Proposition~3 (a worst-case
quantile is the Choquet quantile of the upper envelope), Theorem~1 and Theorem~2 (inf-convolution) throughout. Choquet
quantiles go back to \citet{Chambers2005,Chambers2007}, who characterised them on the bounded measurable functions of a
measurable space by ordinality for strictly increasing continuous maps together with monotonicity. For a fixed atomless
probability, \citet{FadinaLiuWang2023} showed that law-based ordinal functionals are exactly the left and right
quantiles; Theorem~\ref{thm:T5} contains their result for bounded random variables (as \citet*[Remark~1]{LMW} note for
their Theorem~1). For real variables, Sugeno integrals for $\{0,1\}$-valued capacities are exactly the nondecreasing
functionals that commute with maxima and minima with constants \citep{Marichal2000,CouceiroMarichal2009}; on completely
distributive lattices and arbitrary index sets this is \citet[Theorem~10]{CardinCouceiro2010}, who also show that on a
complete chain monotonicity follows from invariance under all continuous maps. Order-invariant functions are lattice
polynomials only under monotonicity or continuity \citep[Proposition~4.1]{MarichalMesiar2009}. The clamp axioms of
Theorem~\ref{thm:T4} are exactly the $\vee$- and $\wedge$-homogeneity of this literature; Theorem~\ref{thm:T4} replaces
monotonicity and ordinality by translation invariance, and monotonicity becomes an output. In the Sugeno literature
monotonicity is also an output once one homogeneity condition is strengthened to comonotonic maxitivity
\citep[Theorem~17]{ChateauneufGrabischRico2008}. For functionals of distributions, the clamps are the point-mass case of
the max- and min-stability of \citet{ChambersMiller2023} and \citet{ChambersMillerWangWu2025}, who combine them with
translation equivariance or semicontinuity and obtain adjusted quantiles and (transforms of) Lambda-quantiles
(Remark~\ref{rem:sugeno}). It complements these results
rather than strengthening them (Remark~\ref{rem:sugeno}). Quantiles of Lambda type under ambiguity, their capacity
representations and their inf-convolutions are studied by \citet{LiuSchied2025}; they do not address whether the resulting
capacity is an upper envelope of probabilities at a prescribed level, which is the question of
Sections~\ref{sec:finite}--\ref{sec:sharing}. Axiomatisations of quantile-type risk measures relative to a vector of
factors are studied in \citet{AssaLiuFactor}.

\emph{Simple games.} On a finite space a null family is the family of losing coalitions of a simple game, and $I_v$ is a
worst-case VaR with one prior if and only if the game is a weighted majority game; weightedness is characterised by trade
robustness \citep{TaylorZwicker1992,TaylorZwicker1999}. Every simple game is a union of finitely many weighted games with
free quotas; the least number is its codimension \citep{FreixasMarciniak2010,KurzMolineroOlsenSerna2016}. The number of
priors $k(v,\alpha)$ of Section~\ref{sec:priors} is the analogue in which all weighted games share the quota $\alpha$
and weights sum to one (Proposition~\ref{prop:i}(c)). For one prior, the set of normalised realisations of a weighted
game is a convex polytope \citep{MasonParsley2016}. The critical threshold value of
\citet{GvozdevaHemaspaandraSlinko2013} and \citet{FreixasKurz2011} is a different parameter (a ratio for one weight
vector) and is not $\alpha^*$. The duality behind $\alpha_A$ is of Bondareva--Shapley type (Remark~\ref{rem:core}).

\emph{Finitely additive priors.} The identity behind Theorem~\ref{thm:fa}, with its attainment and its dual form, is the
natural extension of the upper-probability assessment ``$Q(B)\le\alpha$ for every null set $B$'' in the sense of
\citet[Chapter~3]{Walley1991} (see also \citealp{DeCoomanTroffaesMiranda2008}); it also follows from Theorem~2 and
display~(7) of \citet{Cassese2019}, whose Theorem~2 is a version of Kelley's theorem \citep{Kelley1959}. Non-emptiness
of the set of dominated priors is the Bondareva--Shapley balancedness condition for finitely additive cores
\citep{Schmeidler1967,Kannai1969,BartlPinter2022}. What we add is that representability at level $\alpha$ means that this
envelope strictly exceeds $\alpha$ off the null family, the resulting per-set criterion, and the examples. The fact that
every Borel probability on $[0,1]$ is carried by a meagre set (Lemma~\ref{lem:classical}) is classical
\citep{Oxtoby1980}.

\emph{Risk sharing.} Inf-convolutions of quantiles were computed by \citet{EmbrechtsLiuWang2018} for one probability and
by \citet{EmbrechtsLiuMaoWang2020} for heterogeneous beliefs; \citet{LiuMaoWangWei2022} treat tail risk measures and model
uncertainty. For likelihood-ratio ambiguity sets the inf-convolution reduces to a problem without ambiguity
\citep[Corollary~2]{LiuMaoWangWei2022}; \citet[Propositions~7 and~10(ii)]{LiuSchied2025} extend this to two-sided
likelihood-ratio sets and heterogeneous reference measures. The only point we add there is the representation at level
$\sum_i\alpha_i$ (Proposition~\ref{S-prop:LR} in the online supplement).

\emph{Scope of the novelty claims.} The formula for $\alpha^*$ and its endpoint criterion, the non-monotonicity of
$k(v,\alpha)$, the per-set form of the finitely additive criterion, the answer to (Q3) and the examples of
Section~\ref{sec:infinite_sharing} were not found in the literature we read. Some sources could not be consulted:
\citet{Chambers2007,Chambers2009}, \citet{Marichal2000}, \citet{TaylorZwicker1992,TaylorZwicker1999},
\citet{FreixasMarciniak2010}, \citet{Kelley1959}, \citet{Walley1991}, \citet{Schmeidler1967}, \citet{Kannai1969},
\citet{Ovchinnikov1998}, \citet{EmbrechtsLiuWang2018}, \citet{Schmeidler1986},
\citet{Denneberg1994}, \citet{Walters1982}, \citet{Schrijver1986} and \citet{Oxtoby1980}. Statements about them are taken from the secondary sources cited next to them.

\emph{Computer-assisted parts.} Some statements, all labelled, rest on exact rational linear programming or on
exhaustive enumeration. Appendix~\ref{app:comp} describes the certificates; the full counts are in the online
supplement. No statement in the paper depends on floating-point arithmetic.

\paragraph{Organisation.} Section~\ref{sec:setting} fixes notation. Sections~\ref{sec:axioms}--\ref{sec:sharing} contain
the results; Section~\ref{sec:conclusion} lists open questions. Proofs are in Appendix~\ref{app:proofs}. An online
supplement contains secondary results (levels near one, further examples, likelihood-ratio sets) and the details of the
computations; its items are numbered S1.1, S1.2, and so on.
\section{Setting and notation}\label{sec:setting}

This section fixes the conventions, which are those of \citet*{LMW}, and states two reduction lemmas used throughout.
``Increasing'' and ``decreasing'' are meant in the non-strict sense, $a\vee b=\max(a,b)$, $a\wedge b=\min(a,b)$, and
$[m]=\{1,\dots,m\}$.

\subsection{Capacities and Choquet quantiles}

Let $(\Omega,\cF)$ be a measurable space and $\cX$ the set of bounded $\cF$-measurable functions $X:\Omega\to\R$. A
\emph{capacity} is an increasing set function $w:\cF\to\R$ with $w(\emptyset)=0$ and $w(\Omega)=1$; it is \emph{binary}
if it takes values in $\{0,1\}$. A \emph{probability} is a countably additive capacity. The Choquet integral of $X\in\cX$
with respect to a capacity $w$ is
\[
\int X\,dw=\int_{-\infty}^0\big(w(X\ge x)-1\big)\,dx+\int_0^\infty w(X\ge x)\,dx ,
\]
and $I_w(X)=\int X\,dw$. A \emph{Choquet quantile} is a map $I_v$ with $v$ a binary capacity
\citep*[Definition~2(i)]{LMW}. For a capacity $w$, the left and right Choquet quantiles at the \emph{quantile level} $p$
are
\begin{equation}\label{eq:Qw}
\begin{aligned}
Q^w_p(X)&=\inf\{x\in\R:w(X\ge x)\le 1-p\},&&p\in(0,1],\\
\overline Q^w_p(X)&=\inf\{x\in\R:w(X\ge x)<1-p\},&&p\in[0,1).
\end{aligned}
\end{equation}
Following \citet*{LMW}, $\VaR^w_\alpha=Q^w_{1-\alpha}$, the left (lower) Choquet quantile at level $1-\alpha$. For a
probability $Q$ and $\alpha\in(0,1)$ this is
\begin{equation}\label{eq:VaR}
\VaR^Q_\alpha(X)=\inf\{x\in\R:\ Q(X\ge x)\le\alpha\}.
\end{equation}
\emph{Convention.} Throughout, $\alpha$ denotes a \emph{tail probability} (the VaR level) and $p=1-\alpha$ the
corresponding quantile level; $p$ is used only for $Q^w_p$ and $\overline Q^w_p$ (Section~\ref{sec:T5}). A smaller
$\alpha$ is a stricter requirement.

The \emph{null set} of a binary capacity $v$ is $C_v=\{A\in\cF:v(A)=0\}$ \citep*{LMW}; then
$I_v(X)=\inf\{x:\{X\ge x\}\in C_v\}=\inf\{x:\{X>x\}\in C_v\}$. When $\cA$ is an algebra of subsets of $\Omega$, a function
$X$ is \emph{$\cA$-measurable} if $\{X>x\}\in\cA$ and $\{X\ge x\}\in\cA$ for all $x\in\R$ \citep*[footnote~2]{LMW};
$\cX_\cA$ denotes the bounded $\cA$-measurable functions, and capacities and Choquet quantiles on $\cX_\cA$ are defined as
above with $\cA$ in place of $\cF$.

\subsection{Null families}

A \emph{null family} is a family $\cD\subseteq\cF$ (or $\subseteq\cA$) that is a \emph{downset} ($B'\subseteq B\in\cD$
and $B'\in\cF$ imply $B'\in\cD$), contains $\emptyset$, and does not contain $\Omega$. The null families are exactly the
null sets $C_v$ of binary capacities, with $v=1-\one_{\cD}$. We write
\[
I_\cD(X)=\inf\{x\in\R:\ \{X\ge x\}\in\cD\},
\]
so that $I_{C_v}=I_v$. In Section~\ref{sec:sharing} we also meet downsets $\cD$ that contain $\Omega$; for them
$I_\cD\equiv-\infty$, the convention of \citet*[Section~4.2]{LMW}.

\begin{lemma}[basic facts]\label{lem:basic}
Let $\cD$ be a null family on an algebra $\cA$ and $X\in\cX_\cA$.
\begin{enumerate}[label=(\alph*),nosep]
\item $S_X=\{x:\{X\ge x\}\in\cD\}$ is an up-set of $\R$ that contains $(\sup X,\infty)$ and not $\inf X$. Hence
$I_\cD(X)=\inf S_X\in[\inf X,\sup X]$, every $x>I_\cD(X)$ lies in $S_X$, and no $x<I_\cD(X)$ does.
\item $I_\cD(X)=\inf\{x:\{X>x\}\in\cD\}=\int X\,dv=Q^v_p(X)=\overline Q^v_{p'}(X)$ for $v=1-\one_\cD$, every
$p\in(0,1]$ and every $p'\in[0,1)$.
\item $I_\cD(\one_A)=0$ if $A\in\cD$ and $I_\cD(\one_A)=1$ if $A\in\cA\setminus\cD$. In particular $I_\cD=I_{\cD'}$
implies $\cD=\cD'$.
\end{enumerate}
\end{lemma}

\subsection{Worst-case VaR and the level set}

A \emph{finitely additive probability} on $\cF$ is a map $Q:\cF\to[0,1]$ with $Q(\Omega)=1$ and $Q(A\cup B)=Q(A)+Q(B)$
for disjoint $A,B$. We write $\ba(\cF)$ for the set of these and $\ca(\cF)$ for the countably additive ones.
Formula~\eqref{eq:VaR} defines $\VaR^Q_\alpha$ for every $Q\in\ba(\cF)$. For a nonempty $\cP\subseteq\ba(\cF)$ and
$\alpha\in(0,1)$ put
\[
\rho_{\cP,\alpha}=\sup_{Q\in\cP}\VaR^Q_\alpha,\qquad
\cD_\alpha(\cP)=\{A\in\cF:\ Q(A)\le\alpha\ \text{for all }Q\in\cP\};
\]
$\cD_\alpha(\cP)$ is a null family. For a null family $\cD$ and a class $\cQ\in\{\ca(\cF),\ba(\cF)\}$ let
\[
\cP^{\cQ}_\alpha(\cD)=\{Q\in\cQ:\ Q(B)\le\alpha\ \text{for all }B\in\cD\}.
\]
$I_\cD$ is \emph{$\cQ$-representable at level $\alpha$} if $I_\cD=\rho_{\cP,\alpha}$ on $\cX$ for some nonempty
$\cP\subseteq\cQ$. Following \citet*{LMW}, for whom probabilities are countably additive, ``$I_\cD$ is a
\emph{worst-case VaR at level $\alpha$}'' means $\ca(\cF)$-representable at level $\alpha$. The \emph{level sets} are
\begin{align*}
\Lambda(\cD)&=\{\alpha\in(0,1):\ I_\cD\text{ is a worst-case VaR at level }\alpha\},\\
\Lambda^{\ba}(\cD)&=\{\alpha\in(0,1):\ I_\cD\text{ is }\ba(\cF)\text{-representable at level }\alpha\},
\end{align*}
and $\Lambda(v)=\Lambda(C_v)$.

\begin{lemma}[reduction]\label{lem:reduction}
Let $\alpha\in(0,1)$.
\begin{enumerate}[label=(\alph*),nosep]
\item For every nonempty $\cP\subseteq\ba(\cF)$, $\rho_{\cP,\alpha}=I_{\cD_\alpha(\cP)}$ on $\cX$.
\item $I_\cD$ is $\cQ$-representable at level $\alpha$ if and only if for every $A\in\cF\setminus\cD$ there is
$Q\in\cP^{\cQ}_\alpha(\cD)$ with $Q(A)>\alpha$. In that case $\cP^{\cQ}_\alpha(\cD)$ represents $I_\cD$ and is the
largest representing subset of $\cQ$.
\end{enumerate}
\end{lemma}

For countably additive $\cP$, part (a) is \citet*[Proposition~3]{LMW} combined with the correspondence
$v=\one\{w>1-p\}$ stated after their Proposition~1; the proof in Appendix~\ref{app:proofs} uses only finite additivity.
Mixing with a point mass shows that the level sets are intervals ending at $1$ on every measurable space.

\begin{lemma}[up-closure]\label{lem:upset}
Let $(\Omega,\cF)$ be any measurable space, $\cD$ a null family and $\cQ\in\{\ca(\cF),\ba(\cF)\}$ (if $\cF$ is only an
algebra, take $\cQ=\ba(\cF)$).
If $I_\cD$ is $\cQ$-representable at level $\alpha\in(0,1)$, then it is $\cQ$-representable at every level
$\alpha'\in(\alpha,1)$. Consequently $\Lambda(\cD)$ and $\Lambda^{\ba}(\cD)$ are each $\emptyset$, $(a,1)$ or $[a,1)$ for
some $a\in[0,1)$.
\end{lemma}

\subsection{Finite spaces}\label{sec:finitenotation}

In Sections~\ref{sec:finite} and~\ref{sec:finite_sharing}, $\Omega=[m]$ and $\cF=2^\Omega$. A probability is then a
vector $Q\in\R^\Omega_{\ge0}$ with $\sum_\omega Q(\omega)=1$, and $Q(S)=\sum_{\omega\in S}Q(\omega)$; finitely and
countably additive probabilities coincide, and we write $\cP_\alpha(\cD)$ for $\cP^{\ca}_\alpha(\cD)=\cP^{\ba}_\alpha(\cD)$.
Sets are written by listing their elements, e.g.\ $245=\{2,4,5\}$. For a null family $\cD$:
\begin{itemize}[nosep]
\item $\cM=\cM(\cD)$ is the family of \emph{minimal non-null sets}: $A\notin\cD$ with $A\setminus\{\omega\}\in\cD$ for all
$\omega\in A$;
\item $\cB=\cB(\cD)$ is the family of \emph{maximal null sets};
\item $\cD$ is \emph{covering} if every state lies in some null set, i.e.\ $\bigcup_{B\in\cB}B=\Omega$.
\end{itemize}
Every $S\notin\cD$ contains some $A\in\cM$, every $B\in\cD$ lies in some element of $\cB$, $\cM\ne\emptyset$, and
$|A\cap B|\le|A|-1$ for $A\in\cM$, $B\in\cD$. A set is null if and only if it contains no member of $\cM$, so we specify
examples by listing $\cM$. By Lemma~\ref{lem:reduction}, a nonempty set $\cP$ of probabilities represents $I_\cD$ at
level $\alpha$ if and only if
\begin{enumerate}[label=(R\arabic*),nosep]
\item $Q(B)\le\alpha$ for all $Q\in\cP$ and $B\in\cB$, and
\item for every $A\in\cM$ some $Q\in\cP$ has $Q(A)>\alpha$.
\end{enumerate}
\section{Minimal axioms}\label{sec:axioms}

This section answers (Q1): it identifies a small set of commutation axioms that characterise Choquet quantiles, the
class to which all worst-case VaRs belong. Sections~\ref{sec:finite}--\ref{sec:sharing} then ask which Choquet quantiles
are worst-case VaRs.

\subsection{Translation and two clamps}

Throughout this subsection $\cA$ is an algebra on a nonempty set $\Omega$. For $X\in\cX_\cA$ and $c\in\R$, the
functions $X+c$, $X\vee c$ and $X\wedge c$ are taken pointwise; they lie in $\cX_\cA$. We consider three axioms for a
map $R:\cX_\cA\to\R$: for all $X\in\cX_\cA$ and $c\in\R$,
\[
\text{(T)}\ \ R(X+c)=R(X)+c,\qquad
\text{(M$^+$)}\ \ R(X\vee c)=R(X)\vee c,\qquad
\text{(M$^-$)}\ \ R(X\wedge c)=R(X)\wedge c .
\]

\begin{theorem}\label{thm:T4}
Let $\cA$ be any algebra on $\Omega$ and $R:\cX_\cA\to\R$ any map. Then $R$ is a Choquet quantile if and only if $R$
satisfies \textup{(T)}, \textup{(M$^+$)} and \textup{(M$^-$)}. In that case $R=I_v$ with $v(A)=R(\one_A)$, $A\in\cA$.
No continuity and no monotonicity of $R$ is assumed.
\end{theorem}

The proof (Appendix~\ref{app:T4}) has four steps. The clamps give $R(c)=c$ and $\inf X\le R(X)\le\sup X$. For a
two-valued function $d\one_A$, the clamps at levels $c\in(0,d)$ and translation force $R(d\one_A)\in\{0,d\}$, with
$R(d\one_A)/d$ independent of $d$; this defines $v(A)=R(\one_A)$. The function $\one_A+\one_B$ for $A\subseteq B$ shows
that $v$ is increasing. Finally, if $R(X)\ne I_v(X)$, clamping $X$ between two levels on the same side of $I_v(X)$ and
replacing it by an increasing transform with a jump produces a two-valued function on which the two clamps give
incompatible values. Only the two-valued case is used, so no induction over simple functions and no approximation is
needed.

\begin{proposition}[independence]\label{prop:indep}
Let $\cA\ne\{\emptyset,\Omega\}$. Define on $\cX_\cA$
\[
R_T(X)=(\inf X\vee0)\wedge\sup X,\quad R_{M^+}(X)=(\inf X+1)\wedge\sup X,\quad R_{M^-}(X)=(\sup X-1)\vee\inf X .
\]
Then $R_T$ satisfies \textup{(M$^+$)} and \textup{(M$^-$)} but not \textup{(T)}; $R_{M^+}$ satisfies \textup{(T)} and
\textup{(M$^-$)} but not \textup{(M$^+$)}; $R_{M^-}$ satisfies \textup{(T)} and \textup{(M$^+$)} but not
\textup{(M$^-$)}. None of them is a Choquet quantile. All three are nondecreasing and $1$-Lipschitz for the sup-norm, so
each axiom remains necessary when monotonicity and continuity are added.
\end{proposition}

\begin{remark}[the trivial algebra]\label{rem:trivial}
If $\cA=\{\emptyset,\Omega\}$, then $\cX_\cA$ consists of the constants, and any two of the three axioms force
$R(c)=c$, which is the unique Choquet quantile on constants; one axiom alone does not: $R(c)=c+1$ satisfies (T), $R(c)=c\vee5$ satisfies (M$^+$) and $R(c)=c\wedge5$
satisfies (M$^-$). Hence \emph{each axiom is needed whenever $\cA\ne\{\emptyset,\Omega\}$; on $\{\emptyset,\Omega\}$ any two of
them characterise $R(c)=c$.}
\end{remark}

\begin{corollary}\label{cor:T4}
\begin{enumerate}[label=(\alph*),nosep]
\item Every $R$ satisfying \textup{(T)}, \textup{(M$^+$)} and \textup{(M$^-$)} is ordinal, monotone, positively
homogeneous and comonotonic additive.
\item \citet*[Theorem~1]{LMW}: for $R:\cX_\cA\to\R$, $R$ is ordinal if and only if $R$ is a Choquet quantile. Indeed,
$x\mapsto x+c$, $x\mapsto x\vee c$ and $x\mapsto x\wedge c$ are increasing and continuous, so an ordinal $R$ satisfies
the three axioms, and Theorem~\ref{thm:T4} applies; the converse is part (a). This route uses neither Denneberg's lemma,
nor Schmeidler's representation theorem, nor any continuity argument (compare the proof sketch after Theorem~1 in
\citealp*{LMW}).
\item \citet*[Remark~1]{LMW}, and \citet[Proposition~3]{FadinaLiuWang2023} for law-based maps under an atomless
probability, observe that commutation with translations and with the two-piece linear maps $x\mapsto ax^+-bx^-$
($a,b\ge0$) suffices if $R$ is sup-norm continuous. Up to translation, $x\vee c$ and $x\wedge c$ are the cases
$(a,b)=(1,0)$ and $(0,1)$, so Theorem~\ref{thm:T4} uses a subfamily of these maps and no continuity.
\end{enumerate}
\end{corollary}

\begin{remark}[relation to Sugeno integrals and to ordinality]\label{rem:sugeno}
For a fuzzy measure $\mu$ on $[n]$ (increasing, $\mu(\emptyset)=0_L$, $\mu([n])=1_L$) with values in a bounded
distributive lattice $L$, the Sugeno integral is $S_\mu(x)=\bigvee_{I\subseteq[n]}\big(\mu(I)\wedge\bigwedge_{i\in I}x_i\big)$.
If $\mu$ is $\{0_L,1_L\}$-valued, $S_\mu(x)=\bigvee_{\mu(I)=1_L}\bigwedge_{i\in I}x_i$, the Choquet quantile with null
family $\{I:\mu(I)=0_L\}$. The Sugeno integrals are exactly the nondecreasing functions that are $\wedge$-homogeneous
($f(x\wedge c)=f(x)\wedge c$) and $\vee$-homogeneous ($f(x\vee c)=f(x)\vee c$): \citet[Theorem~4.2]{Marichal2000} for real
variables, \citet[Corollary~23]{CouceiroMarichal2009} on bounded distributive lattices, and
\citet[Theorem~10]{CardinCouceiro2010} on completely distributive lattices with an arbitrary index set; for
$\{0,1\}$-valued capacities these are the term functionals. Monotonicity cannot be dropped from this characterisation by monotonicity and the two homogeneities: on the two-element
chain every $f$ with $f(0)=0$, $f(1)=1$ is homogeneous \citep[Remark~20(iii)]{CouceiroMarichal2009}, so non-monotone
examples are immediate, and \citet{CardinCouceiro2010} give a homogeneous, non-monotone functional on a three-element
chain. Monotonicity can be dropped if one of the two homogeneity conditions is strengthened to comonotonic maxitivity:
\citet[Theorem~17]{ChateauneufGrabischRico2008} characterise Sugeno integrals of functions on an arbitrary set by
normalisation, comonotonic max- and min-stability and continuity from below, and \citet[Theorem~2]{CouceiroEtAl2019}
do so on a finite chain by comonotonic maxitivity, $\wedge$-homogeneity and $I(1)=1$, without assuming monotonicity.
Theorem~\ref{thm:T4} keeps both homogeneity conditions in their weak form, with constants only, and uses (T) instead.
On the other side, \citet{Chambers2005,Chambers2007} characterise Choquet quantiles on bounded measurable
functions by ordinality for strictly increasing continuous maps \emph{and} monotonicity; on a complete chain, invariance
under all continuous maps already gives monotonicity \citep[Proposition~8, Corollary~9]{CardinCouceiro2010}; and
order-invariant functions of $n$ real variables are lattice polynomials only under monotonicity or continuity
\citep[Propositions~4.1 and~4.4]{MarichalMesiar2009}, citing \citet{Ovchinnikov1998}. For functionals of distributions, join separability $\rho(F\vee G)=\rho(F)\vee\rho(G)$
with respect to first-order stochastic dominance, translation equivariance and lower semicontinuity characterise the
maximal adjusted quantiles $\sup_\alpha(q_\alpha(F)-c(\alpha))$ \citep[Theorem~2]{ChambersMiller2023}, with a dual result
for meet separability (their Theorem~3); max- and min-stability, nondegeneracy and lower semicontinuity characterise
strictly increasing transforms of Lambda-quantiles, which are not translation invariant in general
\citep[Theorem~2]{ChambersMillerWangWu2025}; see also the locality axiom of \citet[Theorem~13]{BelliniPeri2022}. Taking
$G$ a point mass, max- and min-stability become (M$^+$) and (M$^-$) for law-based maps. These results require stability
for all pairs, which implies monotonicity, together with semicontinuity; Theorem~\ref{thm:T4} uses constants only, no
continuity and no law invariance. Theorem~\ref{thm:T4} complements
these results:
\begin{enumerate}[label=(\roman*),nosep]
\item translation invariance (T), which has no lattice analogue, replaces both monotonicity and full ordinality (in the lattice setting monotonicity can instead be traded for
comonotonic maxitivity, as above), and
monotonicity becomes a consequence (Corollary~\ref{cor:T4}(a)); the axioms (T) and (M$^\pm$) are not invariance under all
increasing bijections, so the order-invariance results do not apply;
\item with real values, monotonicity and the two clamps do not give Choquet quantiles: $R_T$ of
Proposition~\ref{prop:indep} is monotone and satisfies (M$^\pm$); on $\Omega=\{1,2\}$ it equals $\mathrm{med}(x_1,x_2,0)$,
the Sugeno integral on the extended chain $[-\infty,\infty]$ for the fuzzy measure with $\mu(\{1\})=\mu(\{2\})=0$, a value
strictly between $0_L=-\infty$ and $1_L=+\infty$; so (T) also forces the fuzzy measure to be binary;
\item Theorem~\ref{thm:T4} holds for bounded functions measurable for any algebra on any set, with real constants and no
continuity.
\end{enumerate}
Theorem~\ref{thm:T4} does not imply the Sugeno characterisations, which cover all fuzzy measures, and we do not know a
short derivation of it from them. Its proof is elementary; its interest lies in the axiom set.
\end{remark}

\subsection{Ordinality relative to a capacity law}\label{sec:T5}

This subsection asks which ordinal functionals depend on $X$ only through its law under a capacity. It is not used
later.

In this subsection $w$ is a capacity on an algebra $\cA$. A map $R:\cX_\cA\to\R$ is \emph{ordinal} if
$R(\varphi\circ X)=\varphi(R(X))$ for all $X\in\cX_\cA$ and all increasing continuous $\varphi:\R\to\R$. Two functions
$X,Y\in\cX_\cA$ have the \emph{same $w$-law} if $w(X\ge x)=w(Y\ge x)$ for all $x\in\R$, and $R$ is
\emph{$w$-law-based} if $R(X)=R(Y)$ whenever $X$ and $Y$ have the same $w$-law.

\begin{definition}[nested-value order]
Let $V=w(\cA)=\{w(A):A\in\cA\}\subseteq[0,1]$. For $a,b\in V$ write $a\to b$ if there are $A\subseteq B$ in $\cA$ with
$w(A)=a$ and $w(B)=b$. The \emph{nested-value order} $\preceq$ on $V$ is the transitive closure of $\to$: $a\preceq b$ if
there are $a=c_0\to c_1\to\dots\to c_k=b$ in $V$ for some $k\ge0$. A set $U\subseteq V$ is a \emph{$\preceq$-upset} if
$a\in U$ and $a\preceq b$ imply $b\in U$.
\end{definition}

The relation $\preceq$ is a partial order on $V$ contained in $\le$, with $0\preceq a\preceq1$ for all $a\in V$; it is
total if and only if it equals $\le$ on $V$ (Lemma~\ref{lem:order}).

\begin{theorem}\label{thm:T5}
Let $w$ be a capacity on an algebra $\cA$.
\begin{enumerate}[label=(\alph*),nosep]
\item The ordinal, $w$-law-based maps $R:\cX_\cA\to\R$ are exactly the maps $I_{\one_U\circ w}$, where $U$ ranges over
the $\preceq$-upsets of $V$ with $1\in U$ and $0\notin U$; distinct $U$ give distinct maps.
\item The following are equivalent: (1) every ordinal, $w$-law-based $R$ is a left or right Choquet quantile of $w$
(one of $Q^w_p$, $p\in(0,1]$, or $\overline Q^w_p$, $p\in[0,1)$); (2) the nested-value order on $V$
is total.
\end{enumerate}
Both statements remain true if ``ordinal'' is replaced by \textup{(T)}$+$\textup{(M$^+$)}$+$\textup{(M$^-$)}, and if the
$w$-law is defined through $w(X>x)$ instead of $w(X\ge x)$.
\end{theorem}

\begin{remark}[the transitive closure is needed]\label{rem:closure}
Totality of the direct relation $\to$ is sufficient but not necessary for (1). On $\Omega=\{0,1,2\}$ let
$w(\{0\})=0$, $w(\{1\})=w(\{0,1\})=\tfrac14$, $w(\{2\})=w(\{1,2\})=\tfrac12$ and $w(\{0,2\})=\tfrac34$. The sets of value
$\tfrac14$ are $\{1\},\{0,1\}$ and the only set of value $\tfrac34$ is $\{0,2\}$, so $\tfrac14\not\to\tfrac34$; but
$\tfrac14\to\tfrac12\to\tfrac34$ via $\{1\}\subseteq\{1,2\}$ and $\{2\}\subseteq\{0,2\}$, so $\preceq$ is total and (1)
holds. For a probability with atoms the same phenomenon occurs: for $P=(\tfrac12,\tfrac14,\tfrac18,\tfrac18)$ on four
points, $\tfrac14\not\to\tfrac58$, yet every pair of consecutive values in $V=\{0,\tfrac18,\dots,1\}$ is directly nested
($\emptyset\subseteq\{3\}\subseteq\{3,4\}$, $\{2\}\subseteq\{2,3\}\subseteq\{2,3,4\}$, $\{1\}\subseteq\{1,3\}\subseteq\{1,3,4\}$,
$\{1,2\}\subseteq\{1,2,3\}\subseteq\Omega$), so $\preceq$ is total and every ordinal $P$-law-based functional is a left or
right $P$-quantile.
\end{remark}

\begin{definition}
A capacity $w$ is \emph{chain-connected} if for every $B\in\cA$ and every $t\in[0,w(B)]$ there is $A\in\cA$ with
$A\subseteq B$ and $w(A)=t$; it is \emph{range-chain-connected} if the same holds for every $t\in V$ with $t\le w(B)$.
\end{definition}

Chain-connected capacities are range-chain-connected, and range-chain-connectedness gives $a\to b$ for all $a\le b$ in
$V$, hence totality of $\preceq$. So by Theorem~\ref{thm:T5}, for chain-connected (indeed range-chain-connected) $w$,
every ordinal $w$-law-based functional is a left or right Choquet quantile of $w$.

\begin{proposition}[examples]\label{prop:T5examples}
In (a) and (b), $\cF$ is a $\sigma$-algebra and probabilities are countably additive.
\begin{enumerate}[label=(\alph*),nosep]
\item $w=g\circ P$ with $P$ an atomless probability and $g:[0,1]\to[0,1]$ increasing with $g(0)=0$, $g(1)=1$ is
range-chain-connected, and chain-connected if $g$ is continuous.
\item $w=\Phi(P_1,\dots,P_n)$ with $P_1,\dots,P_n$ atomless probabilities and $\Phi:[0,1]^n\to[0,1]$ continuous,
increasing in each coordinate, $\Phi(0)=0$, $\Phi(1,\dots,1)=1$, is chain-connected. This includes $\max_iP_i$,
$\min_iP_i$, mixtures $\sum_i\lambda_iP_i$, and $g\circ\max_iP_i$ with $g$ continuous.
\item On a finite $\Omega$ with $\cA=2^\Omega$, $w(A)=g(|A|)$ with $g$ increasing, $g(0)=0$, $g(|\Omega|)=1$ is
range-chain-connected (but never chain-connected).
\end{enumerate}
In all three cases $\preceq$ is total. Non-examples: the probabilities $(\tfrac12,\tfrac3{10},\tfrac15)$ and
$(\tfrac12,\tfrac13,\tfrac16)$ on three points, and the capacity on $\{1,2,3\}$ with $w(\{1\})=\tfrac3{10}$,
$w(\{2\})=w(\{3\})=\tfrac12$ and $w=\tfrac35$ on all pairs. For $P=(\tfrac12,\tfrac3{10},\tfrac15)$, the functional
$X\mapsto X(1)\vee X(3)$ is ordinal and $P$-law-based but is not a left or right $P$-quantile.
\end{proposition}

\begin{remark}[relation to known results]
For $w=P$ an atomless probability, $V=[0,1]$ and $\preceq$ is total (Proposition~\ref{prop:T5examples}(a) with
$g=\mathrm{id}$), so Theorem~\ref{thm:T5} gives \citet[Theorem~1]{FadinaLiuWang2023} for bounded random variables; as
\citet*[Remark~1]{LMW} note, their Theorem~1 already implies this. For a continuous capacity $w$ whose laws are rich
enough, a sufficiency statement could also be assembled from \citet[Theorem~2]{FadinaLiuWang2023} and the push-forward
identity in \citet{VanOostenWang2025}; that route needs continuity of $w$ and does not give necessity. Once
\citet*[Theorem~1]{LMW} is available, Theorem~\ref{thm:T5} is a short order-theoretic consequence; the necessity of
totality and the description in part (a) were not found in the literature we read.
\end{remark}
\section{Worst-case representations on finite spaces}\label{sec:finite}

This section answers (Q2) on a finite state space: at which levels a given Choquet quantile is a worst-case VaR, when the
left end of this set of levels is attained, and how many priors are needed. Throughout, $\Omega=[m]$, $\cF=2^\Omega$, $v$
is a binary capacity with null family $\cD=C_v$, and $\cM=\cM(\cD)$, $\cB=\cB(\cD)$ are as in
Section~\ref{sec:finitenotation}.

\subsection{The levels}\label{sec:levels_finite}

A probability $Q$ \emph{certifies} $A\in\cM$ at level $a\in[0,1)$ if $Q(B)\le a$ for all $B\in\cD$ and $Q(A)>a$. For
$A\in\cM$ let
\begin{equation}\label{eq:alphaA}
\alpha_A=\min\{a:\ \exists\,Q\text{ probability with }Q(B)\le a\ (B\in\cD),\ Q(A)\ge a\},
\qquad \alpha^*(v)=\max_{A\in\cM}\alpha_A .
\end{equation}
So $\alpha_A$ is the least level at which a single prior gives $A$ at least as much mass as any null set, and each
$\alpha_A$ is a linear programme. By Lemma~\ref{lem:reduction}, $\alpha\in\Lambda(v)$ if and only if every $A\in\cM$ is
certified at level $\alpha$.

\begin{theorem}\label{thm:T1a}
Let $v$ be a binary capacity on $\Omega=[m]$.
\begin{enumerate}[label=(\alph*),nosep]
\item $\alpha\in\Lambda(v)$ if and only if every $A\in\cM$ is certified at level $\alpha$ by some probability $Q_A$. Then
the set $\{Q_A:A\in\cM\}$ of at most $|\cM|$ priors represents $I_v$ at level $\alpha$, and so does $\cP_\alpha(\cD)$,
which is the largest representing set.
\item For each $A\in\cM$, the set of levels in $(0,1)$ at which $A$ is certified is $(\alpha_A,1)$ or $[\alpha_A,1)$.
\item $\Lambda(v)=(\alpha^*,1)$ or $\Lambda(v)=[\alpha^*,1)$, where $\alpha^*=\alpha^*(v)$ satisfies
$0\le\alpha^*\le1-1/\max_{A\in\cM}|A|\le1-1/m$. Moreover $\alpha^*=0$ if and only if $\cD$ is not covering, and then
$\Lambda(v)=(0,1)$.
\end{enumerate}
\end{theorem}

In VaR terms, $I_v$ is a worst-case VaR for all sufficiently \emph{lenient} tail probabilities $\alpha>\alpha^*$ and for
no stricter one; $\alpha^*$ measures how far $I_v$ is from a worst-case VaR. Every Choquet quantile on $m$ states is a
worst-case VaR at all levels $\alpha\ge1-1/m$.

\emph{The dual programmes.} Let $K=\{q\in\R^\Omega_{\ge0}: q(B)\le1\text{ for all }B\in\cB\}$ (fractional packings) and
\[
\tau^*(\Omega)=\min\Big\{\sum_{B\in\cB}y_B:\ y\in\R^{\cB}_{\ge0},\ \sum_{B\in\cB}y_B\one_B\ge\one_\Omega\Big\},
\]
the fractional cover number of $\Omega$ by maximal null sets ($+\infty$ if $\cD$ is not covering). For $A\in\cM$ let
\begin{equation}\label{eq:kappa}
\kappa(A)=\min\Big\{\sum_{B\in\cB}y_B-z:\ \sum_{B\in\cB}y_B\one_B\ge\one_\Omega+z\one_A,\ y\ge0,\ z\ge0\Big\}
\tag{$D_A$}
\end{equation}
($+\infty$ if infeasible). The variable $z$ is a ``bonus'' for covering $A$ more than once.

\begin{theorem}\label{thm:T1dual}
For every $A\in\cM$, $\alpha_A=1/\kappa(A)$ (with $1/{+\infty}=0$). Hence $\alpha^*(v)=1/\min_{A\in\cM}\kappa(A)$
($\alpha^*=0$ if the minimum is $+\infty$). If $\cD$ is covering, then $1<\kappa(A)\le\tau^*(\Omega)<\infty$ for every
$A\in\cM$; if not, $\kappa\equiv\tau^*=+\infty$.
\end{theorem}

\begin{theorem}\label{thm:T1c}
$\alpha^*(v)\in\Lambda(v)$ if and only if $\cD$ is covering and one (hence each) of the following equivalent conditions
holds:
\begin{enumerate}[label=(C\arabic*),nosep]
\item for every $A\in\cM$: $\kappa(A)=\tau^*(\Omega)$ and every optimal solution of $(D_A)$ has $z=0$; equivalently,
$\max\{z:(y,z)\text{ feasible for }(D_A),\ \sum_By_B-z\le\tau^*(\Omega)\}=0$ for every $A\in\cM$;
\item for every $A\in\cM$ there is $q\in K$ with $q(\Omega)=\tau^*(\Omega)$ and $q(A)>1$; equivalently,
$\max\{Q(A):Q\in\cP_{1/\tau^*(\Omega)}(\cD)\}>1/\tau^*(\Omega)$ for every $A\in\cM$;
\item for every $A\in\cM$ with $\kappa(A)=\min_{A'\in\cM}\kappa(A')$, every optimal solution of $(D_A)$ has $z=0$;
\item every $A\in\cM$ with $\alpha_A=\alpha^*$ has a positive margin $\max\{Q(A):Q\in\cP_{\alpha^*}(\cD)\}-\alpha^*>0$.
\end{enumerate}
When $\alpha^*\in\Lambda(v)$, $\alpha^*=1/\tau^*(\Omega)$ and $\Lambda(v)=[1/\tau^*(\Omega),1)$. In particular, if
$\min_A\kappa(A)<\tau^*(\Omega)$ then $\alpha^*$ is not attained. Each condition is a finite list of linear programmes with
rational data.
\end{theorem}

Condition (C1) fails for $A$ exactly when a unit of covering can be traded for a bonus on $A$ at no cost; it does not
suffice to inspect one optimal solution of $(D_A)$, since the whole optimal face matters.

\begin{remark}[cores]\label{rem:core}
Let $c_\alpha$ be the set function equal to $0$ on $\emptyset$, to $\alpha$ on nonempty null sets and to $1$ on non-null
sets. Then $\cP_\alpha(\cD)=\{Q:Q(S)\le c_\alpha(S)\ \forall S\}$, the anticore of $c_\alpha$ (the core of its dual
$S\mapsto1-c_\alpha(S^c)$ under the convention $\mathrm{core}(c)=\{Q\ge c\}$). The duality between \eqref{eq:alphaA} and
$(D_A)$ is of Bondareva--Shapley type. Note that $\cP_\alpha(\cD)=\emptyset$ for $\alpha<1/\tau^*(\Omega)$, so
$\alpha^*\ge1/\tau^*$.
\end{remark}

\begin{example}[$\min_A\kappa(A)<\tau^*$]\label{ex:T1m5}
Let $m=5$ and $\cB=\{24,34,15,35\}$, so $\cM=\{12,13,14,23,25,45\}$. The packing $(1,1,1,0,0)\in K$ and the cover by
$24,34,15$ give $\tau^*(\Omega)=3$, and the same packing gives $\kappa(A)=3$ for every $A\in\cM$ except $45$. For $A=45$,
$y=(1,\tfrac12,1,\tfrac12)$ (on $24,34,15,35$) and $z=\tfrac12$ are feasible for $(D_A)$ with value $\tfrac52$, and
$q=\tfrac12\one_\Omega\in K$ has $q(45)=1$ and $q(\Omega)=\tfrac52$, so $\kappa(45)=\tfrac52$. Hence
$\alpha^*=\tfrac25>\tfrac13=1/\tau^*$ and $\Lambda(v)=(\tfrac25,1)$. Computer-assisted (Appendix~\ref{app:comp}):
$\min_A\kappa(A)<\tau^*$ never occurs for $m\le4$ and occurs for $660$ of the $7579$ null families with $m=5$.
\end{example}

\begin{example}[$\min_A\kappa(A)=\tau^*$, endpoint excluded]\label{ex:T1m4}
Let $m=4$ and $\cB=\{1,24,34\}$, so $\cM=\{12,13,23,14\}$. Every $q\in K$ has
$q(\Omega)\le q_1+(q_2+q_4)+q_3\le3-q_4$, so $\tau^*=3$, attained only at $q=(1,1,1,0)$, and all $\kappa(A)=3$, so
$\alpha^*=\tfrac13$. Here $\cP_{1/3}(\cD)=\{(\tfrac13,\tfrac13,\tfrac13,0)\}$ and $Q(14)=\tfrac13\not>\tfrac13$, so
$\Lambda(v)=(\tfrac13,1)$. Computer-assisted: no such family exists for $m\le3$, and $24$ of the $113$ null families with
$\alpha^*>0$ at $m=4$ are of this kind.
\end{example}

\begin{example}\label{ex:T1small}
(a) $m=2$, $\cB=\{1,2\}$: $I_v(X)=\min X$, $\tau^*=\kappa(\Omega)=2$, $\cP_{1/2}(\cD)=\{(\tfrac12,\tfrac12)\}$ and
$\Lambda(v)=[\tfrac12,1)$. (b) $\cD=\{\emptyset\}$: $I_v=\max$, $\alpha^*=0$ and $\Lambda(v)=(0,1)$.
\end{example}

\subsection{The number of priors}\label{sec:priors}

This subsection asks how many priors a representation needs and how that number depends on the level. For
$\alpha\in(0,1)$ let $k(v,\alpha)$ be the least cardinality of a set $\cP$ of probabilities with $I_v=\rho_{\cP,\alpha}$
($+\infty$ if $\alpha\notin\Lambda(v)$); by Theorem~\ref{thm:T1a}(a), $k(v,\alpha)\le|\cM|$ on $\Lambda(v)$. Write $\Delta$
for the set of probabilities on $\Omega$.

\begin{definition}[bundles]\label{def:groups}
A \emph{bundle} is a nonempty $G\subseteq\cM$. Let
\begin{itemize}[nosep]
\item $F_G=\{\alpha\in(0,1):\exists Q\in\Delta,\ Q(B)\le\alpha\ \forall B\in\cD,\ Q(A)>\alpha\ \forall A\in G\}$, the levels
at which one prior serves the whole bundle, and $\fF(\alpha)=\{G:\alpha\in F_G\}$;
\item $W_G=\{(Q,\alpha)\in\Delta\times[0,1]:Q(B)\le\alpha\le Q(A)\ \forall B\in\cD,\ A\in G\}$, a compact convex
polytope, and, when $W_G\ne\emptyset$, $c_G=\min\{\alpha:(Q,\alpha)\in W_G\}$ and $d_G=\max\{\alpha:(Q,\alpha)\in W_G\}$;
\item $\alpha_0=\min_{Q\in\Delta}\max_{B\in\cD}Q(B)$;
\item $\kappa(G)=\inf\big\{\sum_{B\in\cB}y_B-\sum_{A\in G}z_A:\ \sum_By_B\one_B\ge\one_\Omega+\sum_{A\in G}z_A\one_A,\
y\ge0,\ z\ge0\big\}$, the \emph{bonus programme} of $G$; note $\kappa(\{A\})=\kappa(A)$ and $c_{\{A\}}=\alpha_A$.
\end{itemize}
$G$ is \emph{late} if $F_G\ne\emptyset$ and $c_G>\alpha^*$.
\end{definition}

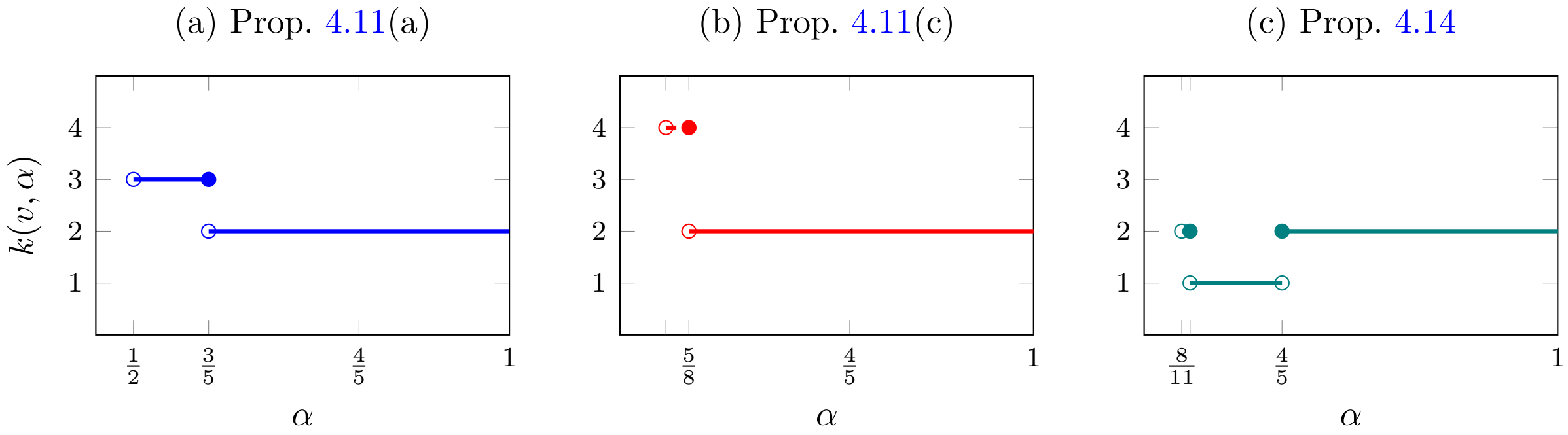
\begin{figure}[t]
\centering
\begin{tikzpicture}
\begin{axis}[width=0.36\textwidth,height=4.2cm,xmin=0.45,xmax=1,ymin=0,ymax=5,ytick={1,2,3,4},
  xtick={0.5,0.6,0.8,1},xticklabels={$\tfrac12$,$\tfrac35$,$\tfrac45$,$1$},xlabel={$\alpha$},ylabel={$k(v,\alpha)$},
  title={(a) Prop.~\ref{prop:nonmono}(a)},title style={font=\small},label style={font=\small},tick label style={font=\scriptsize}]
\addplot[very thick,blue] coordinates {(0.5,3) (0.6,3)};
\addplot[very thick,blue] coordinates {(0.6,2) (1,2)};
\addplot[only marks,mark=o,blue] coordinates {(0.5,3) (0.6,2)};
\addplot[only marks,mark=*,blue] coordinates {(0.6,3)};
\end{axis}
\end{tikzpicture}\hfill
\begin{tikzpicture}
\begin{axis}[width=0.36\textwidth,height=4.2cm,xmin=0.55,xmax=1,ymin=0,ymax=5,ytick={1,2,3,4},
  xtick={0.625,0.8,1},xticklabels={$\tfrac58$,$\tfrac45$,$1$},extra x ticks={0.6},extra x tick labels={},xlabel={$\alpha$},
  title={(b) Prop.~\ref{prop:nonmono}(c)},title style={font=\small},label style={font=\small},tick label style={font=\scriptsize}]
\addplot[very thick,red,dashed] coordinates {(0.6,4) (0.625,4)};
\addplot[very thick,red] coordinates {(0.625,2) (1,2)};
\addplot[only marks,mark=*,red] coordinates {(0.625,4)};
\addplot[only marks,mark=o,red] coordinates {(0.625,2) (0.6,4)};
\end{axis}
\end{tikzpicture}\hfill
\begin{tikzpicture}
\begin{axis}[width=0.36\textwidth,height=4.2cm,xmin=0.7,xmax=1,ymin=0,ymax=5,ytick={1,2,3,4},
  xtick={0.7273,0.8,1},xticklabels={$\tfrac8{11}$,$\tfrac45$,$1$},extra x ticks={0.73333},extra x tick labels={},xlabel={$\alpha$},
  title={(c) Prop.~\ref{prop:cex7}},title style={font=\small},label style={font=\small},tick label style={font=\scriptsize}]
\addplot[very thick,teal] coordinates {(0.72727,2) (0.73333,2)};
\addplot[very thick,teal] coordinates {(0.73333,1) (0.8,1)};
\addplot[very thick,teal] coordinates {(0.8,2) (1,2)};
\addplot[only marks,mark=o,teal] coordinates {(0.72727,2) (0.73333,1) (0.8,1)};
\addplot[only marks,mark=*,teal] coordinates {(0.73333,2) (0.8,2)};
\end{axis}
\end{tikzpicture}
\caption{The least number of priors $k(v,\alpha)$ as a function of the tail level $\alpha$; $k=+\infty$ to the left of
$\alpha^*$ (not drawn). Unlabelled ticks mark $\tfrac35$ in (b) and $\tfrac{11}{15}$ in (c). Filled and open dots mark included and excluded endpoints. (a) Proposition~\ref{prop:nonmono}(a),
$\alpha^*=\tfrac12$; all values proved by hand. (b) Proposition~\ref{prop:nonmono}(c), $\alpha^*=\tfrac35$; the dashed
part (values on $(\tfrac35,\tfrac58)$) is computer-assisted, the rest proved by hand. (c) Proposition~\ref{prop:cex7}
(weighted, $m=7$), $\alpha^*=\tfrac8{11}$, with $k=1$ exactly on $(\tfrac{11}{15},\tfrac45)$; proved by hand.}
\label{fig:k}
\end{figure}

\begin{example}[guiding example]\label{ex:guide}
Let $m=6$ and $\cM=\{12,13,16,245,345\}$; the maximal null sets are $145,2346,2356,456$. Since $145$ and $2346$
partition $\Omega$, every prior gives one of them mass at least $\tfrac12$, so $\alpha^*\ge\tfrac12$; in fact
$\alpha^*=\tfrac12$. For $\alpha\ge\tfrac12$, two disjoint sets cannot both receive mass $>\alpha$, so a prior can serve
only pairwise intersecting sets of $\cM$; the only such bundle with three members is $\{12,13,16\}$, and it can be served
by one prior at every level in $(\tfrac12,1)$. The remaining sets $245,345$ intersect, but the bonus certificate
\[
\tfrac23\one_{2346}+\tfrac23\one_{2356}+\one_{145}-\tfrac13\one_{245}-\tfrac13\one_{345}\ \ge\ \one_\Omega
\]
shows that one prior serves both only if $\alpha>\tfrac35$: the bundle $\{245,345\}$ is late. So three priors are needed
on $(\tfrac12,\tfrac35]$ and two suffice on $(\tfrac35,1)$; the number of priors \emph{falls} as the level becomes more
lenient (Proposition~\ref{prop:nonmono}(a), Figure~\ref{fig:k}).
\end{example}

\begin{lemma}[structure]\label{lem:groups}
\begin{enumerate}[label=(\alph*),nosep]
\item $k(v,\alpha)=\min\{r:\cM=G_1\cup\dots\cup G_r,\ G_j\in\fF(\alpha)\}$ ($\min\emptyset=+\infty$).
\item $F_G$ is an interval. If $F_G\ne\emptyset$, then $c_G<d_G$ and $(c_G,d_G)\subseteq F_G\subseteq[c_G,d_G)$; if
$c_G\in F_G$ then $c_G=\alpha_0$; and $\alpha_0\le\alpha^*$.
\item If $W_G\ne\emptyset$, then $c_G=1/\kappa(G)$ ($1/{+\infty}=0$). Weak duality: if $(y,z)$ is feasible for $\kappa(G)$ and
$(Q,\alpha)\in W_G$, then $1\le\alpha(\sum y-\sum z)$. Strict form: if moreover some $z_A>0$ and $Q(A)>\alpha$ for every
$A\in G$, then $1<\alpha(\sum y-\sum z)$.
\item Let $\hat G=\bigcap_{A\in G}A$ and $\cD/\hat G=\{S\subseteq\Omega\setminus\hat G:S\cup\hat G\in\cD\}$. Call $G$
\emph{separable} if some $\nu\in\R^{\Omega\setminus\hat G}_{\ge0}$ has $\nu(A\setminus\hat G)>\nu(S)$ for all $A\in G$ and
$S\in\cD/\hat G$. Then: if $\hat G=\emptyset$, $F_G\subseteq(0,1-1/|G|)$; $F_G\ne\emptyset$ if and only if $G$ is separable;
and if $\hat G\ne\emptyset$ and $F_G\ne\emptyset$, then $d_G=1$ and $F_G\supseteq(c_G,1)$.
\item If a group $H$ of permutations of $\Omega$ maps $\cD$ onto $\cD$ and $G$ onto $G$, then $c_G$ is attained and every
level in $F_G$ is witnessed by $H$-invariant priors.
\end{enumerate}
\end{lemma}

A late bundle appears when bonuses spread over several of its sets beat every single-set bonus, i.e.\
$\kappa(G)<\min_A\kappa(A)$. Below $c_G$ its sets must be served by different priors; above it, one prior can serve them
together.

\begin{proposition}[$k$ need not be monotone]\label{prop:nonmono}
On $m=6$ states:
\begin{enumerate}[label=(\alph*),nosep]
\item for $\cM=\{12,13,16,245,345\}$, $\alpha^*=\tfrac12$ is not attained, $k(v,\alpha)=3$ for
$\alpha\in(\tfrac12,\tfrac35]$ and $k(v,\alpha)=2$ for $\alpha\in(\tfrac35,1)$;
\item for $\cM=\{12,345,346\}$, $k(v,\tfrac58)=3>2=k(v,\tfrac34)$;
\item for $\cM=\{123,124,125,346,356\}$, $k(v,\tfrac58)=4$ and $k(v,\alpha)=2$ for every $\alpha\in(\tfrac58,1)$; so $k$
drops by $2$ at the single level $\tfrac58$.
\end{enumerate}
All of (a)--(c) is proved by hand. Computer-assisted (exact rational linear programming, Appendix~\ref{app:comp}): in
(b), $\alpha^*=\tfrac35$ is not attained, $k=3$ on $(\tfrac35,\tfrac58]$ and $k=2$ on $(\tfrac58,1)$; in (c),
$\alpha^*=\tfrac35$ is not attained and $k=4$ on $(\tfrac35,\tfrac58]$. Exhaustive enumeration of all null families with
$m\le5$ up to relabelling ($3,8,28,208$ classes for $m=2,3,4,5$) found no decrease of $k(v,\cdot)$ on $\Lambda(v)$,
including at an attained endpoint; among the $112$ classes on $6$ states with at most three minimal non-null sets,
example (b) is the only one with a decrease.
\end{proposition}

In (a) and (b) the pair that one prior can serve only above $\tfrac35$, respectively $\tfrac58$, is a pair of ``twins''
$\{A,\sigma A\}$, exchanged by a transposition $\sigma$ of two states that preserves $\cD$ ($2\leftrightarrow3$ in (a),
$5\leftrightarrow6$ in (b)), and its dual certificate puts equal bonuses on both twins. By Lemma~\ref{lem:groups}(e) one
prior serving both twins can be taken $\sigma$-invariant; so if the pair is late, no optimal prior for one twin alone is
$\sigma$-invariant. In (c) two late pairs, $\{124,125\}$ and $\{346,356\}$, become usable at the same level $\tfrac58$.

Monotonicity survives above the start of the latest bundle.

\begin{proposition}\label{prop:i}
Let $\alpha^\sharp=\max\{c_G:\ G\subseteq\cM,\ F_G\ne\emptyset\}$, so that $\alpha^*\le\alpha^\sharp<1$.
\begin{enumerate}[label=(\alph*),nosep]
\item $k(v,\cdot)$ is piecewise constant on $(\alpha^*,1)$, its breakpoints lie in $\{c_G,d_G\}$, and it is upper
semicontinuous there.
\item $k(v,\cdot)$ is non-decreasing on $(\alpha^\sharp,1)$. In particular it is non-decreasing on $(\alpha^*,1)$ if no
bundle is late, i.e.\ if $\kappa(G)\ge\min_A\kappa(A)$ for every $G$ with $F_G\ne\emptyset$.
\item $k(v,\alpha)\ge\codim(v)$ for every $\alpha$, where $\codim(v)$ is the least number of weighted majority games (with
free quotas) whose union is the family of non-null sets \citep{FreixasMarciniak2010,KurzMolineroOlsenSerna2016}.
\end{enumerate}
\end{proposition}

\subsection{One prior}

$\cD$ is \emph{weighted} (the losing coalitions of a weighted majority game) if $\cD=\{S:\mu(S)\le q\}$ for some
$\mu\in\R^\Omega_{\ge0}$ and $q\in\R$.

\begin{proposition}\label{prop:ii}
\begin{enumerate}[label=(\alph*),nosep]
\item If $k(v,\alpha)=1$ for some $\alpha$, then $\cD$ is weighted. In particular, if $k(v,\alpha)=1$ just above
$\alpha^*$, then $\cD$ is weighted.
\item $\cD$ is weighted if and only if $F_\cM\ne\emptyset$. Then $\{\alpha:k(v,\alpha)=1\}=F_\cM$, an interval with
$(c_\cM,d_\cM)\subseteq F_\cM\subseteq[c_\cM,d_\cM)$ and $c_\cM=1/\kappa(\cM)$.
\item $k(v,\alpha)=1$ for all $\alpha$ in some interval $(\alpha^*,\alpha^*+\delta)$ if and only if $\cD$ is weighted and
$\kappa(\cM)=\min_{A\in\cM}\kappa(A)$, i.e.\ the bonus programme of the whole family has the same value as the smallest
single-set programme.
\end{enumerate}
\end{proposition}

The converse of (a) at $\alpha^*+$ is false, and $k$ can fail to be monotone even for weighted families.

\begin{proposition}[a weighted example]\label{prop:cex7}
Let $m=7$, $\mu=(1,1,5,5,9,9,9)$ and $\cD=\{S:\mu(S)\le29\}$ (non-null if and only if $\mu(S)\ge30$). Then
$\cM=\{3567,4567,123456,123457,123467\}$, $\alpha^*=\tfrac8{11}$ is not attained, and
\[
k(v,\alpha)=\begin{cases}2,&\alpha\in(\tfrac8{11},\tfrac{11}{15}],\\ 1,&\alpha\in(\tfrac{11}{15},\tfrac45),\\
2,&\alpha\in[\tfrac45,1).\end{cases}
\]
\end{proposition}

The proof, by hand, is in Supplement~\ref{S-sec:Spriors}. Computer-assisted checks show that ``weighted $\Rightarrow$
$k(v,\alpha^*+)=1$'' holds for all $m\le5$ and for all $1111$ weighted classes with $m=6$, so the smallest failures
have seven states (Remark~\ref{S-rem:weighted_small}, which also states the caveat on completeness at $m=6$).
For levels close to $1$, $k(v,\alpha)$ equals the least number of bundles with nonempty intersection that are separable
in the sense of Lemma~\ref{lem:groups}(d) and cover $\cM$ (Theorem~\ref{S-thm:iii}).
\section{General spaces}\label{sec:general}

This section answers (Q2) on general measurable spaces. Finite-dimensional linear programming no longer suffices:
countable additivity can fail to be attainable, and finitely additive priors need a compactness argument. Throughout,
$(\Omega,\cF)$ is a measurable space and $\cD$ a null family. By Lemma~\ref{lem:upset}, $\Lambda(\cD)$ and
$\Lambda^{\ba}(\cD)$ are empty or intervals ending at $1$. Following \citet*{LMW}, a family
$\mathcal C\subseteq\cF$ is \emph{closed from below} if $\bigcup_jA_j\in\mathcal C$ for every increasing sequence
$(A_j)_{j\in\N}$ in $\mathcal C$; \citet*[Theorem~2(ii)]{LMW} use this condition for the existence of optimal
allocations.

\subsection{Countably additive priors}

\begin{proposition}\label{prop:remark}
If $I_\cD$ is a worst-case VaR at some level $\alpha\in(0,1)$ (countably additive priors), then $\cD$ is closed from below.
\end{proposition}

This is elementary (continuity from below of each prior).

The converse fails on a standard Borel space. A set is \emph{nowhere dense} if its closure has empty interior and
\emph{meagre} if it is contained in a countable union of nowhere dense sets. Let $\Omega=[0,1]$, $\cF$ its Borel
$\sigma$-algebra, and $\cD_{\rm m}$ the family of meagre Borel sets. By the Baire category theorem, $\cD_{\rm m}$ is a
null family and a $\sigma$-ideal, every nonempty relatively open set is non-meagre, and countable sets are meagre.

\begin{proposition}\label{prop:meagre}
Let $\Omega=[0,1]$ with its Borel $\sigma$-algebra and $\cD=\cD_{\rm m}$.
\begin{enumerate}[label=(\roman*),nosep]
\item $I_{\rm m}(X)=\inf\{x:\{X\ge x\}\text{ is meagre}\}$ is a Choquet quantile on $\cX$; it equals the Choquet integral
with respect to the binary capacity with null set $\cD_{\rm m}$.
\item $\cD_{\rm m}$ is closed from below.
\item For no $\alpha\in(0,1)$ is there a nonempty set $\cP$ of countably additive probabilities with
$I_{\rm m}=\rho_{\cP,\alpha}$. In fact $\cP^{\ca}_\alpha(\cD_{\rm m})=\emptyset$ for every $\alpha<1$, so $\Lambda(\cD_{\rm m})=\emptyset$.
\end{enumerate}
\end{proposition}

The key ingredient is the classical fact that every Borel probability on $[0,1]$ is carried by a meagre Borel set
(Lemma~\ref{lem:classical}; cf.\ \citealp{Oxtoby1980}).

\begin{remark}\label{rem:baire}
$I_{\rm m}$ is a ``Baire-essential supremum'': for $X$ continuous, $\{X>x\}$ is open and nonempty for $x<\max X$, so
$I_{\rm m}(X)=\max X$; for a dense $G_\delta$ set $G$ of Lebesgue measure zero, $I_{\rm m}(\one_G)=1$ while
$\VaR^\lambda_\alpha(\one_G)=0$ for Lebesgue measure $\lambda$. Since $\cD_{\rm m}$ is closed under finite unions,
$I_{\rm m}$ is convex \citep*[Proposition~4]{LMW}, hence a coherent risk measure. So even coherence together with
closedness from below does not yield a countably additive worst-case VaR representation.
\end{remark}

\subsection{Finitely additive priors}

For $A\in\cF$, a finite family $\fB=(B_1,\dots,B_r)$ in $\cD$ ($r\ge0$, repetitions allowed) and $\alpha\in(0,1)$, define
the \emph{finite-family margin}
\[
\mg_\alpha(A;\fB)=\max\{Q(A):Q\in\ba(\cF),\ Q(B_j)\le\alpha\ (j\le r)\}-\alpha\qquad(\max\emptyset=-\infty),
\]
and $\delta_\alpha(A)=\inf_\fB\mg_\alpha(A;\fB)$, the infimum over all finite families in $\cD$. By Lemma~\ref{lem:LP},
$\mg_\alpha(A;\fB)$ is the value of a finite linear programme on the atoms of the algebra generated by $A,B_1,\dots,B_r$,
it is attained by a finitely supported countably additive probability, and it is the same for countably and finitely
additive $Q$.

\begin{theorem}\label{thm:fa}
Let $(\Omega,\cF)$ be a measurable space (or $\cF$ an algebra), $\cD$ a null family and $\alpha\in(0,1)$. Let
$s_\alpha(A)=\sup\{Q(A):Q\in\cP^{\ba}_\alpha(\cD)\}$ ($\sup\emptyset=-\infty$). Then for every $A\in\cF$,
\[
s_\alpha(A)=\alpha+\delta_\alpha(A),\qquad\text{and the supremum is attained when it is finite.}
\]
Consequently the following are equivalent:
\begin{enumerate}[label=(\roman*),nosep]
\item $I_\cD$ is $\ba(\cF)$-representable at level $\alpha$;
\item for every $A\in\cF\setminus\cD$ the finite-family margins are bounded away from $0$: $\delta_\alpha(A)>0$;
\item for every $A\in\cF\setminus\cD$ there is $\delta>0$ such that for all finite $B_1,\dots,B_r\in\cD$, $y\in\R^r_{\ge0}$ and
$t\in\R$ with $t+\sum_jy_j\one_{B_j}\ge\one_A$ on $\Omega$, one has $t+\alpha\sum_jy_j\ge\alpha+\delta$.
\end{enumerate}
When they hold, $\cP^{\ba}_\alpha(\cD)$ represents $I_\cD$, and for each $A\notin\cD$ some
$Q\in\cP^{\ba}_\alpha(\cD)$ has $Q(A)=\alpha+\delta_\alpha(A)$.
\end{theorem}

\begin{remark}[credit]\label{rem:cassese}
The identity $s_\alpha=\alpha+\delta_\alpha$, its attainment and the dual form (iii) are known. The function $s_\alpha$ is
the natural extension of the upper-probability assessment ``$Q(B)\le\alpha$ for $B\in\cD$'' in the sense of
\citet[Chapter~3]{Walley1991}: the natural extension equals the infimum over finite dominating combinations, as in
(iii), and is the envelope over the dominating finitely additive probabilities, attained (see
\citealp[Section~2]{DeCoomanTroffaesMiranda2008}, which quotes Walley's Lemma~3.1.3(b)). Equivalently, let
$\pi_{\cD,\alpha}(f)=\inf\{t+\alpha\sum_jy_j:\ t+\sum_jy_j\one_{B_j}\ge f,\ B_j\in\cD,\ y\ge0\}$ on simple functions; its
dominated positive charges are exactly the elements of $\cP^{\ba}_\alpha(\cD)$, and display~(7) of \citet{Cassese2019}
(from his Theorem~2, a version of Kelley's theorem) at $f=\one_A$ is the identity. Non-emptiness of
$\cP^{\ba}_\alpha(\cD)$ is the Bondareva--Shapley balancedness condition for finitely additive cores
\citep{Schmeidler1967,Kannai1969}; see \citet{BartlPinter2022}. Exactness of the two-valued set function $c_\alpha$ of
Remark~\ref{rem:core} is not the relevant notion: it would require $s_\alpha(A)=1$ for every non-null $A$, which fails in
general (Example~\ref{ex:L1}); representability asks only that $s_\alpha(A)>\alpha$ off $\cD$. What Theorem~\ref{thm:fa}
adds is this observation, the per-set criterion (ii), and the examples below. The proof in Appendix~\ref{app:proofs} is
self-contained, via Tychonoff's theorem and finite linear-programming duality; this is the route of the Aversa--Bhaskara
Rao proof of Kelley's theorem cited by \citet{Cassese2019}, whose own proof uses a minimax argument.
\end{remark}

\begin{remark}[which reading of ``bounded away'']\label{rem:readings}
The correct condition is \emph{per set}: $\delta_\alpha(A)>0$ for every $A\notin\cD$. The \emph{uniform} condition
$\inf_{A\notin\cD}\delta_\alpha(A)>0$ is sufficient but not necessary (Example~\ref{ex:L1}); if
$\delta_\alpha(A)\ge\delta>0$ for all $A\notin\cD$, then $I_\cD$ is $\ba(\cF)$-representable at every level in
$[\alpha,\alpha+\delta)$. The weaker condition ``$\mg_\alpha(A;\fB)>0$ for every finite $\fB$'' is not sufficient
(Example~\ref{ex:L2}). On a finite $\Omega$ the three readings coincide, finitely and countably additive priors coincide,
and the condition is the linear programme of Section~\ref{sec:finite}.
\end{remark}

The two examples rest on a rigidity property of Lebesgue measure $\lambda$ on $[0,1]$.

\begin{lemma}\label{lem:rigid}
If $Q\in\ba(\cF)$, $\cF$ the Borel sets of $[0,1]$, satisfies $Q(B)\le\tfrac12$ whenever $\lambda(B)<\tfrac12$, then
$Q=\lambda$.
\end{lemma}

\begin{example}[the uniform reading is not necessary]\label{ex:L1}
Let $\alpha=\tfrac12$ and $\cD_{\le}=\{B:\lambda(B)\le\tfrac12\}$, so that $I_{\cD_{\le}}=\VaR^\lambda_{1/2}$. Then
$\cP^{\ba}_{1/2}(\cD_{\le})=\{\lambda\}$ and $\delta_{1/2}(A)=\lambda(A)-\tfrac12>0$ for every $A\notin\cD_{\le}$; so
$I_{\cD_{\le}}$ is representable (by $\{\lambda\}$) while $\inf_{A\notin\cD_{\le}}\delta_{1/2}(A)=0$.
\end{example}

\begin{example}[positive margins are not enough]\label{ex:L2}
Let $\alpha=\tfrac12$ and $\cD_{<}=\{B:\lambda(B)<\tfrac12\}$, so that $I_{\cD_{<}}=\overline Q^\lambda_{1/2}$, the right
quantile. If $\lambda(A)=\tfrac12$, then $\mg_{1/2}(A;\fB)>0$ for every finite $\fB\subseteq\cD_{<}$ but
$\delta_{1/2}(A)=0$. Hence $I_{\cD_{<}}$ is not $\ba(\cF)$-representable (a fortiori not a worst-case VaR) at level
$\tfrac12$.
\end{example}

\begin{proposition}\label{prop:examples_fa}
\begin{enumerate}[label=(\roman*),nosep]
\item (Meagre ideal.) For every $\alpha\in(0,1)$ and $A\notin\cD_{\rm m}$, $\delta_\alpha(A)=1-\alpha$. So $I_{\rm m}$ is
$\ba(\cF)$-representable at every level, by $\{0,1\}$-valued priors; but no finite set of finitely additive priors
represents it at any level.
\item \citep*[Example~2]{LMW}. Let $\Omega=[0,1]$ with its Borel sets and $\cD=\cF\setminus\{\Omega\}$, so that
$I_\cD(X)=\inf X$. For every $\alpha\in(0,1)$, $\cP^{\ba}_\alpha(\cD)=\emptyset$, so $I_\cD$ is not $\ba(\cF)$-representable
at any level. A finite certificate: for any $n>1/(1-\alpha)$ distinct points $x_1,\dots,x_n$ and
$\fB=(\Omega\setminus\{x_i\})_{i\le n}$, $\mg_\alpha(\Omega;\fB)=-\infty$.
\end{enumerate}
\end{proposition}

In (ii) the null family is not closed from below, so Proposition~\ref{prop:remark} already excludes countably additive
priors; finite additivity does not help. On a finite $\Omega=[m]$ the same $\cD$ is representable exactly when
$\alpha\ge1-1/m$. In (i) the gap between countable and finite additivity is maximal: $\Lambda(\cD_{\rm m})=\emptyset$
while $\Lambda^{\ba}(\cD_{\rm m})=(0,1)$.
\section{Risk sharing among worst-case VaR agents}\label{sec:sharing}

This section answers (Q3). It applies Section~\ref{sec:finite} to the Choquet quantile produced by an inf-convolution,
shows that the natural level $\sum_i\alpha_i$ can fail, gives positive cases, and treats infinite spaces. There are
$n\ge2$ agents. Agent $i$ evaluates risk by $\rho_i=\rho_{\cP_i,\alpha_i}$ with $\alpha_i\in(0,1)$ and $\cP_i$ a nonempty set
of probabilities, and $\beta=\sum_i\alpha_i$. For the level question we assume $\beta<1$ throughout; Corollary~\ref{cor:levels}
and Propositions~\ref{prop:rotation}--\ref{prop:closed} do not need it. The inf-convolution is
$\infconv_{i=1}^n\rho_i(X)=\inf\{\sum_i\rho_i(X_i):X_1+\dots+X_n=X,\ X_i\in\cX\}$. Let
\[
\cD_i=\cD_{\alpha_i}(\cP_i)=\{S\in\cF:\ Q(S)\le\alpha_i\ \forall Q\in\cP_i\},\qquad
\cD=\cD_1\oplus\cdots\oplus\cD_n,
\]
where $\cD_1\oplus\cdots\oplus\cD_n=\{A_1\cup\cdots\cup A_n:\ A_i\in\cD_i\}$. By \citet*[Theorem~2(i) and Corollary~1]{LMW},
\begin{equation}\label{eq:infconv}
\infconv_{i=1}^n\rho_i=I_\cD,
\end{equation}
with $I_\cD\equiv-\infty$ if $\Omega\in\cD$; \citet*[Remark~2]{LMW} show that the inf-convolution is finite if and only if
$\Omega\notin\cD$. (They state Corollary~1 with $\{X>x\}$; by Lemma~\ref{lem:basic}(b) this is the same.)

\subsection{Finite spaces: the exact level set}\label{sec:finite_sharing}

On $\Omega=[m]$, Theorems~\ref{thm:T1a}--\ref{thm:T1c} apply to the null family $\cD$ of the inf-convolution.

\begin{corollary}[exact level set]\label{cor:levels}
Let $\Omega=[m]$, let $\cP_1,\dots,\cP_n$ be any nonempty sets of probabilities (finite or not), $\alpha_i\in(0,1)$, and
$\cD$ as above.
\begin{enumerate}[label=(\alph*),nosep]
\item If $\Omega\in\cD$, the inf-convolution is $\equiv-\infty$, and it is a worst-case VaR at no level. This can happen
with $\beta<1$: take $m=2$, $\cP_1=\{\delta_1\}$, $\cP_2=\{\delta_2\}$.
\item If $\Omega\notin\cD$, the inf-convolution is a worst-case VaR exactly at the levels in $\Lambda(\cD)$, which is
$(\alpha^*(\cD),1)$ or $[\alpha^*(\cD),1)$ with $\alpha^*(\cD)=\max_{A\in\cM(\cD)}\alpha_A$; the endpoint is decided by
Theorem~\ref{thm:T1c}. In particular it is a worst-case VaR at every level in $[1-1/m,1)$, with at most $|\cM(\cD)|$
priors.
\item $\beta\in\Lambda(\cD)$ if and only if every $A\in\cM(\cD)$ is certified at level $\beta$, a finite family of linear
programmes.
\end{enumerate}
\end{corollary}

A simple test for non-certification is the easy half of the duality behind $\alpha_A$: if $y_B\ge0$ on finitely many
$B\in\cD$ and $z>0$ satisfy $\sum_By_B\one_B\ge\one_\Omega+z\one_A$ and $\sum_By_B-z\le1/a$, then $A$ is not certified at
level $a$.

\subsection{\texorpdfstring{Level $\sum_i\alpha_i$ fails}{Level sum of alpha i fails}}\label{sec:counter}

\begin{lemma}\label{lem:min}
If $\cD=\{B:B\not\supseteq C\}$ for a set $C$ of $\ell\ge2$ states, then $\cM(\cD)=\{C\}$ and $\Lambda(\cD)=[1-1/\ell,1)$.
\end{lemma}

\begin{example}[three states, one prior per agent]\label{ex:3pt}
Let $m=3$, $\varepsilon\in(0,\tfrac13)$, $\cP_1=\{(\varepsilon,\varepsilon,1-2\varepsilon)\}$,
$\cP_2=\{(1-2\varepsilon,\varepsilon,\varepsilon)\}$ and $\alpha_1=\alpha_2=\varepsilon$. Then $\cD_1=\{\emptyset,1,2\}$,
$\cD_2=\{\emptyset,2,3\}$, and $\cD$ consists of all proper subsets of $\Omega$, so
$\VaR^{P_1}_\varepsilon\,\square\,\VaR^{P_2}_\varepsilon=\min$. By Lemma~\ref{lem:min}, $\Lambda(\cD)=[\tfrac23,1)$,
while $\beta=2\varepsilon<\tfrac23$. So the inf-convolution is finite but is not a worst-case VaR at level $\beta$.
\end{example}

\begin{proposition}\label{prop:T6answer}
On a finite space, with finite sets of priors and $\beta<1$, the inf-convolution need not be a worst-case VaR at level
$\beta$: Example~\ref{ex:3pt} is a finite-valued instance on three states with two agents and one prior each. On two
states every finite-valued instance with $\beta<1$ has $\beta\in\Lambda(\cD)$, and one agent never fails; so the example is
smallest in the number of states (among finite-valued instances), of agents and of priors.
\end{proposition}

\begin{example}[odd cycle: two agents]\label{ex:cycle}
Let $\ell\ge3$ be odd and $\varepsilon\in(0,\tfrac13)$. The states are $c_0,\dots,c_{\ell-1}$ (indices modulo $\ell$) and
$z_1,z_2$, so $m=\ell+2$. Agent $i\in\{1,2\}$ has level $\varepsilon$ and the $\ell$ priors
$Q^i_j=\varepsilon(\delta_{c_j}+\delta_{c_{j+1}})+(1-2\varepsilon)\delta_{z_i}$, $j\in\mathbb Z_\ell$. Then
$\cD=\{B:B\not\supseteq\{c_0,\dots,c_{\ell-1}\}\}$, so $\Lambda(\cD)=[1-1/\ell,1)$ while $\beta=2\varepsilon$. Hence
$\alpha^*(\cD)-\beta=1-1/\ell-2\varepsilon$ can be made arbitrarily close to $1$ with two agents.
\end{example}

The difference $\alpha^*-\beta$ can also be negative (Proposition~\ref{prop:uniform}). Failures also occur when all
agents share one prior.

\begin{example}[common single prior; nine states]\label{ex:common9}
Let $P$ give mass $\tfrac3{21}$ to $a_1,a_2,a_3$ and $\tfrac2{21}$ to $b_1,\dots,b_6$, $\cP_1=\cP_2=\{P\}$ and
$\alpha_1=\alpha_2=\tfrac5{21}$, so $\beta=\tfrac{10}{21}$. A set in $\cD_i$ contains at most one $a_j$, so
$A=\{a_1,a_2,a_3\}\notin\cD$ although $P(A)=\tfrac9{21}\le\beta$. The null sets $\{a_1,b_1,a_2,b_2\}$, $\{a_1,b_3,a_3,b_4\}$,
$\{a_2,b_5,a_3,b_6\}$ (each a union of two parts of mass $\tfrac5{21}$) cover each $b$ once and each $a$ twice, so
certification of $A$ at level $a$ forces $a<Q(A)\le3a-1$, i.e.\ $a>\tfrac12$. Hence $\beta\notin\Lambda(\cD)$.
Computer-assisted: $\Lambda(\cD)=(\tfrac12,1)$.
\end{example}

\emph{Interpretation.} In Example~\ref{ex:common9} both agents use the same model and the same tail probability
$\tfrac5{21}$. With an atomless model the pooled requirement would be the VaR at tail probability $\tfrac{10}{21}$. Here
the atoms prevent the agents from splitting the event $A$, whose probability is only $\tfrac9{21}$, between them; the
pooled requirement still treats $A$ as non-negligible. No set of scenarios reproduces this at the tail probability
$\tfrac{10}{21}$; one must pass to a tail probability above $\tfrac12$. Since $\cD\subseteq\{S:P(S)\le\beta\}$, the pooled
requirement $I_\cD$ is at least $\VaR^P_\beta$: it is more conservative than the VaR at the summed level, and it is not a
worst-case VaR at that level.

\begin{table}[t]
\centering\small
\begin{tabular}{lcccccc}
\toprule
Instance & $m$ & agents & priors each & common prior & $\beta$ & $\Lambda(\cD)$\\
\midrule
Ex.~\ref{ex:3pt} & 3 & 2 & 1 & no & $2\varepsilon$ & $[\tfrac23,1)$\\
Ex.~\ref{S-ex:path} (path) & $m$ & $m-1$ & 1 & no & $(m-1)\varepsilon$ & $[1-\tfrac1m,1)$\\
Ex.~\ref{ex:cycle} (cycle) & $\ell+2$ & 2 & $\ell$ & no & $2\varepsilon$ & $[1-\tfrac1\ell,1)$\\
Ex.~\ref{ex:common9} & 9 & 2 & 1 & yes & $\tfrac{10}{21}$ & $(\tfrac12,1)^{\rm c}$\\
Ex.~\ref{S-ex:common7}(a) & 7 & 2 & 1 & yes & $\tfrac35$ & $(\tfrac35,1)^{\rm c}$\\
Ex.~\ref{S-ex:common7}(b) & 7 & 2 & 1 & yes & $\tfrac{23}{36}$ & $(\tfrac9{14},1)^{\rm c}$\\
Ex.~\ref{S-ex:small7}(a) & 7 & 2 & 1 & yes & $\tfrac7{16}$ & $(\tfrac49,1)^{\rm c}$\\
Ex.~\ref{S-ex:small7}(b) & 7 & 2 & 1 & yes & $\tfrac49$ & $(\tfrac49,1)^{\rm c}$\\
\bottomrule
\end{tabular}
\caption{Finite-valued instances with $\beta=\sum_i\alpha_i\notin\Lambda(\cD)$. The failure at $\beta$ is proved by hand
in every row. A superscript c marks a level set whose upper bound is computer-assisted (exact rational primal witnesses
for every minimal non-null set); the lower bound and the exclusion of the endpoint are proved by hand. Examples with labels starting with S are in the online supplement. For a common single prior, exact
searches found no failure with six states or fewer (Remark~\ref{S-rem:six}).}
\label{tab:counter}
\end{table}

\subsection{Positive results}\label{sec:positive}

\begin{proposition}[common feasible priors]\label{prop:suff}
Let $\Pi_i=\{Q:Q(B)\le\alpha_i\ \forall B\in\cD_i\}$, which contains the convex hull of $\cP_i$. If every $A\in\cM(\cD)$
has some $Q\in\bigcap_i\Pi_i$ with $Q(A)>\beta$, then $\beta\in\Lambda(\cD)$. In particular, if all $\cP_i=\cP$ and
every $S$ with $w(S):=\max_{Q\in\cP}Q(S)\le\beta$ lies in $\cD$, then $\cD=\{w\le\beta\}$ and $\cP$ itself represents the
inf-convolution at level $\beta$.
\end{proposition}

\begin{proposition}[common set of priors]\label{prop:commonbound}
Let all $\cP_i=\cP$ be finite and $w=\max_{Q\in\cP}Q$. Then $\Omega\notin\cD$, and for every $A\in\cM(\cD)$:
\begin{enumerate}[label=(\alph*),nosep]
\item if $w(A)>\beta$, then $A$ is certified at level $\beta$;
\item if $w(A)\le\beta$, then
$\alpha_A\le\beta+\big(1-\tfrac1{|A|}-\beta\big)^+\,\dfrac{\beta-w(A)}{\beta-w(A)+1/|A|}$.
\end{enumerate}
Hence $\beta\in\Lambda(\cD)$ whenever $w(A)>\beta$ for all $A\in\cM(\cD)$, and in general the excess of $\alpha^*(\cD)$ over
$\beta$ is at most the maximum of the bound in (b) over the minimal non-null sets with $w(A)\le\beta$. The bound in (b) is
attained in Example~\ref{ex:common9}.
\end{proposition}

\begin{proposition}[uniform common prior]\label{prop:uniform}
Let all $\cP_i=\{U\}$ with $U$ uniform on $[m]$, $j_i=\lfloor\alpha_im\rfloor$ and $J=\sum_ij_i$. Then $J\le m-1$,
$\cD=\{S:|S|\le J\}$ and $\Lambda(\cD)=[J/m,1)$ (or $(0,1)$ if $J=0$). Hence $\beta\in\Lambda(\cD)$, and
$\alpha^*<\beta$ whenever some $\alpha_im$ is not an integer.
\end{proposition}

For likelihood-ratio ambiguity sets around an atomless probability the answer to the level question is yes, with an
explicit set at level $\beta$ (Proposition~\ref{S-prop:LR}); this is essentially \citet[Corollary~2]{LiuMaoWangWei2022}
and \citet[Propositions~7 and~10(ii)]{LiuSchied2025}. These sets are infinite, so they lie outside (Q3) as stated.

\subsection{Infinite spaces}\label{sec:infinite_sharing}

\citet*[Section~1]{LMW} remark that ``the inf-convolution of worst-case quantiles is not necessarily a worst-case
quantile''. On finite spaces, failures occur only through the value $-\infty$: by Corollary~\ref{cor:levels}, every
finite-valued inf-convolution of worst-case VaRs is a worst-case VaR at every level in $[1-1/m,1)$, while
Corollary~\ref{cor:levels}(a) gives an instance with value $-\infty$. On infinite spaces they occur with finite values.

\begin{proposition}[irrational rotation]\label{prop:rotation}
Let $\T=[0,1)$ with addition modulo $1$, $\theta\in(0,1)$ irrational, and $\Omega'=\T\sqcup\{z_1,z_2\}$ with its Borel
$\sigma$-algebra. Fix $\varepsilon\in(0,\tfrac13)$, and for $i=1,2$ let $\cP_i=\{Q^i_x:x\in\T\}$ with
$Q^i_x=\varepsilon(\delta_x+\delta_{x+\theta})+(1-2\varepsilon)\delta_{z_i}$, and $\rho_i=\rho_{\cP_i,\varepsilon}$. Then
$\rho_1\,\square\,\rho_2$ is finite-valued, but for no $\alpha\in(0,1)$ and no nonempty set $\cP$ of finitely additive
(in particular countably additive) probabilities on the Borel sets is $\rho_1\,\square\,\rho_2=\rho_{\cP,\alpha}$. This also
holds with the strict convention $\inf\{x:Q(X\ge x)<\alpha\}$. If $X$ restricted to $\T$ is continuous for the circle
topology, then $(\rho_1\,\square\,\rho_2)(X)=\min_\T X$.
\end{proposition}

Proposition~\ref{prop:rotation} is the infinite analogue of Example~\ref{ex:cycle}: the odd cycle becomes an irrational
rotation, which is bipartite but not measurably bipartite. The inf-convolution behaves like \citet*[Example~2]{LMW} (the
minimum), but arises from two worst-case VaRs at small levels. Its null family is not closed from below: for $x\in\T$ and
open arcs $U_j$ shrinking to $x$, the sets $\Omega'\setminus U_j$ lie in $\cD$ (Step~2 of the proof) and increase to
$\Omega'\setminus\{x\}$, which is not in $\cD$, since the argument of Step~3 applies to $\T\setminus\{x\}$ up to a
finite set (Appendix~\ref{app:T6}). That is not the only obstruction:

\begin{proposition}[a countable space]\label{prop:countable}
Let $\Omega=Z\cup\bigcup_{j\ge2}B_j$ with the power set, where $Z=\{z_j:j\ge2\}$ and the $B_j=\{b_{j,1},\dots,b_{j,j}\}$ are
disjoint sets of size $j$, disjoint from $Z$. Let $\alpha_2\in(0,\tfrac12]$, $\alpha_1\in(0,1-\alpha_2)$,
$\cP_1=\{\delta_\omega:\omega\notin Z\}$ and $\cP_2=\{\delta_{z_j}:j\ge2\}\cup\{Q_j:j\ge2\}$ with
$Q_j=(1-t_j)\delta_{z_2}+t_j\,\mathrm{Unif}(B_j)$, $t_j=\alpha_2j/(j-1)$. Then $\cD=\{S:S\not\supseteq B_j\ \forall j\}$,
$\Omega\notin\cD$ (so the inf-convolution is finite-valued), $\cD$ is closed from below, and for no $\gamma\in(0,1)$ and no
nonempty set of countably additive probabilities is the inf-convolution a worst-case VaR at level $\gamma$.
\end{proposition}

In both examples each agent has infinitely many priors. With finitely many, the null family is always closed from below;
\citet*{LMW} state this after their Corollary~1 without proof.

\begin{proposition}\label{prop:closed}
Let $(\Omega,\cF)$ be any measurable space, $\cP_1,\dots,\cP_n$ finite sets of countably additive probabilities and
$\alpha_i\in(0,1)$. Then $\cD=\cD_1\oplus\cdots\oplus\cD_n$ is closed from below.
\end{proposition}

So an example with finitely many priors per agent would need an obstruction other than a failure of closedness from below;
whether one exists is open (Section~\ref{sec:conclusion}).
\section{Conclusion and open questions}\label{sec:conclusion}

Translation invariance and the two clamps characterise Choquet quantiles on any algebra, without continuity or
monotonicity. Whether a Choquet quantile is a worst-case VaR depends on the level: on every space the admissible levels
form an interval ending at $1$ (or the empty set); on finite spaces its left end and endpoint behaviour are given by
linear programmes, and the number of priors is a cover number that can decrease as the level becomes more lenient. On
general spaces closedness from below is necessary but not sufficient, and finitely additive priors are governed by a
per-set criterion based on the natural extension. For risk sharing, the level $\sum_i\alpha_i$ is not the right level in
general, and on infinite spaces the inf-convolution of worst-case VaRs can fail to be a worst-case VaR at every level.
Three questions remain open.

\begin{enumerate}[leftmargin=*,label=(\arabic*)]
\item \emph{Can $k(v,\cdot)$ drop by more than $2$?} The decrease is $1$ or $2$ in all examples we know
(Proposition~\ref{prop:nonmono}); $k$ is monotone above $\alpha^\sharp$ (Proposition~\ref{prop:i}) and, by exhaustive
computation, for $m\le5$. In Proposition~\ref{prop:nonmono}(c) two late pairs become usable at the same level
$\tfrac58$; we do not know whether more late bundles can do so in a way that lowers $k$ by more than $2$.
\item \emph{Finitely many priors per agent on general spaces.} Is there a measurable space and finite sets
$\cP_1,\dots,\cP_n$ of countably additive probabilities such that the inf-convolution of the $\rho_{\cP_i,\alpha_i}$ is
finite-valued but is a worst-case VaR at no level? The same question is open for atomless priors. By
Proposition~\ref{prop:closed}, such an example cannot come from a failure of closedness from below.
\item \emph{Endpoint and number of priors on infinite spaces.} Theorem~\ref{thm:fa} decides representability at a fixed
level, and Lemma~\ref{lem:upset} shows that the admissible levels form an interval ending at $1$. On infinite spaces we do
not know a computable description of its left end (the analogue of $\alpha^*$), an analogue of the endpoint criterion of
Theorem~\ref{thm:T1c}, or how to determine the least number of priors; the meagre ideal is representable at every level
by finitely additive priors but by no finite set (Proposition~\ref{prop:examples_fa}).
\end{enumerate}
A further question is whether a common single prior can make the level $\sum_i\alpha_i$ fail on six states or fewer;
exact searches found no such case, but the smallest known failures have seven states (Table~\ref{tab:counter}).

\bibliographystyle{plainnat}
\bibliography{refs}

\appendix
\section{Proofs}\label{app:proofs}

\subsection{Proofs for Section~\ref{sec:setting}}

\begin{proof}[Proof of Lemma~\ref{lem:basic}]
(a) If $x\in S_X$ and $y>x$, then $\{X\ge y\}\subseteq\{X\ge x\}\in\cD$, so $y\in S_X$. For $x>\sup X$,
$\{X\ge x\}=\emptyset\in\cD$, and $\{X\ge\inf X\}=\Omega\notin\cD$. An up-set of $\R$ containing $(\sup X,\infty)$ and not
$\inf X$ is a ray $(s,\infty)$ or $[s,\infty)$ with $s\in[\inf X,\sup X]$.

(b) Let $S'_X=\{x:\{X>x\}\in\cD\}$. If $x\in S_X$ then $\{X>x\}\subseteq\{X\ge x\}$ gives $x\in S'_X$; if $x\in S'_X$ and
$y>x$ then $\{X\ge y\}\subseteq\{X>x\}$ gives $y\in S_X$. So $\inf S_X=\inf S'_X$. With $s=I_\cD(X)$, (a) gives
$v(X\ge x)=1$ for $x<s$ and $=0$ for $x>s$, so the Choquet integral equals $s$ in both cases $s\ge0$ and $s<0$. Finally,
since $v$ is $\{0,1\}$-valued, $v(B)\le1-\alpha$ for $\alpha\in(0,1]$ and $v(B)<1-\beta$ for $\beta\in[0,1)$ both mean
$v(B)=0$, i.e.\ $B\in\cD$.

(c) $\{\one_A\ge x\}$ is $\Omega$ for $x\le0$, $A$ for $0<x\le1$, and $\emptyset$ for $x>1$.
\end{proof}

\begin{proof}[Proof of Lemma~\ref{lem:reduction}]
(a) Fix $X$, write $G_x=\{X\ge x\}$ and $I=I_{\cD_\alpha(\cP)}(X)$. If $G_x\in\cD_\alpha(\cP)$ then $Q(G_x)\le\alpha$ for every
$Q\in\cP$, so $\VaR^Q_\alpha(X)\le x$; taking the infimum over such $x$ gives $\rho_{\cP,\alpha}(X)\le I$. Conversely let
$x<I$. Then $G_x\notin\cD_\alpha(\cP)$ by Lemma~\ref{lem:basic}(a), so some $Q\in\cP$ has $Q(G_x)>\alpha$; for $y\le x$,
$Q(G_y)\ge Q(G_x)>\alpha$, hence $\VaR^Q_\alpha(X)\ge x$. As $x<I$ was arbitrary, $\rho_{\cP,\alpha}(X)\ge I$.

(b) By (a) and Lemma~\ref{lem:basic}(c), a nonempty $\cP\subseteq\cQ$ represents $I_\cD$ if and only if
$\cD_\alpha(\cP)=\cD$, i.e.\ (R1) $Q(B)\le\alpha$ for all $Q\in\cP$, $B\in\cD$, and (R2) every $A\in\cF\setminus\cD$ has some
$Q\in\cP$ with $Q(A)>\alpha$. (R1) says $\cP\subseteq\cP^{\cQ}_\alpha(\cD)$, and then (R2) for $\cP$ implies (R2) for
$\cP^{\cQ}_\alpha(\cD)$. Conversely, if the condition holds, $\cP^{\cQ}_\alpha(\cD)$ is nonempty (take
$A=\Omega$) and satisfies (R1) and (R2). On a finite space, (R2) for all $A\notin\cD$ is equivalent to (R2) for
$A\in\cM$, since every non-null set contains a minimal one, and (R1) for $B\in\cD$ is equivalent to (R1) for $B\in\cB$.
\end{proof}

\begin{proof}[Proof of Lemma~\ref{lem:upset}]
Let $\alpha'\in(\alpha,1)$ and $t=(1-\alpha')/(1-\alpha)\in(0,1)$. Let $A\in\cF\setminus\cD$. By
Lemma~\ref{lem:reduction}(b) there is $Q\in\cP^{\cQ}_\alpha(\cD)$ with $Q(A)>\alpha$. Since $\emptyset\in\cD$, $A$ is
nonempty; pick $\omega\in A$ and let $\delta_\omega$ be the point mass at $\omega$, a countably additive probability on
$\cF$. Put $Q'=tQ+(1-t)\delta_\omega$; it lies in $\cQ$ because $\cQ$ is convex and contains $\delta_\omega$. For
$B\in\cD$, $Q'(B)\le t\alpha+(1-t)=\alpha'$, so $Q'\in\cP^{\cQ}_{\alpha'}(\cD)$; and
$Q'(A)=tQ(A)+(1-t)>t\alpha+(1-t)=\alpha'$. As $A\notin\cD$ was arbitrary, Lemma~\ref{lem:reduction}(b) shows that $I_\cD$
is $\cQ$-representable at level $\alpha'$. So the level set is an up-set of $(0,1)$; an up-set of $(0,1)$ is empty or of the
form $(a,1)$ or $[a,1)$ with $a=\inf$ of the set $\in[0,1)$.
\end{proof}

\subsection{Proofs for Section~\ref{sec:axioms}}\label{app:T4}

\begin{lemma}\label{lem:meas}
If $X\in\cX_\cA$ and $\varphi:\R\to\R$ is increasing (not necessarily strictly, not necessarily continuous), then
$\varphi\circ X\in\cX_\cA$.
\end{lemma}

\begin{proof}
$\varphi(\inf X)\le\varphi(X)\le\varphi(\sup X)$. For $y\in\R$, $J=\{x:\varphi(x)\ge y\}$ is an up-set of $\R$, hence
$\emptyset$, $\R$, $[a,\infty)$ or $(a,\infty)$, and $\{\varphi(X)\ge y\}=\{X\in J\}\in\cA$. The same holds for
$\{\varphi(X)>y\}$.
\end{proof}

\begin{lemma}\label{lem:easy}
Every Choquet quantile $I_v$ on $\cX_\cA$ satisfies \textup{(T)}, \textup{(M$^+$)}, \textup{(M$^-$)}, and
$I_v(\varphi\circ X)=\varphi(I_v(X))$ for every increasing continuous $\varphi$.
\end{lemma}

\begin{proof}
Let $\cD=C_v$, $s=I_v(X)$ and $S=S_X$, which is $(s,\infty)$ or $[s,\infty)$ (Lemma~\ref{lem:basic}). (T):
$S_{X+c}=S+c$. (M$^+$): $\{X\vee c\ge x\}$ is $\Omega$ for $x\le c$ and $\{X\ge x\}$ for $x>c$, so
$S_{X\vee c}=S\cap(c,\infty)$, whose infimum is $s\vee c$. (M$^-$): $\{X\wedge c\ge x\}$ is $\{X\ge x\}$ for $x\le c$ and
$\emptyset$ for $x>c$, so $S_{X\wedge c}=(S\cap(-\infty,c])\cup(c,\infty)$, whose infimum is $s\wedge c$. Ordinality:
$\varphi\circ X\in\cX_\cA$ by Lemma~\ref{lem:meas}. If $y>\varphi(s)$, continuity gives $x>s$ with $\varphi(x)<y$, and
$\{\varphi(X)\ge y\}\subseteq\{X\ge x\}\in\cD$. If $y<\varphi(s)$, continuity gives $x<s$ with $\varphi(x)>y$, and
$\{\varphi(X)\ge y\}\supseteq\{X\ge x\}\notin\cD$, so $\{\varphi(X)\ge y\}\notin\cD$. Hence $I_v(\varphi(X))=\varphi(s)$.
\end{proof}

\begin{proof}[Proof of Theorem~\ref{thm:T4}]
``If'' is Lemma~\ref{lem:easy}. Assume (T), (M$^+$), (M$^-$). All functions below are of the form $\varphi\circ X$ with
$\varphi$ increasing, or are simple functions with level sets in $\cA$; they lie in $\cX_\cA$ by Lemma~\ref{lem:meas}.

\emph{Step 0.} For a constant $c$, (M$^+$) and (M$^-$) with the constant $c$ give $R(c)=R(c)\vee c\ge c$ and
$R(c)=R(c)\wedge c\le c$, so $R(c)=c$. For $X\in\cX_\cA$, $X=X\vee\inf X=X\wedge\sup X$ gives
\begin{equation}\label{eq:range}
\inf X\le R(X)\le\sup X .
\end{equation}

\emph{Step 1 (two-valued functions).} Fix $A\in\cA$ and put $r_d=R(d\one_A)$ for $d>0$; by \eqref{eq:range},
$0\le r_d\le d$. For $0<c<d$, $d\one_A\wedge c=c\one_A$ and $d\one_A\vee c=c+(d-c)\one_A$, so (M$^-$), and (M$^+$) with (T),
give
\begin{equation}\label{eq:rd}
\text{(i)}\ r_c=r_d\wedge c,\qquad \text{(ii)}\ r_d\vee c=c+r_{d-c}\qquad(0<c<d).
\end{equation}
\emph{Claim: $r_d\in\{0,d\}$.} Suppose $0<r_d<d$. Choose $c\in(r_d,d)$; then $r_d\vee c=c$ and (ii) gives $r_{d-c}=0$. Choose
$0<c'<\min(r_d,d-c)$. By (i) for the pair $(d-c,c')$, $r_{c'}=r_{d-c}\wedge c'=0$; by (i) for the pair $(d,c')$,
$r_{c'}=r_d\wedge c'=c'>0$. Contradiction. \emph{Claim: $r_d/d$ does not depend on $d$.} For $0<c<d$: if $r_d=d$ then
$r_c=c$ by (i), and if $r_d=0$ then $r_c=0$. Define $v(A)=R(\one_A)\in\{0,1\}$. Then $R(d\one_A)=d\,v(A)$ for all $d\ge0$
(for $d=0$ by Step~0), and by (T), for all $a<b$,
\begin{equation}\label{eq:two}
R\big(a+(b-a)\one_A\big)=a+(b-a)v(A).
\end{equation}
Also $v(\emptyset)=R(0)=0$ and $v(\Omega)=R(1)=1$.

\emph{Step 2 ($v$ is increasing).} Let $A\subseteq B$ in $\cA$ with $v(A)=1$ and $v(B)=0$. Let $X=\one_A+\one_B$ (values
$2,1,0$ on $A$, $B\setminus A$, $B^c$). Then $X\vee1=1+\one_A$ and $X\wedge1=\one_B$. By (M$^+$) and \eqref{eq:two},
$R(X)\vee1=2$, so $R(X)=2$; by (M$^-$) and \eqref{eq:two}, $R(X)\wedge1=v(B)=0$, so $R(X)=0$. Contradiction. So $v$ is a
binary capacity; let $\cD=C_v$.

\emph{Step 3 (all $X$).} Let $p=R(X)$, $q=I_v(X)$, and suppose $p\ne q$.

\emph{Case $p>q$.} Choose $q<t<s<p$ and put $Z=(X\vee t)\wedge s$; by (M$^+$) and (M$^-$), $R(Z)=(p\vee t)\wedge s=s$. Let
$Y=\psi\circ X$ with $\psi(x)=t-1$ for $x\le t$ and $\psi(x)=x\wedge s$ for $x>t$ ($\psi$ is increasing). Pointwise,
$Y\vee t=Z$, so $R(Y)\vee t=s>t$ and $R(Y)=s$. On the other hand $Y\wedge t=(t-1)+\one_{\{X>t\}}$. Since $t>q$,
Lemma~\ref{lem:basic}(a) gives $\{X\ge t\}\in\cD$, hence $\{X>t\}\in\cD$, and \eqref{eq:two} gives $R(Y\wedge t)=t-1$; but
(M$^-$) gives $R(Y\wedge t)=s\wedge t=t$. Contradiction.

\emph{Case $p<q$.} Choose $p<s<t<q$ and put $Z=(X\wedge t)\vee s$, so $R(Z)=s$. Let $Y=\phi\circ X$ with
$\phi(x)=x\vee s$ for $x<t$ and $\phi(x)=t+1$ for $x\ge t$ (increasing). Pointwise $Y\wedge t=Z$, so $R(Y)\wedge t=s$ and
$R(Y)=s$. But $Y\vee t=t+\one_{\{X\ge t\}}$ and $\{X\ge t\}\notin\cD$ since $t<q$, so $R(Y\vee t)=t+1$ by \eqref{eq:two},
whereas (M$^+$) gives $R(Y\vee t)=t$. Contradiction. Hence $R=I_v$.
\end{proof}

\begin{proof}[Proof of Proposition~\ref{prop:indep}]
For $X\in\cX_\cA$ and $c\in\R$, $\inf$ and $\sup$ commute with $+c$, $\vee c$ and $\wedge c$. Write $a=\inf X\le b=\sup X$
and use distributivity of $(\R,\vee,\wedge)$:
$R_T$: $((a\vee c)\vee0)\wedge(b\vee c)=((a\vee0)\wedge b)\vee c$ and
$((a\wedge c)\vee0)\wedge(b\wedge c)=(a\vee0)\wedge(c\vee0)\wedge b\wedge c=(a\vee0)\wedge b\wedge c$.
$R_{M^+}$: (T) is clear; $((a\wedge c)+1)\wedge(b\wedge c)=(a+1)\wedge(c+1)\wedge b\wedge c=(a+1)\wedge b\wedge c$.
$R_{M^-}$: (T) is clear; $((b\vee c)-1)\vee(a\vee c)=(b-1)\vee a\vee c$.
Failures: take $A\in\cA\setminus\{\emptyset,\Omega\}$. $R_T(2\one_A-1)=0$ but $R_T(2\one_A)=0\ne0+1$.
$R_{M^+}(2\one_A)=1$ but $R_{M^+}(2\one_A\vee1)=R_{M^+}(1+\one_A)=2\ne1$. $R_{M^-}(2\one_A)=1$ but
$R_{M^-}(2\one_A\wedge1)=R_{M^-}(\one_A)=0\ne1$. A Choquet quantile maps a function with values $\{a,b\}$ to $a$ or $b$
(Lemma~\ref{lem:basic}(a)), but $R_T(2\one_A-1)=0$ and $R_{M^\pm}(2\one_A)=1$. Monotonicity and the Lipschitz property
follow from those of $\inf$, $\sup$ and of $(a,b)\mapsto(a\vee0)\wedge b$, $(a+1)\wedge b$, $(b-1)\vee a$.
\end{proof}

\begin{proof}[Proof of Remark~\ref{rem:trivial}]
(M$^+$) and (M$^-$) give $R(c)=c$ by Step~0. For (T) and (M$^+$): $R(c)=R(0)+c$; (M$^+$) with $X=0$, $c=0$ gives $R(0)\ge0$,
and with $c=1$ gives $R(0)+1=R(0)\vee1$, so $R(0)=0$. (T) and (M$^-$) are symmetric.
\end{proof}

\begin{proof}[Proof of Corollary~\ref{cor:T4}]
(a) By Theorem~\ref{thm:T4}, $R=I_v$. Ordinality is Lemma~\ref{lem:easy}; monotonicity holds because $X\le Y$ implies
$S_Y\subseteq S_X$; positive homogeneity is ordinality with $\varphi(x)=\lambda x$; comonotonic additivity holds for all
Choquet integrals \citep{Schmeidler1986}, see also \citet[Proposition~5.1]{Denneberg1994} and \citet*[Section~2]{LMW}.
(b) and (c) are explained in the statement.
\end{proof}

\begin{lemma}\label{lem:order}
$\preceq$ is a partial order on $V$ contained in $\le$, $0\preceq a\preceq1$ for all $a\in V$, and $\preceq$ is total if
and only if it equals $\le$ on $V$.
\end{lemma}

\begin{proof}
$a\to a$, so $\preceq$ is reflexive; it is transitive by construction; $a\to b$ implies $a\le b$ since $w$ is
increasing, which gives antisymmetry. $\emptyset\subseteq A\subseteq\Omega$ gives $0\to a\to1$. If $\preceq$ is total and
$a<b$, then $b\preceq a$ would give $b\le a$, so $a\preceq b$.
\end{proof}

\begin{lemma}\label{lem:lawbased}
Let $v$ be a binary capacity on $\cA$. Then $I_v$ is $w$-law-based if and only if $v=h\circ w$ for some $h:V\to\{0,1\}$.
Then $h(0)=0$, $h(1)=1$ and $h$ is $\preceq$-increasing. Conversely, for every $\preceq$-increasing $h:V\to\{0,1\}$ with
$h(0)=0$, $h(1)=1$, $h\circ w$ is a binary capacity. The same holds if the $w$-law is defined through $w(X>x)$.
\end{lemma}

\begin{proof}
($\Rightarrow$) If $w(A)=w(B)$, then $\one_A$ and $\one_B$ have the same $w$-law under either convention, so
$v(A)=I_v(\one_A)=I_v(\one_B)=v(B)$ (Lemma~\ref{lem:basic}(c)); put $h(w(A))=v(A)$. ($\Leftarrow$) If $v=h\circ w$ and
$w(X\ge x)=w(Y\ge x)$ for all $x$, then $\{X\ge x\}\in\cD\iff\{Y\ge x\}\in\cD$, so $I_v(X)=I_v(Y)$; for the $>$-convention
use the $>$-form of Lemma~\ref{lem:basic}(b). Properties of $h$: $h(0)=v(\emptyset)=0$, $h(1)=v(\Omega)=1$, and $a\to b$
witnessed by $A\subseteq B$ gives $h(a)=v(A)\le v(B)=h(b)$; by transitivity $h$ is $\preceq$-increasing. The converse is
immediate.
\end{proof}

\begin{lemma}\label{lem:LR}
For $p\in(0,1]$, $Q^w_p=I_v$ with $v=\one\{w>1-p\}$; for $p\in[0,1)$, $\overline Q^w_p=I_v$ with
$v=\one\{w\ge1-p\}$. The binary capacities of left and right Choquet quantiles of $w$ are exactly $\one_U\circ w$ with
$U$ a $\le$-upset of $V$ such that $1\in U$ and $0\notin U$.
\end{lemma}

\begin{proof}
The identities are immediate from \eqref{eq:Qw} \citep*[see also][after Proposition~1]{LMW}; they correspond to
$U=V\cap(1-p,1]$ and $U=V\cap[1-p,1]$. Conversely, let $U$ be a $\le$-upset with $1\in U$, $0\notin U$ and
$b=\inf U$. If $b\in U$, then $b>0$ and $U=V\cap[b,1]$, which is $\overline Q^w_{1-b}$. If $b\notin U$, then $b<1$ and
$U=V\cap(b,1]$, which is $Q^w_{1-b}$.
\end{proof}

\begin{proof}[Proof of Theorem~\ref{thm:T5}]
(a) By Corollary~\ref{cor:T4}(b) (equivalently \citealp*[Theorem~1]{LMW}), the ordinal maps are exactly the $I_v$; by
Theorem~\ref{thm:T4} the same holds for the maps satisfying (T) and (M$^\pm$). By Lemma~\ref{lem:lawbased}, $I_v$ is
$w$-law-based if and only if $v=\one_U\circ w$ with $U=h^{-1}(1)$ a $\preceq$-upset, $1\in U$, $0\notin U$, and every such
$U$ occurs. Distinct $U$ give distinct $v$ (as $w$ maps $\cA$ onto $V$), hence distinct maps (Lemma~\ref{lem:basic}(c)).

(b) By (a), Lemma~\ref{lem:LR} and Lemma~\ref{lem:basic}(c), (1) holds if and only if every $\preceq$-upset $U$ with $1\in U$,
$0\notin U$ is a $\le$-upset. (2)$\Rightarrow$(1): $\preceq$ equals $\le$ (Lemma~\ref{lem:order}). (1)$\Rightarrow$(2):
let $a<b$ in $V$ be $\preceq$-incomparable; then $a,b\notin\{0,1\}$. $U=\{c\in V:a\preceq c\}$ is a $\preceq$-upset with
$1\in U$, $0\notin U$, $a\in U$ and $b\notin U$, so it is not a $\le$-upset.
\end{proof}

\begin{proof}[Proof of Proposition~\ref{prop:T5examples}]
(a) Let $t=g(r)\in V$ with $t\le w(B)=g(P(B))$. If $t=w(B)$ take $A=B$. Otherwise $r<P(B)$ since $g$ is increasing, and
by Sierpi\'nski's theorem (the range of an atomless probability on the subsets of $B$ is $[0,P(B)]$) there is
$A\subseteq B$ with $P(A)=r$. If $g$ is continuous, every $t\in[0,g(P(B))]$ is some $g(r)$ with $r\in[0,P(B)]$.

(b) $\lambda=\sum_iP_i$ is atomless. By Lyapunov's convexity theorem the range of $\mu=(P_1,\dots,P_n)$ on the trace
$\sigma$-algebra of $B$ is convex, so for each $s\in[0,1]$ there is $A_s\subseteq B$ with $\mu(A_s)=s\mu(B)$. Then
$s\mapsto w(A_s)=\Phi(s\mu(B))$ is continuous from $0$ to $w(B)$, and the intermediate value theorem applies.

(c) For $t=g(j)\le g(|B|)$ take $A=B$ if $t=g(|B|)$, otherwise any $A\subseteq B$ with $|A|=j<|B|$.

Non-examples. For the capacity with $w(\{1\})=\tfrac3{10}$, the value $\tfrac3{10}$ is attained only by $\{1\}$ and
$\tfrac12$ only by $\{2\},\{3\}$, no value lies strictly between them, and $\{1\}\not\subseteq\{2\},\{3\}$; so they are
$\preceq$-incomparable. For $P=(\tfrac12,\tfrac3{10},\tfrac15)$, $V=\{0,\tfrac15,\tfrac3{10},\tfrac12,\tfrac7{10},\tfrac45,1\}$,
$\tfrac15$ is attained only by $\{3\}$ and $\tfrac3{10}$ only by $\{2\}$, so they are incomparable. The upset
$U=\{c:\tfrac15\preceq c\}$ gives $v(A)=1$ if and only if $1\in A$ or $3\in A$, i.e.\ $I_v(X)=X(1)\vee X(3)$, which is
ordinal and $P$-law-based but has $v(\{3\})=1>v(\{2\})=0$ while $P(\{3\})<P(\{2\})$. For $(\tfrac12,\tfrac13,\tfrac16)$ the
values $\tfrac16$ and $\tfrac13$ are incomparable in the same way.
\end{proof}

\subsection{Proofs for Section~\ref{sec:levels_finite}}\label{app:T1}

We use the duality theorem of linear programming in the form: if $\{x\ge0:Mx\le b\}$ and $\{u\ge0:M^\top u\ge c\}$ are
both nonempty, then $\max\{c^\top x:x\ge0,Mx\le b\}$ and $\min\{b^\top u:u\ge0,M^\top u\ge c\}$ are attained and equal
\citep[Corollary~7.1g, applied to the system $\binom{M}{-I}x\le\binom b0$]{Schrijver1986}.

\begin{lemma}\label{lem:K}
\begin{enumerate}[label=(\roman*),nosep]
\item $K$ is convex, and $0\le q'\le q\in K$ implies $q'\in K$.
\item For $A\in\cM$ let $u^A=\frac1{|A|-1}\one_A$ if $|A|\ge2$ and $u^A=2\one_A$ if $|A|=1$. Then $u^A\in K$ and
$u^A(A)=u^A(\Omega)>1$.
\item If $\cD$ is covering, $K\subseteq[0,1]^\Omega$. If $\omega_0$ lies in no null set, $q+t\one_{\{\omega_0\}}\in K$ for
all $q\in K$, $t\ge0$.
\end{enumerate}
\end{lemma}

\begin{proof}
(i) is clear. (ii) If $|A|\ge2$, $u^A(B)=|A\cap B|/(|A|-1)\le1$ for $B\in\cB$. If $A=\{\omega\}$, $\omega$ lies in no null
set, so $u^A(B)=0$. (iii) If $\omega\in B\in\cB$ then $q_\omega\le q(B)\le1$; adding mass at a state in no null set does
not change any $q(B)$.
\end{proof}

For $A\in\cM$ let $\kappa'(A)=\sup\{q(\Omega):q\in K,\ q(A)\ge1\}$ $(P_A)$. It is feasible by Lemma~\ref{lem:K}(ii), and
$\kappa'(A)\ge u^A(\Omega)>1$.

\begin{lemma}\label{lem:duality}
Let $A\in\cM$. (i) If $\cD$ is not covering, then $\kappa'(A)=+\infty$, $(D_A)$ is infeasible, and $\tau^*(\Omega)=+\infty$.
(ii) If $\cD$ is covering, then $(P_A)$ and $(D_A)$ have optimal solutions, $\kappa'(A)=\kappa(A)$,
$1<\kappa(A)\le\tau^*(\Omega)<\infty$, and $\tau^*(\Omega)=\max\{q(\Omega):q\in K\}$.
\end{lemma}

\begin{proof}
$(P_A)$ is $\max\{\one^\top q:q\ge0,\ \one_B^\top q\le1\ (B\in\cB),\ -\one_A^\top q\le-1\}$; its symmetric dual has variables
$y_B\ge0$, $z\ge0$, objective $\sum_By_B-z$ and constraints $\sum_By_B\one_B(\omega)-z\one_A(\omega)\ge1$: this is $(D_A)$.
(i) At a state $\omega_0$ in no null set the constraint of $(D_A)$ reads $-z\one_A(\omega_0)\ge1$, which is impossible, and
that of $\tau^*$ reads $0\ge1$; by Lemma~\ref{lem:K}(iii), $u^A+t\one_{\{\omega_0\}}$ is feasible for every $t\ge0$.
(ii) $(D_A)$ is feasible with $y\equiv1$, $z=0$; duality gives $\kappa'(A)=\kappa(A)$, both attained. A fractional cover $y$
gives the feasible point $(y,0)$, so $\kappa(A)\le\tau^*$. The programme $\max\{q(\Omega):q\in K\}$ is feasible and its dual
is the $\tau^*$-programme.
\end{proof}

For $\alpha\in(0,1)$, $Q\mapsto q=Q/\alpha$ maps $\cP_\alpha(\cD)$ bijectively onto $\{q\in K:q(\Omega)=1/\alpha\}$, and
$Q(A)>\alpha$ if and only if $q(A)>1$. By Lemma~\ref{lem:reduction},
\begin{equation}\label{eq:Lambda}
\Lambda(v)=\bigcap_{A\in\cM}S_A,\qquad S_A=\{\alpha\in(0,1):\ \exists q\in K,\ q(A)>1,\ q(\Omega)=1/\alpha\}.
\end{equation}

\begin{lemma}\label{lem:SA}
Let $A\in\cM$. If $\cD$ is not covering, $S_A=(0,1)$. If $\cD$ is covering, $S_A=(1/\kappa(A),1)$ if every optimal $q$ of
$(P_A)$ has $q(A)=1$, and $S_A=[1/\kappa(A),1)$ if some optimal $q$ has $q(A)>1$.
\end{lemma}

\begin{proof}
Let $\Theta=\{q(\Omega):q\in K,\ q(A)>1\}$; $\alpha\in S_A$ if and only if $1/\alpha\in \Theta$. $\Theta$ is convex (a linear image of a
convex set) and $\Theta\subseteq(1,\infty)$. $\inf \Theta=1$: for small $\varepsilon>0$, $q=\frac{1+\varepsilon}{u^A(A)}u^A\in K$ has
$q(A)=q(\Omega)=1+\varepsilon$. $\sup \Theta=\kappa'(A)$: ``$\le$'' is clear; for ``$\ge$'' take $q$ feasible for $(P_A)$ and
$q_\lambda=(1-\lambda)q+\lambda u^A\in K$, which has $q_\lambda(A)>1$ for $\lambda\in(0,1]$ and $q_\lambda(\Omega)\to q(\Omega)$
as $\lambda\downarrow0$. So $\Theta$ is $(1,\kappa'(A))$ or $(1,\kappa'(A)]$, the right end being included if and only if
$\kappa'(A)<\infty$ and some optimal $q$ of $(P_A)$ has $q(A)>1$. Now apply Lemma~\ref{lem:duality}.
\end{proof}

\begin{proof}[Proof of Theorem~\ref{thm:T1a}]
(a) If each $A\in\cM$ is certified by $Q_A$, then $\bar w=\max_AQ_A$ satisfies $\bar w(S)\le\alpha$ for $S\in\cD$ and
$\bar w(S)\ge Q_A(A)>\alpha$ for $S\supseteq A$; so $\cD=\cD_\alpha(\{Q_A\})$ and Lemma~\ref{lem:reduction}(a) applies; the
same holds for $\cP_\alpha(\cD)$, which contains every $Q_A$. Conversely, a representing $\cP$ lies in $\cP_\alpha(\cD)$ and
contains, for each $A$, some $Q$ with $Q(A)>\alpha$. That $\cP_\alpha(\cD)$ is the largest representing set is
Lemma~\ref{lem:reduction}(b).

(b) \emph{Up-closure.} Let $Q$ certify $A$ at $a$, $a'\in(a,1)$, $\omega\in A$, $t=(1-a')/(1-a)$ and
$Q'=tQ+(1-t)\delta_\omega$. Then $Q'(B)\le ta+(1-t)=a'$ for $B\in\cD$ and $Q'(A)>ta+1-t=a'$. \emph{Lower end.} Certification at
$a$ makes $(Q,a)$ feasible for $\alpha_A$, so $a\ge\alpha_A$; the minimum in \eqref{eq:alphaA} exists because the feasible
set is nonempty (see below) and compact. \emph{Every $a\in(\alpha_A,1)$ is certified.} Let $U_A$ be the uniform probability
on $A$; every $B\in\cD$ has $B\not\supseteq A$, so $U_A(B)\le1-1/|A|$. If $\alpha_A=1-1/|A|$, $U_A$ certifies at $\alpha_A$.
Otherwise let $(Q_0,\alpha_A)$ be optimal and $Q_t=tQ_0+(1-t)U_A$; then
$Q_t(B)\le t\alpha_A+(1-t)(1-1/|A|)=:a_t$ and $Q_t(A)\ge t\alpha_A+(1-t)>a_t$, and $a_t$ covers $(\alpha_A,1-1/|A|]$ as $t$
runs over $[0,1)$.

(c) By (a), $\Lambda(v)$ is the intersection over the finitely many $A\in\cM$ of the sets in (b), which gives the form of
$\Lambda(v)$ with left end $\max_A\alpha_A$; and $\alpha_A\le1-1/|A|$ by the uniform prior. By Theorem~\ref{thm:T1dual},
$\alpha_A=0$ for all $A$ if $\cD$ is not covering, and $\alpha_A=1/\kappa(A)>0$ for all $A$ if it is; if $\alpha^*=0$, each
set in (b) is $(0,1)$, so $\Lambda(v)=(0,1)$.
\end{proof}

\begin{proof}[Proof of Theorem~\ref{thm:T1dual}]
By Lemma~\ref{lem:groups}(c) with $G=\{A\}$: $W_{\{A\}}\ne\emptyset$ (take $Q$ uniform on $A$ and $a=1-1/|A|$, or
$Q=\delta_\omega$ and $a=0$ if $A=\{\omega\}$), the programme $\kappa(\{A\})$ is $(D_A)$, and the constraints in
\eqref{eq:alphaA} force $a\in[0,1]$, so $\alpha_A=c_{\{A\}}=1/\kappa(A)$. The remaining claims are
Lemma~\ref{lem:duality}.
\end{proof}

\begin{lemma}\label{lem:endpoint}
Let $\cD$ be covering and $A\in\cM$. The following are equivalent: (a) some optimal $q$ of $(P_A)$ has $q(A)>1$
(equivalently $1/\kappa(A)\in S_A$); (b) every optimal $(y,z)$ of $(D_A)$ has $z=0$. If they hold, $\kappa(A)=\tau^*(\Omega)$.
\end{lemma}

\begin{proof}
(a)$\Rightarrow$(b). Let $q$ be optimal with $q(A)>1$ and $(y,z)$ optimal, both of value $\kappa=\kappa(A)$. Then
\[
\kappa=\sum_\omega q_\omega\le\sum_\omega q_\omega\Big(\sum_By_B\one_B(\omega)-z\one_A(\omega)\Big)=\sum_By_Bq(B)-z\,q(A)
\le\kappa-z(q(A)-1),
\]
using $q(B)\le1$ and $\sum_By_B=\kappa+z$; so $z=0$. Under (b), an optimal $(y,0)$ is a fractional cover of value $\kappa(A)$, so $\tau^*\le\kappa(A)\le\tau^*$.

(b)$\Rightarrow$(a), by contraposition: assume every optimal $q$ of $(P_A)$ has $q(A)=1$. If $\kappa(A)<\tau^*$, any optimal
$(y,z)$ has $z>0$. Let $\kappa(A)=\tau^*=:\tau$ and consider $(L)$: $\max\{q(A):q\in K,\ q(\Omega)\ge\tau\}$. Its feasible set
is $\{q\in K:q(\Omega)=\tau\}$; it contains an optimal $\bar q$ of $(P_A)$, and every feasible $q$ with $q(A)\ge1$ is optimal
for $(P_A)$, hence has $q(A)=1$. So the value of $(L)$ is $1$. Its dual is
$(L^*)$: $\min\{\sum_By_B-\tau u:\ y\ge0,u\ge0,\ \sum_By_B\one_B(\omega)-u\ge\one_A(\omega)\ \forall\omega\}$, which is
feasible ($y\equiv1$, $u=0$). By duality there is $(\hat y,\hat u)$ feasible for $(L^*)$ with $\sum_B\hat y_B-\tau\hat u=1$. Let $y^*$
be an optimal fractional cover and, for $t>0$, $y'=(y^*+t\hat y)/(1+t\hat u)$, $z'=t/(1+t\hat u)>0$. Then
$\sum_By'_B\one_B(\omega)\ge(1+t(\hat u+\one_A(\omega)))/(1+t\hat u)=1+z'\one_A(\omega)$, and
$\sum_By'_B-z'=(\tau+t(1+\tau\hat u)-t)/(1+t\hat u)=\tau$. So $(y',z')$ is optimal for $(D_A)$ with $z'>0$.
\end{proof}

\begin{proof}[Proof of Theorem~\ref{thm:T1c}]
If $\cD$ is not covering, $\alpha^*=0\notin\Lambda(v)$. Let $\cD$ be covering and $\kappa_{\min}=\min_A\kappa(A)$. By
\eqref{eq:Lambda}, $\alpha^*\in\Lambda(v)$ if and only if $\alpha^*\in S_A$ for all $A$. If $\kappa(A)>\kappa_{\min}$ then
$\alpha^*>1/\kappa(A)$ and $\alpha^*\in S_A$; if $\kappa(A)=\kappa_{\min}$, then $\alpha^*\in S_A$ if and only if (b) of
Lemma~\ref{lem:endpoint} holds. This is (C3). (C3)$\Rightarrow$(C1): by Lemma~\ref{lem:endpoint}, $\kappa_{\min}=\tau^*$;
since $\kappa(A)\le\tau^*$ for all $A$, all $\kappa(A)=\tau^*$ and (C3) applies to every $A$. For the reformulation: if
$\kappa(A)=\tau^*$, the feasible $(y,z)$ with $\sum y-z\le\tau^*$ are exactly the optimal ones; conversely, if that maximum
of $z$ is $0$, every optimal $(y,z)$ has $z=0$ and Lemma~\ref{lem:endpoint} gives $\kappa(A)=\tau^*$. The maximum exists:
the set contains $(y^*,0)$, and testing its constraints against $u^A$ gives $z(u^A(A)-1)\le\tau^*-u^A(\Omega)$, while
$0\le\sum y\le\tau^*+z$. (C1)$\Rightarrow$(C3) is immediate. (C1)$\Leftrightarrow$(C2): under (C1),
Lemma~\ref{lem:endpoint} gives an optimal $q$ with $q(A)>1$ and $q(\Omega)=\kappa(A)=\tau^*$. Conversely, a $q$ as in (C2)
is feasible for $(P_A)$ with value $\tau^*\ge\kappa(A)$, so it is optimal and Lemma~\ref{lem:endpoint} gives (C1). The
second form of (C2) is the scaling $Q=q/\tau^*$. Under these conditions $\kappa_{\min}=\tau^*$, so $\alpha^*=1/\tau^*$.
Finally, (C4): when $\cD$ is covering, $\alpha^*>0$, and by Theorem~\ref{thm:T1a}(a),(b) $\alpha^*\in\Lambda(v)$ if and only
if every $A$ with $\alpha_A=\alpha^*$ is certified at $\alpha^*$ (those with $\alpha_A<\alpha^*$ are), i.e.\ has a positive
margin; the maximum exists since $\cP_{\alpha^*}(\cD)$ is nonempty and compact.
\end{proof}

\begin{proof}[Proof of the claims in Examples~\ref{ex:T1m5}--\ref{ex:T1small}]
Example~\ref{ex:T1m5}: the null sets are the subsets of $24,34,15,35$; the non-null pairs are $12,13,14,23,25,45$, all
singletons are null, and every triple contains a non-null pair. The packing $q=(1,1,1,0,0)$ has $q(B)\le1$ on $\cB$ and
$q(\Omega)=3$, and $24,34,15$ cover $\Omega$, so $\tau^*=3$. For $A\ne45$, $q(A)\ge1$, so $\kappa(A)=3$ by
Lemma~\ref{lem:duality}. For $A=45$, the given $(y,z)$ covers states $1,\dots,5$ with $1,1,1,\tfrac32,\tfrac32$ and has value
$3-\tfrac12$; the packing $\tfrac12\one_\Omega$ is feasible for $(P_A)$ with value $\tfrac52$. Example~\ref{ex:T1m4}: the
bound on $q(\Omega)$ is in the text; for $A=14$ the dual $(y,z)=((2,1,1),1)$ covers the states with $2,1,1,2\ge1+z\one_A$ and
has value $3$, and $\cP_{1/3}(\cD)$ is the singleton given because $Q(1),Q(24),Q(34)\le\tfrac13$ forces equality and
$Q(4)=0$. Example~\ref{ex:T1small} is immediate from Theorem~\ref{thm:T1c}.
\end{proof}

\subsection{Proofs for Section~\ref{sec:priors}}\label{app:T2}

\begin{proof}[Proof of Lemma~\ref{lem:groups}]
(a) If $Q_1,\dots,Q_r$ represent $I_v$, the bundles $G_j=\{A\in\cM:Q_j(A)>\alpha\}$ cover $\cM$ by (R2), and each nonempty
$G_j$ is in $\fF(\alpha)$ by (R1). An infinite representing set contains a finite one (choose one prior for each
$A\in\cM$). Conversely, priors witnessing $G_j\in\fF(\alpha)$ with $\bigcup_jG_j=\cM$ satisfy (R1) and (R2).

(b) $F_G$ is the projection of the convex set $\{(Q,\alpha):Q(B)\le\alpha<Q(A)\}$. Let $\alpha_1\in F_G$ be witnessed by $Q_1$,
and $(Q_0,c_G)\in W_G$. For $\lambda\in[0,1)$, $Q_\lambda=\lambda Q_0+(1-\lambda)Q_1$ and
$\alpha_\lambda=\lambda c_G+(1-\lambda)\alpha_1$ satisfy $Q_\lambda(B)\le\alpha_\lambda<Q_\lambda(A)$; so
$(c_G,\alpha_1]\subseteq F_G$, and similarly $[\alpha_1,d_G)\subseteq F_G$. If $\alpha\in F_G$ is witnessed by $Q$, then
$(Q,\alpha+\eta)\in W_G$ for small $\eta>0$, so $d_G>\alpha$; hence $d_G\notin F_G$. If $Q^*$ witnesses $c_G\in F_G$ and
$c_G>\alpha_0$, mixing $Q^*$ with a minimiser $Q'$ of $\max_BQ(B)$ produces $(Q_\lambda,\alpha_\lambda)\in W_G$ with
$\alpha_\lambda=(1-\lambda)c_G+\lambda\alpha_0<c_G$ for small $\lambda>0$, a contradiction. Finally
$W_{\{A\}}\subseteq\{(Q,\alpha):\max_BQ(B)\le\alpha\}$ gives $c_{\{A\}}\ge\alpha_0$, and $\alpha^*=\max_Ac_{\{A\}}$ by (c).

(c) Weak duality: $1=\sum_\omega Q(\omega)\le\sum_\omega Q(\omega)\big(\sum_By_B\one_B(\omega)-\sum_Az_A\one_A(\omega)\big)
=\sum_By_BQ(B)-\sum_Az_AQ(A)\le\alpha(\sum y-\sum z)$. Strong duality: the linear programme
$\min\{\alpha:Q\ge0,\ \sum_\omega Q(\omega)=1,\ Q(B)\le\alpha,\ \alpha\le Q(A)\}$ is feasible and bounded, and its dual is
$\max\{t:\sum_By_B\one_B-\sum_Az_A\one_A\ge t\one_\Omega,\ \sum_By_B-\sum_Az_A=1,\ y,z\ge0\}$. If the optimal $t$ is positive,
dividing by $t$ gives $c_G=1/\kappa(G)$. If $t\le0$, then $c_G=0$, and $\kappa(G)=+\infty$ because a feasible $(y,z)$ would
give $c_G>0$ by weak duality. Strict form: if some $z_A>0$ and $Q(A)>\alpha$ for all $A\in G$, then
$\sum_Az_AQ(A)>\alpha\sum_Az_A$, so the last inequality in the weak-duality chain is strict.

(d) If $\hat G=\emptyset$ and $Q(A)>\alpha$ for all $A\in G$, then $1\le\sum_AQ(A^c)<|G|(1-\alpha)$. If $Q$ witnesses
$\alpha\in F_G$, its restriction $\nu$ to $\Omega\setminus\hat G$ satisfies $\nu(A\setminus\hat G)=Q(A)-Q(\hat G)>\alpha-Q(\hat G)\ge Q(S\cup\hat G)-Q(\hat G)
=\nu(S)$ for $S\in\cD/\hat G$; so $G$ is separable. Conversely let $\nu$ separate. If $\hat G=\emptyset$, $Q=\nu/\nu(\Omega)$ and any
$\alpha$ strictly between $\max_{S\in\cD}Q(S)$ and $\min_{A\in G}Q(A)$ lies in $F_G$. Let $\hat G\ne\emptyset$; we show
$1-\varepsilon\in F_G$ for small $\varepsilon>0$. If $\hat G\notin\cD$, the uniform $Q$ on $\hat G$ has $Q(A)=1$ and $Q(B)\le1-1/|\hat G|$ for
$B\in\cD$. If $\hat G\in\cD$, scale $\nu$ so that $\nu(A\setminus\hat G)\ge\nu(S)+1$, let $N=\nu(\Omega\setminus\hat G)$,
$s=\max_{S\in\cD/\hat G}\nu(S)$ (so $N\ge s+1$), $\gamma=1/(N-s)$, and $Q=\varepsilon\gamma\nu$ on $\Omega\setminus\hat G$,
$Q(\omega)=(1-\varepsilon\gamma N)/|\hat G|$ for $\omega\in\hat G$. For $A\in G$, $Q(A^c)=\varepsilon\gamma(N-\nu(A\setminus\hat G))<\varepsilon$. For
$B\in\cD$ with $B\supseteq\hat G$, $Q(B^c)=\varepsilon\gamma(N-\nu(B\setminus\hat G))\ge\varepsilon$. For $B\in\cD$ with $B\not\supseteq\hat G$,
$Q(B^c)\ge\min_{\omega\in\hat G}Q(\omega)\ge\varepsilon$ for small $\varepsilon$. So $d_G=1$, and $F_G\supseteq(c_G,1)$ by (b).

(e) If $Q$ witnesses a level, so does each $Q\circ h$, $h\in H$, since $h$ preserves $\cD$ and $G$; average over $H$.
\end{proof}

\begin{proof}[Proof of Proposition~\ref{prop:nonmono}]
(a) $\cM=\{12,13,16,245,345\}$. \emph{Null sets:} $\cB=\{145,2346,2356,456\}$. These contain no member of $\cM$. If $S\in\cD$
contains $1$, then $2,3,6\notin S$ and $S\subseteq145$; if $1\notin S$ and $4,5\in S$, then $2,3\notin S$ and $S\subseteq456$;
otherwise $S\subseteq2356$ or $S\subseteq2346$. \emph{$\alpha^*=\tfrac12$:} $145$ and $2346$ partition $\Omega$, so
$\alpha_0\ge\tfrac12$; the priors $(\tfrac12,0,0,0,0,\tfrac12)$ (for $12,13,16$), $(\tfrac12,\tfrac12,0,0,0,0)$ (for $245$) and
$(\tfrac12,0,\tfrac12,0,0,0)$ (for $345$) give $\alpha_A\le\tfrac12$. At $\alpha=\tfrac12$, $Q(145)+Q(2346)=1$ forces
$Q(145)=\tfrac12$, then $Q(2356)+Q(145)=1+Q(5)\le1$ forces $Q(5)=0$, so $Q(245)\le Q(2346)\le\tfrac12$: $\alpha^*$ is not
attained. \emph{Pairs.} For $\alpha\ge\tfrac12$ two disjoint sets cannot both exceed $\alpha$; the disjoint pairs are
$16|245$, $16|345$, $12|345$, $13|245$, so every $G\in\fF(\alpha)$ is a clique of the remaining intersection graph, whose only
clique with three or more vertices is $G_1=\{12,13,16\}$. \emph{The late pair $G_2=\{245,345\}$.} The certificate of
Example~\ref{ex:guide} (state values $1,1,1,1,1,\tfrac43$) has value $\tfrac73-\tfrac23=\tfrac53$ and positive bonuses, so by
Lemma~\ref{lem:groups}(c) (strict form) one prior serves $G_2$ only if $\alpha>\tfrac35$; the uniform prior on $12345$ attains
$\tfrac35$, so $c_{G_2}=\tfrac35$; $\tfrac1{20}(0,3,3,7,7,0)$ witnesses $\tfrac45\in F_{G_2}$; and $\hat G_2=45\ne\emptyset$, so
$F_{G_2}=(\tfrac35,1)$ by Lemma~\ref{lem:groups}(b),(d). \emph{The bundle $G_1$} ($\hat G_1=\{1\}$):
$(\tfrac12,0,0,0,0,\tfrac12)$ attains $\tfrac12$, and $\tfrac1{12}(9,1,1,0,0,1)$ witnesses $\tfrac45$, so
$F_{G_1}\supseteq(\tfrac12,1)$; likewise every singleton bundle. \emph{Values.} The covers $G_1,\{245\},\{345\}$ and $G_1,G_2$
give $k\le3$ on $(\tfrac12,1)$ and $k\le2$ on $(\tfrac35,1)$. $\cD$ is not weighted
($\one_{12}+\one_{345}=\one_{145}+\one_{23}$ with $145,23\in\cD$), so $k\ge2$ by Proposition~\ref{prop:ii}(a). For
$\alpha\in(\tfrac12,\tfrac35]$, a cover by two bundles in $\fF(\alpha)$ would contain $G_1$ and a bundle containing $G_2$, but
$\alpha\notin F_{G_2}$.

(b) $\cM=\{12,345,346\}$. The maximal null sets are $134$, $234$, $1356$, $2356$, $1456$ and $2456$ (one of $1,2$ or neither,
together with a maximal subset of $3456$ avoiding $345$ and $346$). \emph{Upper bounds.} $Q_{12}=(\tfrac12,\tfrac12,0,0,0,0)$
gives mass $\tfrac12$ to every $B\in\cB$ and $1$ to $12$. $Q_{345}=(5,5,6,6,6,0)/28$ gives $\tfrac{17}{28}<\tfrac58$ to every
$B\in\cB$ and $\tfrac{18}{28}>\tfrac58$ to $345$; $Q_{346}$ is obtained by exchanging states $5$ and $6$. So
$k(v,\tfrac58)\le3$. The prior $Q^*=(0,0,\tfrac13,\tfrac13,\tfrac16,\tfrac16)$ gives $\tfrac23$ to every $B\in\cB$ and
$\tfrac56$ to $345$ and $346$, so $\{Q_{12},Q^*\}$ represents at $\tfrac34$ and $k(v,\tfrac34)\le2$. \emph{Lower bounds.}
$12$ is disjoint from $345$ and $346$, so for $\alpha\ge\tfrac12$ no prior serves $12$ together with either; hence $k\ge2$.
The identity
\[
\one_{134}+\one_{234}+\tfrac32\big(\one_{2356}+\one_{1456}\big)-\tfrac12\big(\one_{345}+\one_{346}\big)=\tfrac52\one_\Omega
\]
has four null sets on the left. If one prior $Q$ served $\{345,346\}$ at level $\alpha$, integrating would give
$\tfrac52=\sum_By_BQ(B)-\tfrac12(Q(345)+Q(346))<5\alpha-\alpha$, since $Q(B)\le\alpha$ and $Q(345),Q(346)>\alpha$; so
$\alpha>\tfrac58$ strictly (this is the strict form of Lemma~\ref{lem:groups}(c)). So $k(v,\tfrac58)\ge3$.

(c) $\cM=\{123,124,125,346,356\}$. The sets $2345$, $1456$, $136$, $236$, $1345$, $126$ are null. \emph{Lower bound
$k\ge4$ on $(\tfrac12,\tfrac58]$.} The four sets $124,125,346,356$ must be served by four different priors: $124|356$ and
$125|346$ are disjoint; $\one_{2345}+\one_{1456}\ge\one_{124}+\one_{346}$ and
$\one_{2345}+\one_{1456}\ge\one_{125}+\one_{356}$ show that these pairs cannot both exceed $\alpha$; and the identities
\begin{gather*}
\tfrac32\one_{2345}+\one_{136}+\one_{236}+\tfrac32\one_{1456}-\tfrac12(\one_{346}+\one_{356})=\tfrac52\one_\Omega,\\
\one_{1345}+\tfrac32\one_{2345}+2\cdot\one_{126}+\tfrac12\one_{1456}-\tfrac12(\one_{124}+\one_{125})=\tfrac52\one_\Omega
\end{gather*}
show, exactly as in (b) with strict inequality, that one prior serves $\{346,356\}$ or $\{124,125\}$ only if
$\tfrac52<4\alpha$, i.e.\ $\alpha>\tfrac58$. \emph{Upper bound at $\tfrac58$.} The four priors
\[
\tfrac1{16}(4,4,3,3,0,2),\qquad \tfrac18(2,2,1,0,2,1),\qquad \tfrac18(1,1,2,2,0,2),\qquad \tfrac18(1,1,2,0,2,2)
\]
give every null set mass at most $\tfrac58$ and give mass $\tfrac{11}{16}$ to $123$ and $124$, $\tfrac34$ to $125$, $\tfrac34$ to
$346$ and $\tfrac34$ to $356$, respectively. So $k(v,\tfrac58)=4$. \emph{The value $2$ on $(\tfrac58,1)$.} The priors
$\tfrac18(2,2,1,1,1,1)$ and $\tfrac18(1,1,2,1,1,2)$ give every null set mass at most $\tfrac58$ and give mass $\tfrac58$ to each
of $123,124,125$, respectively to each of $346,356$; so the bundles $\{123,124,125\}$ and $\{346,356\}$ have $c_G\le\tfrac58$.
At $\alpha=\tfrac34$ the priors $\tfrac1{10}(4,3,1,1,1,0)$ and $\tfrac16(0,0,2,1,1,2)$ give every null set mass at most
$\tfrac7{10}$ and $\tfrac23$ respectively, and mass $\tfrac45$ to each of $123,124,125$, respectively $\tfrac56$ to each of
$346,356$; so both bundles have $F_G\ne\emptyset$. Their intersections are $12$ and $36$, nonempty, so by
Lemma~\ref{lem:groups}(b),(d) both are served on $(\tfrac58,1)$ and $k\le2$ there. $\cD$ is not weighted
($\one_{123}+\one_{346}\le\one_{2345}+\one_{136}$), so $k\ge2$.
\end{proof}

\begin{proof}[Proof of Proposition~\ref{prop:i}]
(a) By Lemma~\ref{lem:groups}(b), on $(\alpha^*,1)$ the family $\fF(\alpha)=\{G:F_G\ne\emptyset,\ c_G<\alpha<d_G\}$ is constant
between consecutive points of $\{c_G,d_G\}$, and at such a point it is contained in the families on either side. Apply
Lemma~\ref{lem:groups}(a). (b) For $\alpha^\sharp<\alpha<\beta$, $\fF(\alpha)=\{G:F_G\ne\emptyset,\ \alpha<d_G\}\supseteq\fF(\beta)$.
(c) $F_G\ne\emptyset$ if and only if some weighted game $\{S:Q(S)>\alpha\}$ contains $G$ and is disjoint from $\cD$; so every
cover counted by $k(v,\alpha)$ is a representation of the non-null family as a union of weighted games.
\end{proof}

\begin{proof}[Proof of Proposition~\ref{prop:ii}]
(a) $\cD=\{S:Q(S)\le\alpha\}$ by Lemma~\ref{lem:reduction}. (b) If $\cD=\{S:\mu(S)\le q\}$ with $\mu\ge0$, then
$\mu(\Omega)>q\ge0$; $Q=\mu/\mu(\Omega)$ and any $\alpha$ strictly between $\max_{S\in\cD}Q(S)$ and $\min_{S\notin\cD}Q(S)$ give
$\alpha\in F_\cM$. The rest follows from Lemma~\ref{lem:groups}(a)--(c). (c) If $F_\cM\supseteq(\alpha^*,\alpha^*+\delta)$,
then $c_\cM\le\alpha^*$. Conversely, let $F_\cM\ne\emptyset$ and $c_\cM\le\alpha^*$. Since
$F_\cM\subseteq\{\alpha:k<\infty\}\subseteq[\alpha^*,1)$ and $(c_\cM,d_\cM)\subseteq F_\cM$ with $c_\cM<d_\cM$, we get
$d_\cM>\alpha^*$ and $F_\cM\supseteq(\alpha^*,d_\cM)$. As $\kappa(\cM)\le\kappa(A)$ always (set the other bonuses to $0$),
$c_\cM\le\alpha^*$ is equivalent to $\kappa(\cM)=\min_A\kappa(A)$.
\end{proof}

\subsection{Proofs for Section~\ref{sec:general}}\label{app:T3}

\begin{proof}[Proof of Proposition~\ref{prop:remark}]
By Lemma~\ref{lem:reduction}, $\cD=\bigcap_{Q\in\cP}\{A:Q(A)\le\alpha\}$ for a nonempty set $\cP$ of countably additive
probabilities. If $A_j\uparrow A$ with $A_j\in\cD$, continuity from below gives $Q(A)=\lim_jQ(A_j)\le\alpha$ for each $Q$.
\end{proof}

\begin{lemma}\label{lem:classical}
For every countably additive probability $\mu$ on the Borel sets of $[0,1]$ there is a meagre Borel set $M$ with $\mu(M)=1$.
\end{lemma}

\begin{proof}
The set $E$ of atoms of $\mu$ is countable, hence a meagre Borel set. $\mu_c(B)=\mu(B\setminus E)$ is a finite atomless
measure. Let $(d_k)$ enumerate $\mathbb Q\cap[0,1]$ and $J(d,r)=(d-r,d+r)\cap[0,1]$. Since $J(d,1/j)\downarrow\{d\}$ and
$\mu_c(\{d\})=0$, there are $r_{n,k}>0$ with $\mu_c(J(d_k,r_{n,k}))<2^{-n-k}$. Then $U_n=\bigcup_kJ(d_k,r_{n,k})$ is relatively
open and dense with $\mu_c(U_n)\le2^{-n}$, so $M_c=\bigcup_n([0,1]\setminus U_n)$ is a meagre $F_\sigma$ set with
$\mu_c(M_c)=\mu_c([0,1])$. With $M=M_c\cup E$, $\mu(M)\ge\mu(E)+\mu_c(M_c)=\mu(E)+\mu([0,1]\setminus E)=1$.
\end{proof}

\begin{proof}[Proof of Proposition~\ref{prop:meagre}]
(i) $\cD_{\rm m}$ is a null family, so Lemma~\ref{lem:basic}(b) applies. (ii) A countable union of meagre sets is meagre.
(iii) For a countably additive $Q$, Lemma~\ref{lem:classical} gives $M\in\cD_{\rm m}$ with $Q(M)=1>\alpha$, so
$Q\notin\cP^{\ca}_\alpha(\cD_{\rm m})$, and Lemma~\ref{lem:reduction}(b) applies.
\end{proof}

\begin{lemma}\label{lem:LP}
Let $\cF_0$ be the finite algebra generated by $A,B_1,\dots,B_r\in\cF$, with nonempty atoms $a_1,\dots,a_N$.
\begin{enumerate}[label=(\roman*),nosep]
\item $\{(Q(a_1),\dots,Q(a_N)):Q\in\ba(\cF)\}$ is the simplex $\Delta_N$, and each of its points is attained by a finitely
supported countably additive probability. Hence $\mg_\alpha(A;\fB)+\alpha$ is the value of the linear programme
$\max\{\sum_{i:a_i\subseteq A}q_i:\ q\in\Delta_N,\ \sum_{i:a_i\subseteq B_j}q_i\le\alpha\ (j\le r)\}$, attained by a finitely
supported countably additive probability when feasible.
\item $\mg_\alpha(A;\fB)+\alpha=\inf\{t+\alpha\sum_jy_j:\ t\in\R,\ y\in\R^r_{\ge0},\ t+\sum_jy_j\one_{B_j}\ge\one_A\text{ on }\Omega\}$,
both sides being $-\infty$ when the programme in (i) is infeasible.
\end{enumerate}
\end{lemma}

\begin{proof}
(i) Atom masses of $Q\in\ba(\cF)$ are nonnegative and sum to $1$; conversely $\sum_iq_i\delta_{\omega_i}$ with $\omega_i\in a_i$
realises $q$. (ii) The functions involved are constant on atoms; the displayed minimisation is the dual of (i), which is always
feasible ($t=1$, $y=0$); apply linear programming duality.
\end{proof}

\begin{lemma}\label{lem:compact}
$\ba(\cF)$ is compact as a subset of $[0,1]^\cF$ with the product topology, and $\{Q:Q(B)\le c\}$, $\{Q:Q(B)\ge c\}$ are
closed in it.
\end{lemma}

\begin{proof}
Tychonoff's theorem; $\ba(\cF)$ is cut out by the closed conditions $Q(\Omega)=1$ and $Q(A\cup B)=Q(A)+Q(B)$ for disjoint
$A,B$, each involving finitely many coordinates.
\end{proof}

\begin{proof}[Proof of Theorem~\ref{thm:fa}]
\emph{$s_\alpha\le\alpha+\delta_\alpha$.} Each $Q\in\cP^{\ba}_\alpha(\cD)$ is feasible for every finite $\fB$.
\emph{$s_\alpha\ge\alpha+\delta_\alpha$ with attainment.} Trivial if $\delta_\alpha(A)=-\infty$. Otherwise let
$c=\alpha+\delta_\alpha(A)$ and $K_\fB=\{Q\in\ba(\cF):Q(B)\le\alpha\ (B\in\fB),\ Q(A)\ge c\}$. Each $K_\fB$ is closed
(Lemma~\ref{lem:compact}) and nonempty (Lemma~\ref{lem:LP}(i): the maximum $\mg_\alpha(A;\fB)+\alpha\ge c$ is attained), and
$K_{\fB_1}\cap\dots\cap K_{\fB_r}\supseteq K_{\fB_1\cup\dots\cup\fB_r}\ne\emptyset$. By compactness some $Q^*$ lies in every
$K_\fB$; taking $\fB=(B)$ for each $B\in\cD$ shows $Q^*\in\cP^{\ba}_\alpha(\cD)$, and $Q^*(A)\ge c$.
\emph{Equivalences.} By Lemma~\ref{lem:reduction}(b), (i) holds if and only if each $A\notin\cD$ has $Q\in\cP^{\ba}_\alpha(\cD)$
with $Q(A)>\alpha$, i.e.\ (by attainment) $s_\alpha(A)>\alpha$, i.e.\ $\delta_\alpha(A)>0$. By Lemma~\ref{lem:LP}(ii),
$\alpha+\delta_\alpha(A)$ is the infimum of $t+\alpha\sum_jy_j$ over all finite families and dual-feasible $(t,y)$, which gives
(ii)$\Leftrightarrow$(iii).
\end{proof}

\begin{proof}[Proof of the claims in Remarks~\ref{rem:cassese} and~\ref{rem:readings}]
For Remark~\ref{rem:cassese}: positive charges $m$ with $m\le\pi_{\cD,\alpha}$ satisfy $m(\Omega)\le\pi_{\cD,\alpha}(\one)\le1$
($t=1$), $-m(\Omega)\le\pi_{\cD,\alpha}(-\one)\le-1$ ($t=-1$) and $m(B)\le\pi_{\cD,\alpha}(\one_B)\le\alpha$ for $B\in\cD$ ($t=0$,
$y=1$); conversely every $Q\in\cP^{\ba}_\alpha(\cD)$ integrates $t+\sum_jy_j\one_{B_j}\ge f$ to $Q(f)\le t+\alpha\sum_jy_j$.
For Remark~\ref{rem:readings}: if $\delta_\alpha(A)\ge\delta$ for all $A\notin\cD$ and $\alpha'\in[\alpha,\alpha+\delta)$, then
$\cP^{\ba}_\alpha(\cD)\subseteq\cP^{\ba}_{\alpha'}(\cD)$ and by attainment each $A\notin\cD$ has $Q\in\cP^{\ba}_\alpha(\cD)$ with
$Q(A)\ge\alpha+\delta>\alpha'$. On a finite $\Omega$, $\cD$ is finite and $\delta_\alpha(A)=\mg_\alpha(A;\cD)$.
\end{proof}

\begin{proof}[Proof of Lemma~\ref{lem:rigid}]
For Borel $C$ and $0\le s\le\lambda(C)$ there is a Borel $C'\subseteq C$ with $\lambda(C')=s$ ($t\mapsto\lambda(C\cap[0,t])$ is
continuous). Let $E$ be Borel with $\varepsilon=\lambda(E)<\tfrac12$ and $L=1-\varepsilon$. For integers $r>s\ge1$ split
$\Omega\setminus E$ into Borel pieces $J_1,\dots,J_r$ of measure $L/r$ and let $C_i=J_i\cup\dots\cup J_{i+s-1}$ (indices modulo $r$).
Each $J_j$ lies in exactly $s$ of the $C_i$, so $\sum_iQ(C_i)=s(1-Q(E))$. If $s/r<\rho=(\tfrac12-\varepsilon)/L$ then
$\lambda(C_i\cup E)<\tfrac12$, so $Q(C_i\cup E)\le\tfrac12$ and $\tfrac r2\ge s(1-Q(E))+rQ(E)$, i.e.\ $Q(E)\le h(s/r)$ with
$h(u)=(\tfrac12-u)/(1-u)$. Since $h$ is continuous and decreasing and rationals $s/r$ approach $\rho$ from below,
$Q(E)\le h(\rho)=\varepsilon$. So $Q(E)\le\lambda(E)$ whenever $\lambda(E)<\tfrac12$; splitting a general $E$ into three pieces
of measure less than $\tfrac12$ gives $Q\le\lambda$, and then $Q(E)=1-Q(E^c)\ge\lambda(E)$.
\end{proof}

\begin{proof}[Proof of Examples~\ref{ex:L1} and~\ref{ex:L2}]
Every $Q$ in $\cP^{\ba}_{1/2}(\cD_{\le})$ or $\cP^{\ba}_{1/2}(\cD_{<})$ satisfies the hypothesis of Lemma~\ref{lem:rigid}, so both sets
equal $\{\lambda\}$, and Theorem~\ref{thm:fa} gives $\delta_{1/2}(A)=\lambda(A)-\tfrac12$. In Example~\ref{ex:L1} take
$A=[0,\tfrac12+\tfrac1n]$. In Example~\ref{ex:L2}, given $\fB=(B_1,\dots,B_r)$ in $\cD_{<}$, let
$\eta=\min(\tfrac12,\min_j(\tfrac12-\lambda(B_j)))>0$ and $Q=(1-\eta)\lambda+\eta\lambda(\cdot\mid A)$; then $Q(B_j)\le\tfrac12$ and
$Q(A)=\tfrac12+\tfrac\eta2$, so $\mg_{1/2}(A;\fB)\ge\eta/2>0$, while $\delta_{1/2}(A)=0$.
\end{proof}

\begin{proof}[Proof of Proposition~\ref{prop:examples_fa}]
(i) If $A\notin\cD_{\rm m}$ and $B_1,\dots,B_r\in\cD_{\rm m}$, then $A\setminus\bigcup_jB_j\ne\emptyset$, and a Dirac measure at a
point of it gives $\mg_\alpha(A;\fB)=1-\alpha$. A $\{0,1\}$-valued prior: $A$ and the sets $\Omega\setminus M$, $M\in\cD_{\rm m}$,
generate a proper filter of $\cF$; extend it to an ultrafilter $\mathcal U$ and let $Q(E)=1$ if $E\in\mathcal U$, $0$ otherwise.
If $\{Q_1,\dots,Q_p\}$ represented $I_{\rm m}$ at level $\alpha$, take $N>p/\alpha$ disjoint nonempty open intervals; each is
non-meagre, so some $Q_i$ gives it mass $>\alpha$, and by pigeonhole one $Q_i$ does so for more than $1/\alpha$ disjoint sets,
so $Q_i(\Omega)>1$. (ii) If $Q\in\cP^{\ba}_\alpha(\cD)$ then $Q(\{x\})\ge1-\alpha$ for every $x$, impossible for
$n>1/(1-\alpha)$ points; the same computation on the atoms $\{x_1\},\dots,\{x_n\}$, $\Omega\setminus\{x_1,\dots,x_n\}$ shows that
the programme of $\fB$ is infeasible. On $[m]$, the uniform prior works for $\alpha\ge1-1/m$, and $Q(\{x\})\ge1-\alpha$ at all
$m$ points is needed.
\end{proof}

\subsection{Proofs for Section~\ref{sec:sharing}}\label{app:T6}

\begin{proof}[Proof of the test after Corollary~\ref{cor:levels}]
If $Q(B)\le a$ for all $B\in\cD$, then $1+zQ(A)\le\sum_By_BQ(B)\le a\sum_By_B\le1+az$, so $Q(A)\le a$.
\end{proof}

\begin{proof}[Proof of Corollary~\ref{cor:levels}]
By \eqref{eq:infconv} the inf-convolution is $I_\cD$. (a) A worst-case VaR of a bounded $X$ is at least $\min X$, so it is never
$-\infty$; with $\cP_1=\{\delta_1\}$, $\cP_2=\{\delta_2\}$, $\{2\}\in\cD_1$ and $\{1\}\in\cD_2$, so $\Omega\in\cD$. (b) is
Theorem~\ref{thm:T1a}; for $\alpha\ge1-1/m$, every $A$ has $\alpha_A\le1-1/|A|\le\alpha$, and if $\alpha_A=1-1/|A|$ the
uniform prior on $A$ certifies at $\alpha_A$. (c) is Theorem~\ref{thm:T1a}(a).
\end{proof}

\begin{proof}[Proof of Lemma~\ref{lem:min}]
$C$ is the only minimal non-null set, and $U_C$ certifies it at $1-1/\ell$. If $Q(B)\le a$ on $\cD$ and $Q(C)>a$, sum over
the $\ell$ null sets $\Omega\setminus\{c\}$, $c\in C$: $\ell-Q(C)\le\ell a$, so $\ell-1\le\ell a$.
\end{proof}

\begin{proof}[Proof of Proposition~\ref{prop:T6answer}]
Example~\ref{ex:3pt} is in the text ($1-2\varepsilon>\varepsilon$ gives the $\cD_i$; $\Omega$ is not a union of two singletons).
On $\{1,2\}$ the null families without $\Omega$ are $\{\emptyset\}$, $\{\emptyset,1\}$, $\{\emptyset,2\}$ and $\{\emptyset,1,2\}$.
In the first three, every minimal non-null set contains a state $\omega$ with $\{\omega\}\notin\cD$, and $\delta_\omega$
certifies it at every level, so $\Lambda=(0,1)$. In the last, $\{1\}\in\cD_i$ and $\{2\}\in\cD_j$; if $i\ne j$ then $\Omega\in\cD$,
so $i=j$ and any $Q\in\cP_i$ gives $1\le2\alpha_i$; hence $\beta\ge\tfrac12$ and $\beta\in\Lambda=[\tfrac12,1)$ by Lemma~\ref{lem:min} (here $\beta<1$ is used).
For one agent, $\cP_1$ itself represents at $\alpha_1$.
\end{proof}

\begin{proof}[Proof of Example~\ref{ex:cycle}]
Since $1-2\varepsilon>\varepsilon$, $\cD_i=\{B:z_i\notin B,\ \text{no two cyclically adjacent }c_j,c_{j+1}\in B\}$. If
$B\not\supseteq C=\{c_0,\dots,c_{\ell-1}\}$, then $B\cap C$ lies on a path; colouring it alternately gives $B\cap C=A'_1\cup A'_2$
with independent parts, and $B\subseteq(A'_1\cup\{z_2\})\cup(A'_2\cup\{z_1\})\in\cD$. If $C\subseteq A_1\cup A_2$ with
$A_i\in\cD_i$, colouring each $c$ by an $i$ with $c\in A_i$ properly $2$-colours an odd cycle, which is impossible. Apply
Lemma~\ref{lem:min}.
\end{proof}

The computation in Example~\ref{ex:common9} is complete as given, using the test after Corollary~\ref{cor:levels} with
$y\equiv1$ and $z=1$.

\begin{proof}[Proof of Proposition~\ref{prop:suff}]
For $B=\bigcup_iA_i\in\cD$ and $Q\in\bigcap_i\Pi_i$, $Q(B)\le\sum_iQ(A_i)\le\beta$, so such a $Q$ certifies $A$; apply
Theorem~\ref{thm:T1a}(a). In the special case, $Q\in\cP$ gives $Q(B)\le\beta$ on $\cD$, so $\cD\subseteq\{w\le\beta\}$, and the
hypothesis gives equality; apply Lemma~\ref{lem:reduction}.
\end{proof}

\begin{proof}[Proof of Proposition~\ref{prop:commonbound}]
If $\Omega=\bigcup_iA_i$ with $A_i\in\cD_i$, then $1\le\sum_iQ(A_i)\le\beta<1$ for $Q\in\cP$. Every $Q\in\cP$ satisfies
$Q(B)\le\beta$ on $\cD$; for (a) take $Q$ with $Q(A)=w(A)$ ($\cP$ is finite). For (b), write $h=|A|$ and let $Q_t=tQ+(1-t)U_A$
with $Q(A)=w(A)$. Then $Q_t(B)\le t\beta+(1-t)(1-1/h)=:a_t$ and $Q_t(A)=tw(A)+1-t$, so $Q_t(A)>a_t$ if and only if
$t<t_0=\frac{1/h}{1/h+\beta-w(A)}$. If $1-1/h\le\beta$, $U_A$ certifies at $1-1/h$ and $\alpha_A\le\beta$. Otherwise $a_t$ decreases
in $t$, so $\alpha_A\le a_{t_0}=\beta+(1-t_0)(1-1/h-\beta)$ with $1-t_0=\frac{\beta-w(A)}{\beta-w(A)+1/h}$. In
Example~\ref{ex:common9}, $\beta=\tfrac{10}{21}$, $w(A)=\tfrac9{21}$, $|A|=3$, and the bound equals $\tfrac12=\alpha_A$.
\end{proof}

\begin{proof}[Proof of Proposition~\ref{prop:uniform}]
$\cD_i=\{|S|\le j_i\}$, and unions of such sets are the sets of size at most $\min(J,m)$; $J\le\lfloor\beta m\rfloor<m$. If
$J\ge1$, $U$ certifies every $(J+1)$-set at level $J/m$, and if $Q(B)\le a$ for every $J$-set $B$, averaging over all $J$-sets
gives $a\ge J/m$. If $J=0$, $\cD=\{\emptyset\}$ and $\delta_\omega$ certifies $\{\omega\}$ at every level.
\end{proof}

\begin{proof}[Proof of Proposition~\ref{prop:rotation}]
\emph{Step 1.} $Q^1_x(B)=\varepsilon(\one_B(x)+\one_B(x+\theta))+(1-2\varepsilon)\one_B(z_1)$ and $1-2\varepsilon>\varepsilon$ give
$\cD_1=\{B:z_1\notin B,\ \nexists x\text{ with }x,x+\theta\in B\}$, and similarly $\cD_2$. By \citet*[Theorem~2(i),
Corollary~1]{LMW}, which hold on any measurable space, $\rho_1\square\rho_2=I_\cD$ with $\cD=\cD_1\oplus\cD_2$.

\emph{Step 2 ($\Omega'\setminus U\in\cD$ for every nonempty open arc $U\subseteq\T$).} Every orbit $\{x-n\theta\}_{n\ge0}$ is dense
(Kronecker), so $\{U+n\theta\}_{n\ge0}$ is an open cover of the compact $\T$ and $\T=\bigcup_{n=0}^N(U+n\theta)$ for some $N$. The
function $n(x)=\min\{n\ge0:x-n\theta\in U\}$ is Borel, and if $x,x+\theta\in\T\setminus U$ then $n(x+\theta)=n(x)+1$. Put
$A_1=\{x\in\T\setminus U:n(x)\text{ odd}\}\cup\{z_2\}$ and $A_2=\{x\in\T\setminus U:n(x)\text{ even}\}\cup\{z_1\}$; then
$A_i\in\cD_i$ and $A_1\cup A_2=\Omega'\setminus U$.

\emph{Step 3 ($\Omega'\notin\cD$; no set containing $\T$ is in $\cD$).} Suppose $\T\subseteq A_1\cup A_2$ with $A_i\in\cD_i$ and let
$C=A_1\cap\T$. For each $x$, $x$ and $x+\theta$ are not both in $C$ (definition of $\cD_1$) and not both outside $C$ (else both in
$A_2$). So $\one_C(x+\theta)=1-\one_C(x)$, hence $C$ is invariant under the irrational rotation by $2\theta$ and
$\lambda(C)\in\{0,1\}$ by ergodicity \citep[Theorem~1.8]{Walters1982}; but $\lambda(\T\setminus C)=\lambda(C-\theta)=\lambda(C)$
gives $\lambda(C)=\tfrac12$. So $\Omega'\notin\cD$ and $I_\cD$ is finite \citep*[Remark~2]{LMW}.

\emph{Step 4.} If $I_\cD=\rho_{\cP,\alpha}$ and $Q\in\cP$, then for $B\in\cD$, $I_\cD(\one_B)=0$ while $\VaR^Q_\alpha(\one_B)=1$
whenever $Q(B)>\alpha$ (or $\ge\alpha$ in the strict convention); so $Q(B)\le\alpha$. Take $K>1/(1-\alpha)$ disjoint nonempty
open arcs $U_1,\dots,U_K$; by Step~2, $Q(U_k)\ge1-\alpha$, so $1\ge K(1-\alpha)>1$. Only finite additivity is used.

\emph{Not closed from below.} Fix $x\in\T$ and open arcs $U_j$ containing $x$ and shrinking to $\{x\}$; by Step~2,
$\Omega'\setminus U_j\in\cD$, and these sets increase to $\Omega'\setminus\{x\}$. Suppose $\T\setminus\{x\}\subseteq A_1\cup A_2$
with $A_i\in\cD_i$ and $C=A_1\cap\T$. The argument of Step~3 gives $\one_C(y+\theta)=1-\one_C(y)$ for all $y\notin\{x,x-\theta\}$,
hence $\one_C(y+2\theta)=\one_C(y)$ outside a finite set. So $C$ is invariant under the rotation by $2\theta$ up to a
Lebesgue-null set, and ergodicity (which applies to sets invariant up to null sets) gives $\lambda(C)\in\{0,1\}$, while
$\lambda(\T\setminus C)=\lambda(C-\theta)=\lambda(C)$ gives $\lambda(C)=\tfrac12$. So $\Omega'\setminus\{x\}\notin\cD$.

\emph{Last claim.} If $x>\min_\T X$, $\{X<x\}\cap\T$ contains an open arc $U$, so $\{X\ge x\}\subseteq\Omega'\setminus U\in\cD$; if
$x\le\min_\T X$, $\{X\ge x\}\supseteq\T$, and no such set is in $\cD$ by Step~3.
\end{proof}

\begin{proof}[Proof of Proposition~\ref{prop:countable}]
Since $\alpha_2\le\tfrac12\le(j-1)/j$, $t_j\le1$ and each $Q_j$ is a probability. $\delta_\omega(S)\le\alpha_1<1$ forces
$\omega\notin S$, so $\cD_1=\{S:S\subseteq Z\}$. For $\cD_2$, $\delta_{z_j}(S)\le\alpha_2$ forces $S\cap Z=\emptyset$, and then
$Q_j(S)=t_j|S\cap B_j|/j\le\alpha_2$ if and only if $|S\cap B_j|\le j-1$. Hence $\cD=\{S:S\not\supseteq B_j\ \forall j\}$ and
$\Omega\notin\cD$. If $S^i\uparrow S$ with $S^i\in\cD$ and $S\supseteq B_j$, the finite set $B_j$ lies in some $S^i$; so $\cD$ is
closed from below. Suppose $\cP$ represents the inf-convolution at level $\gamma$. As in Step~4 above, $Q(S)\le\gamma$ for
$Q\in\cP$ and $S\in\cD$. Fix $j$; some $Q\in\cP$ has $r=Q(B_j)>\gamma$. For each $l$ let $b_l\in B_l$ have least $Q$-mass and
$S^*=Z\cup\bigcup_l(B_l\setminus\{b_l\})\in\cD$. By countable additivity and $|B_l|\ge2$,
$\gamma\ge Q(S^*)\ge\tfrac{j-1}jr+\tfrac12(1-r)\ge\tfrac12+\gamma(\tfrac12-\tfrac1j)$, so $\gamma\ge j/(j+2)$ for every $j$, a
contradiction.
\end{proof}

\begin{proof}[Proof of Proposition~\ref{prop:closed}]
Let $B^j\uparrow B$ with $B^j\in\cD$; since the $\cD_i$ are downsets we may write $B^j=A^j_1\sqcup\dots\sqcup A^j_n$ with disjoint
$A^j_i\in\cD_i$. Let $\nu=\sum_i\sum_{Q\in\cP_i}Q$, a finite measure dominating every prior.

\emph{Step 1 (fractional limit).} The vectors $(\one_{A^j_1},\dots,\one_{A^j_n})$ lie in a product of unit balls of
$L^\infty(\nu)=L^1(\nu)^*$, which is weak-$*$ compact (Banach--Alaoglu); let $(f_1,\dots,f_n)$ be a cluster point. Then $f_i\ge0$,
$\sum_if_i=\one_B$ $\nu$-a.e., and $\int f_i\,dQ\le\alpha_i$ for $Q\in\cP_i$.

\emph{Step 2 (atoms).} Write $\Omega=\Omega_c\sqcup\bigsqcup_kE_k$ with $E_k$ the (countably many) $\nu$-atoms and $\nu$ atomless on
$\Omega_c$. On an atom, $\int_{E_k}\one_{A^j_i}d\nu\in\{0,\nu(E_k)\}$, so $f_i\in\{0,1\}$ a.e.\ on $E_k$; if $E_k\cap B$ is not
$\nu$-null, exactly one index $i(k)$ has $f_{i(k)}=1$ a.e.\ on $E_k$, and $E_k\cap B$ is put into $A_{i(k)}$.

\emph{Step 3 (atomless part).} Let $B_c=B\cap\Omega_c$. We claim: for every measurable $E\subseteq\Omega_c$ and measurable $f_1,\dots,f_n\ge0$ with
$\sum_if_i=1$ on $E$, there is a measurable partition $E=G_1\sqcup\dots\sqcup G_n$ with $Q(G_i)=\int_Ef_i\,dQ$ for every prior
$Q$ and every $i$; we apply it with $E=B_c$, and below write $B_c$ for $E$.
Induction on $n$: let $F=1-f_n$ and $\varphi_i=f_i/F$ on $\{F>0\}$, $\varphi_i=0$ elsewhere ($i<n$). We use Lyapunov's
convexity theorem in the form: for a finite-dimensional atomless countably additive vector measure $\mu$ and every
measurable $0\le g\le1$ there is a measurable $G$ with $\mu(G)=\int g\,d\mu$. Applied to the atomless vector measure
$E\mapsto(Q(E),\int_E\varphi_i\,dQ)_{Q,i<n}$ on $B_c$ and $g=F$, it gives $G\subseteq B_c$ with $Q(G)=\int_{B_c}F\,dQ$ and $\int_G\varphi_i\,dQ=\int_{B_c}f_i\,dQ$ for all priors $Q$ and $i<n$. Put $G_n=B_c\setminus G$;
since $Q(G\cap\{F=0\})=0$ for all priors (summing $\int_G\varphi_i\,dQ=\int_{B_c}f_i\,dQ$ over $i<n$ gives
$Q(G\cap\{F>0\})=\int_{B_c}F\,dQ=Q(G)$), the $\varphi_i$ sum to $1$ on $G$ outside a $\nu$-null set (set $\varphi_1=1$ there),
and the induction hypothesis splits $G$.

\emph{Step 4 (assembly).} Change the $f_i$ on a $\nu$-null subset of $B_c$ so that they are nonnegative and sum to $1$
everywhere on $B_c$ (Step~1 gives this only $\nu$-a.e.); this changes no integral $\int f_i\,dQ$. Apply Step~3 to these
functions. Let $A_i$ be the union of $G_i$ and the $E_k\cap B$ with $i(k)=i$. The remainder
$B\setminus\bigcup_iA_i$ is $\nu$-null, hence null for every prior; add it to $A_1$. Then $\bigcup_iA_i=B$ and, for $Q\in\cP_i$,
$Q(A_i)=\int_Bf_i\,dQ\le\alpha_i$. So $A_i\in\cD_i$ and $B\in\cD$.
\end{proof}
\section{Computer-assisted parts}\label{app:comp}

All computations are in exact rational arithmetic (Python, \texttt{fractions.Fraction}); no claim in the paper rests on
floating-point arithmetic. The full list of runs and counts is in Section~\ref{S-sec:Scomp} of the online
supplement.

\emph{Method.} Linear programmes are solved by a two-phase simplex method over the rationals. Every reported value is backed
by a certificate that can be checked independently of the solver: a \emph{primal witness} (a rational probability vector and a
level, checked against every set of the null family, not only the maximal ones), which bounds $\alpha_A$ or $c_G$ from above;
and a \emph{dual certificate} (rational weights $y_B\ge0$ on null sets and bonuses $z\ge0$, checked coordinatewise to satisfy
$\sum_By_B\one_B\ge\one_\Omega+\sum_Az_A\one_A$), which bounds them from below by Lemma~\ref{lem:groups}(c). The principal
computations were repeated with a second, independently written implementation, with no disagreement.

\emph{What is computer-assisted in the main text.}
\begin{itemize}[nosep]
\item Examples~\ref{ex:T1m5} and~\ref{ex:T1m4}: the counts over all null families with $m\le5$ ($1,4,18,166,7579$
families for $m=1,\dots,5$).
\item Proposition~\ref{prop:nonmono}: in (b), $\alpha^*=\tfrac35$, its non-attainment, $k=3$ on $(\tfrac35,\tfrac58)$ and $k=2$ on
$(\tfrac58,1)$ except at $\tfrac34$; in (c), $\alpha^*=\tfrac35$, its non-attainment and $k=4$ on $(\tfrac35,\tfrac58)$; the absence of a decrease for $m\le5$ ($3,8,28,208$ classes up to relabelling); and the $112$
classes on six states with at most three minimal non-null sets.
\item Proposition~\ref{prop:cex7} and the remark after it: the equality $\kappa(A)=\tfrac75$ for the three sets $1234xy$
(not needed for the statement), and ``weighted $\Rightarrow k(v,\alpha^*+)=1$'' for $m\le6$.
\item Example~\ref{ex:common9} and Table~\ref{tab:counter}: the exact level sets $\Lambda(\cD)$, via a primal witness for every
minimal non-null set ($112$ sets in Example~\ref{ex:common9}).
\end{itemize}

\clearpage
\setcounter{section}{0}
\renewcommand{\thesection}{S\arabic{section}}
\renewcommand{\theHsection}{S\arabic{section}}
\begin{center}
{\Large Online supplement}\\[1ex]
{\large to ``Choquet quantiles: minimal axioms, worst-case representations and risk sharing''}
\end{center}
\addcontentsline{toc}{section}{Online supplement}

\noindent References of the form ``Theorem~4.1'' point to the main paper; items of this supplement are numbered S1.1,
S1.2, and so on.

\section{Further results on the number of priors}\label{S-sec:Spriors}

This section contains the proof of Proposition~\ref{prop:cex7}, the evidence on the size of the smallest weighted
failures, and the value of $k(v,\alpha)$ for levels close to $1$. Notation is that of Section~\ref{sec:finite} of the
main text.

\begin{proof}[Proof of Proposition~\ref{prop:cex7}]
\emph{$\cM$.} A set with at most one weight-$9$ state weighs at most $21<30$; with exactly two it needs weight $12$ from the
states $1,2,3,4$, hence all four; with all three it needs one more state of weight $5$. This gives the five sets.
\emph{No single prior at $\alpha\le\tfrac{11}{15}$.} The five null sets $23456,13457,23457,13467,12567$ (each of weight $29$)
with weights $\tfrac1{11}(4,2,2,4,5)$ cover the states with $\tfrac1{11}(11,11,12,12,13,13,13)
=\one_\Omega+\tfrac1{11}(\one_{3567}+\one_{4567})$; the value is $\tfrac{17}{11}-\tfrac2{11}=\tfrac{15}{11}$, so
$c_\cM\ge\tfrac{11}{15}$ by Lemma~\ref{lem:groups}(c), and $\alpha=\tfrac{11}{15}$ itself is excluded because the
inequalities on $\cM$ must be strict. \emph{One prior on $(\tfrac{11}{15},\tfrac45)$.} $Q=\tfrac1{15}(1,1,2,2,3,3,3)$ gives
mass at least $\tfrac{11}{15}$ to every $A\in\cM$ and at most $\tfrac{11}{15}$ to every null set (the complement of a null set
has weight at least $10$ and hence $Q$-mass at least $\tfrac4{15}$), so $c_\cM=\tfrac{11}{15}$. $Q=\mu/39$ witnesses
$\tfrac34\in F_\cM$. $Q=\tfrac15(0,0,1,1,1,1,1)$ gives $d_\cM\ge\tfrac45$. For the upper end, by Lemma~\ref{lem:groups}(e) with
$H$ generated by $(1\,2)$, $(3\,4)$ and the permutations of $\{5,6,7\}$, take $Q=(a,a,c,c,e,e,e)$ with $2a+2c+3e=1$ and write
$\varepsilon=1-\alpha$. Strictness on $123456$ gives $e<\varepsilon$, and on $3567$ gives $2a+c<\varepsilon$; so
$1<2a+2(\varepsilon-2a)+3\varepsilon\le5\varepsilon$, i.e.\ $\alpha<\tfrac45$. Hence $F_\cM=(\tfrac{11}{15},\tfrac45)$.
\emph{$\alpha^*=\tfrac8{11}$.} For $A=3567$, the null sets $23456,13457,23457,12367,13467,12567$ (of various weights) with weights
$(\tfrac38,\tfrac14,\tfrac18,\tfrac18,\tfrac14,\tfrac38)$ and $z=\tfrac18$ are feasible for $(D_A)$ with value $\tfrac{11}8$, and
$\tfrac1{11}(1,1,2,1,2,2,2)$ attains the closed level $\tfrac8{11}$; for $4567$ exchange states $3$ and $4$. Every set of six states has weight at least
$30$, so null sets have at most five states; the uniform prior therefore gives every null set mass at most $\tfrac57$ and each
of the three sets $1234xy$ mass $\tfrac67$, so $c_{\{A\}}\le\tfrac57$ for them (equality holds; computer-assisted,
Section~\ref{S-sec:Scomp}). Hence $\alpha^*=\tfrac8{11}$. Since $\alpha_0\le\tfrac57<\tfrac8{11}$, $\alpha^*$ is not attained (Lemma~\ref{lem:groups}(b)). \emph{Two priors.}
$P_1=\tfrac1{100}(8,8,19,8,19,19,19)$ and $P_2=\tfrac1{100}(8,8,8,19,19,19,19)$ give every null set mass at most
$\tfrac{73}{100}$, $P_1(3567)=P_2(4567)=\tfrac{76}{100}$, and $P_1(1234xy)=\tfrac{81}{100}$; so $k(v,\tfrac{73}{100})=2$. More
generally, $G_1=\{3567\}\cup\{1234xy\}$ ($\hat G_1=\{3\}$) has $c_{G_1}=\tfrac8{11}$ (the prior $\tfrac1{11}(1,1,2,1,2,2,2)$ gives
$\tfrac9{11}$ to each $1234xy$), $F_{G_1}\ne\emptyset$ ($\mu/39$ at $\tfrac34$), so $F_{G_1}=(\tfrac8{11},1)$; the same holds for
$G_2=\{4567\}$. Hence $k\le2$ on $(\tfrac8{11},1)$, and $k=2$ outside $F_\cM$.
\end{proof}

\begin{remark}[size of the smallest failures]\label{S-rem:weighted_small}
Computer-assisted (exact rational LP, Section~\ref{S-sec:Scomp}): ``weighted $\Rightarrow k(v,\alpha^*+)=1$'' holds
for every $v$ with $m\le5$ (all classes), and for all $1111$ weighted classes with $m=6$; for $m=6$ the completeness of
the list of classes rests on the count $1111$ agreeing with the published number of threshold functions up to
permutation. So the smallest failures have $m=7$. Two further failures at $m=7$ are the weights $(2,2,2,5,5,6,6)$ with
non-null sets $\{\mu\ge11\}$ ($\alpha^*=\tfrac13<c_\cM=\tfrac6{17}$) and $(1,1,1,4,4,6,6)$ with $\{\mu\ge16\}$
($\alpha^*=\tfrac9{14}<c_\cM=\tfrac{11}{17}$). With the quota lowered by one ($\{\mu\ge29\}$ in
Proposition~\ref{prop:cex7}, $\{\mu\ge10\}$ in the first of these) the property holds.
\end{remark}

\begin{theorem}[levels near one]\label{S-thm:iii}
Let $\fG_\infty=\{G\subseteq\cM:\ G\ne\emptyset,\ \bigcap G\ne\emptyset,\ G\text{ separable}\}$ (separability as in
Lemma~\ref{lem:groups}(d)) and
\[
k_\infty(v)=\min\{r:\ \cM=G_1\cup\dots\cup G_r,\ G_j\in\fG_\infty\}.
\]
There is $\bar\alpha<1$ with $k(v,\alpha)=k_\infty(v)$ for all $\alpha\in(\bar\alpha,1)$; one may take
$\bar\alpha=\max\big(\{c_G:G\in\fG_\infty\}\cup\{\sup F_G:F_G\ne\emptyset,\ \bigcap G=\emptyset\}\big)$. Moreover
\[
\max\{\codim(v),\ \tau(\cD)\}\le k_\infty(v)\le|\cM|,\qquad \tau(\cD)=m-\max\{|B|:B\in\cD\},
\]
where $\tau(\cD)$ is the least size of a set meeting every minimal non-null set. Since $\cD$ and each contraction $\cD/\hat G$
are generated by $\cM$, $k_\infty$ is a function of $\cM$ alone; it is a linear-programming-checkable cover number, not a
closed formula.
\end{theorem}

\begin{proof}[Proof of Theorem~\ref{S-thm:iii}]
Singletons lie in $\fG_\infty$ ($\cD/A=\emptyset$ since $A\notin\cD$), so $k_\infty\le|\cM|$. By Lemma~\ref{lem:groups}(d),
bundles with empty intersection have $\sup F_G\le1-1/|G|<1$, and $G\in\fG_\infty$ implies $F_G\supseteq(c_G,1)$. So
$\fF(\alpha)=\fG_\infty$ for $\alpha>\bar\alpha$, and Lemma~\ref{lem:groups}(a) applies. The bound by $\codim(v)$ is
Proposition~\ref{prop:i}(c). Each $G\in\fG_\infty$ lies in a star $\{A:t\in A\}$; $r$ bundles yield $r$ points meeting every
$A\in\cM$, whose complement is null, so $r\ge m-\max_{B\in\cD}|B|$.
\end{proof}

\begin{example}\label{S-ex:near1}
(a) $m=3$, $\cM=\{12,13,23\}$: two distinct minimal non-null sets always have a null intersection, yet $k=2$ near $1$,
using the bundles $\{12,13\}$ ($\hat G=\{1\}$, $\cD/\hat G=\{\emptyset\}$) and $\{23\}$. (b) $m=3$, $\cM=\{12,23\}$ is weighted
(weights $\mu=(1,2,1)$ and $\cD=\{\mu\le2\}$), and $k=1$ near $1$, e.g.\
$Q=(\tfrac3{40},\tfrac{34}{40},\tfrac3{40})$ at $\alpha=\tfrac9{10}$. (c) $m=5$, $\cM=\{123,145\}$: $\tau(\cD)=1$ but
$k_\infty=2$; with $\hat G=\{1\}$ the contraction contains $24$ and $35$, and $\one_{23}+\one_{45}=\one_{24}+\one_{35}$ blocks
separation.
\end{example}

\begin{proof}[Proof of Example~\ref{S-ex:near1}]
(a) $\{12,13\}$ has $\hat G=\{1\}$ and $\cD/\hat G=\{\emptyset\}$ (since $12,13\notin\cD$), so it is separable with $\nu=\one$; $\{23\}$ is
a singleton. $k\ge2$ near $1$ because $12,13,23$ have empty intersection. (b) $Q$ gives $\tfrac{34}{40}$ to $2$ and
$\tfrac6{40}$ to $13$, and $\tfrac{37}{40}$ to $12$ and $23$. (c) A cover by one bundle would need the bundle $\cM$ itself, whose
contraction at $\hat G=\{1\}$ contains $24$ and $35$; a separating $\nu$ would give $\nu(23)>\nu(24)$, $\nu(23)>\nu(35)$,
$\nu(45)>\nu(24)$, $\nu(45)>\nu(35)$, contradicting $\nu(23)+\nu(45)=\nu(24)+\nu(35)$.
\end{proof}

\section{Further risk-sharing examples}\label{S-sec:Ssharing}

This section contains further finite examples for Section~\ref{sec:counter} of the main text and the likelihood-ratio
case.

\begin{example}[path; the gap tends to one]\label{S-ex:path}
Let $m\ge3$, $0<\varepsilon<1/m$ and $n=m-1$ agents; agent $i$ has the single prior $P_i$ with
$P_i(i)=P_i(i+1)=\varepsilon$ and mass $(1-2\varepsilon)/(m-2)>\varepsilon$ on every other state, and $\alpha_i=\varepsilon$.
Then $\cD_i=\{\emptyset,\{i\},\{i+1\}\}$, a set is in $\cD$ if and only if its states can be assigned injectively to
``edges'' $\{i,i+1\}$ containing them, so $\cD$ consists of the proper subsets and $\Lambda(\cD)=[1-1/m,1)$, while
$\beta=(m-1)\varepsilon$. So $\alpha^*(\cD)-\beta=(m-1)(1/m-\varepsilon)$, which tends to $1$ as $m\to\infty$ and
$\varepsilon\to0$, with $m-1$ agents.
\end{example}

\begin{proof}[Proof of Example~\ref{S-ex:path}]
$\Omega\setminus\{j\}$ is assigned by $i\mapsto\{i,i+1\}$ for $i<j$ and $i\mapsto\{i-1,i\}$ for $i>j$, while $\Omega$ has $m$
states and there are $m-1$ edges; apply Lemma~\ref{lem:min}.
\end{proof}

\begin{example}[common single prior; seven states]\label{S-ex:common7}
(a) \emph{Boundary failure.} States $a_1,a_2,a_3$ of mass $\tfrac3{15}$ and $b_1,b_2,b_3,b_4$ of masses
$\tfrac1{15},\tfrac2{15},\tfrac2{15},\tfrac1{15}$; $\cP_1=\cP_2=\{P\}$, $\alpha_1=\tfrac1{15}$, $\alpha_2=\tfrac8{15}$, so
$\beta=\tfrac35$. Then $A=\{a_1,a_2,a_3\}\notin\cD$ while $P(A)=\beta$, and the null sets
$\{b_1\}\cup\{a_2,a_3,b_2\}$, $\{b_1\}\cup\{a_1,a_3,b_3\}$, $\{b_4\}\cup\{a_1,a_3,b_2\}$, $\{b_4\}\cup\{a_1,a_2,b_3\}$ with
weights $(\tfrac23,\tfrac13,\tfrac13,\tfrac23)$ cover each $b$ once and each $a$ $\tfrac43$ times; so certification at $a$ needs $a>\tfrac35$. Computer-assisted: $\Lambda(\cD)=(\tfrac35,1)$; the level $\beta$ is the endpoint and is not
attained.

(b) \emph{Strict failure.} States $s_1,a_1,s_2,s_3,a_2,s_4,a_3$ with masses $(3,7,3,3,7,6,7)/36$;
$\cP_1=\cP_2=\{P\}$, $\alpha_1=\tfrac3{36}$, $\alpha_2=\tfrac{20}{36}$, so $\beta=\tfrac{23}{36}$. Agent 1 can absorb only
one of $s_1,s_2,s_3$, so $A=\{a_1,a_2,a_3\}\notin\cD$ although $P(A)<\beta$. The six null sets
$\{s_1,a_1,s_2,s_3,a_2\}$, $\{a_1,s_2,a_2,s_4\}$, $\{s_1,a_1,s_2,s_3,a_3\}$, $\{s_1,s_2,s_3,a_2,a_3\}$, $\{s_1,a_1,s_4,a_3\}$,
$\{s_3,a_2,s_4,a_3\}$ (each of mass $\tfrac{23}{36}$, split as $\tfrac3{36}+\tfrac{20}{36}$) with weights
$(\tfrac29,\tfrac13,\tfrac29,\tfrac29,\tfrac13,\tfrac13)$ cover every $s_j$ once and every $a_j$ $\tfrac{10}9$ times; so
certification at $a$ needs $1+\tfrac a9<\tfrac53a$, i.e.\ $a>\tfrac9{14}>\beta$. Computer-assisted:
$\Lambda(\cD)=(\tfrac9{14},1)$.
\end{example}

\begin{example}[smallest denominators]\label{S-ex:small7}
Five ``light'' states $u_1,\dots,u_5$, two ``heavy'' states $h_1,h_2$, one common prior $P$, and $A=\{h_1,h_2\}$.
(a) $P(u_j)=\tfrac2{16}$, $P(h_j)=\tfrac3{16}$, $\alpha_1=\tfrac2{16}$, $\alpha_2=\tfrac5{16}$, $\beta=\tfrac7{16}$.
The twenty sets $\{h_j,u_a,u_b\}$ lie in $\cD$ and $A\notin\cD$. If $Q(B)\le\gamma$ on $\cD$, summing over the
twenty sets gives $10Q(A)+8(1-Q(A))\le20\gamma$, i.e.\ $Q(A)\le10\gamma-4$, which is $\le\gamma$ if and only if
$\gamma\le\tfrac49$. So $\beta=\tfrac7{16}<\tfrac49$ fails strictly. (b) $P(u_j)=\tfrac19$, $P(h_j)=\tfrac29$,
$\alpha_1=\tfrac19$, $\alpha_2=\tfrac39$, $\beta=\tfrac49$: the same argument shows that $\beta$ fails at the boundary.
Computer-assisted: $\Lambda(\cD)=(\tfrac49,1)$ in both cases. In an exhaustive exact search over two agents with a common prior with positive integer weights of total at most
$16$ on seven states, levels at subset sums (the least level for each $\cD_i$) and classes up to relabelling, (a) is the only
strict failure.
\end{example}

\begin{remark}[six states or fewer]\label{S-rem:six}
For a common single prior, exact searches with $m\le6$ (all priors with a given denominator, and all priors with
positive integer weights of a given total, with all critical levels; two and three agents; more than $55\,000$ instances,
not counting random instances; Section~\ref{S-sec:Scomp}) found no
failure of the level $\beta$. This is evidence, not a proof.
\end{remark}

\begin{proposition}[likelihood-ratio sets]\label{S-prop:LR}
Let $P$ be a probability on a measurable space and, as in \citet[Section~8.1]{LiuMaoWangWei2022},
$\mathcal L_\lambda=\{Q\ll P:\ dQ/dP\le1/\lambda\}$ for $\lambda\in(0,1]$. Let $\cP_i=\mathcal L_{\lambda_i}$, $\gamma=\sum_i\lambda_i\alpha_i$
and $\bar\lambda=\gamma/\beta\in(0,1]$ (with $\beta<1$).
\begin{enumerate}[label=(\alph*),nosep]
\item $\sup_{Q\in\mathcal L_\lambda}Q(S)=\min(P(S)/\lambda,1)$ for every event $S$, hence $\rho_{\mathcal L_\lambda,\alpha}=\VaR^P_{\lambda\alpha}$.
\item If $P$ is atomless, then $\infconv_i\rho_{\mathcal L_{\lambda_i},\alpha_i}=\VaR^P_\gamma=\rho_{\mathcal L_{\bar\lambda},\beta}$.
\item On a finite $\Omega$, $\cD$ is the common-single-prior family with levels $\lambda_i\alpha_i$, so the level $\beta$ can
fail (take $\lambda_i=1$ in Example~\ref{ex:common9}, Example~\ref{S-ex:common7} and Example~\ref{S-ex:small7}).
\end{enumerate}
\end{proposition}

Part (a) and the first equality in (b) are essentially \citet[Corollary~2]{LiuMaoWangWei2022}, combined with
\citet[Corollary~2]{EmbrechtsLiuWang2018}; see also \citet[Propositions~7 and~10(ii)]{LiuSchied2025}, who extend this to two-sided likelihood-ratio sets and heterogeneous reference measures. The only new point is the representation at level $\beta$ with parameter
$\bar\lambda$. Part (b) is an analogue of question (Q3) of the main text for infinite sets of priors; (Q3) itself concerns finite
sets of priors.

\begin{proof}[Proof of Proposition~\ref{S-prop:LR}]
(a) $Q(S)\le P(S)/\lambda$ and $Q(S)\le1$. Attainment: if $P(S)\le\lambda$ and $P(S^c)>0$, take
$dQ/dP=\lambda^{-1}\one_S+c\one_{S^c}$ with $c=(1-P(S)/\lambda)/P(S^c)\in[0,1/\lambda]$; if $P(S^c)=0$, then $\lambda=1$ and $Q=P$;
if $P(S)>\lambda$, take $dQ/dP=\one_S/P(S)$. By Lemma~\ref{lem:reduction}(a), $\rho_{\mathcal L_\lambda,\alpha}=I_\cD$ with
$\cD=\{S:\min(P(S)/\lambda,1)\le\alpha\}=\{S:P(S)\le\lambda\alpha\}$. (b) For atomless $P$, the inf-convolution of
$\VaR^P_{\gamma_i}$ with $\sum_i\gamma_i<1$ is $\VaR^P_{\sum_i\gamma_i}$ \citep[Corollary~2]{EmbrechtsLiuWang2018}; apply it with
$\gamma_i=\lambda_i\alpha_i$, and (a) with $\lambda=\bar\lambda$, $\alpha=\beta$. (c) follows from (a).
\end{proof}

\section{Computations}\label{S-sec:Scomp}

All computations are in exact rational arithmetic (Python, \texttt{fractions.Fraction}); no claim in the paper rests on
floating-point arithmetic.

\subsection{Method and certificates}

Linear programmes are solved by a two-phase simplex method over the rationals. Every reported value is backed by a
certificate that can be checked by hand or by a few lines of code, independently of the solver:
\begin{itemize}[nosep]
\item a \emph{primal witness}: a rational probability vector $Q$ and a level $a$, checked against every set of the null family
(not only the maximal ones) to show $Q(B)\le a$ and $Q(A)\ge a$ (or $>a$), which bounds $\alpha_A$ or $c_G$ from above;
\item a \emph{dual certificate}: rational weights $y_B\ge0$ on null sets and bonuses $z\ge0$, checked coordinatewise to satisfy
$\sum_By_B\one_B\ge\one_\Omega+\sum_Az_A\one_A$, which bounds $\alpha_A$ or $c_G$ from below by weak duality
(Lemma~\ref{lem:groups}(c)); for exclusion of a closed endpoint, a certificate with some $z_A>0$.
\end{itemize}
Where a floating-point solver was used to \emph{find} candidates (screens at $m=6,7$ in Section~\ref{S-sec:Scomp}), each
reported instance was re-certified exactly on the support of the floating-point solution; dropping constraints can only lower
a minimum or raise a margin, so these certificates are rigorous. The principal computations were repeated with a second,
independently written implementation (exact linear programming by vertex enumeration or by a separate rational simplex), with
no disagreement.

\subsection{Levels on finite spaces (main text, Section~\ref{sec:levels_finite})}

All null families on $m=1,\dots,5$ states
were enumerated ($1,4,18,166,7579$ families; these are the Dedekind numbers minus $2$). For every family and every
$A\in\cM$: the independent primal value $\alpha_A$ equals $1/\kappa(A)$; $1<\kappa(A)\le\tau^*$; infeasibility of $(D_A)$
coincides with $\tau^*=\infty$; Lemma~\ref{lem:endpoint} holds ($33\,274$ tests); conditions (C1), (C2) and the direct test
``$\alpha^*>0$ and all margins positive at $\alpha^*$'' agree, and attainment implies $\alpha^*=1/\tau^*$; the predicted
interval agrees with direct representability tests on a grid of levels plus $\alpha^*$ and $0.99\alpha^*$ ($56\,272$ level
tests); one maximiser per $A$ in $\cP_\alpha(\cD)$ reproduces $\cD$ exactly ($18\,483$ reconstructions); and for $m\le4$,
$\sup_Q\VaR^Q_\alpha(X)=I_v(X)$ on random integer $X$ ($4\,760$ comparisons). There were no failures.

\begin{center}
\begin{tabular}{rrrrrr}
\toprule
$m$ & null families & not covering & $\alpha^*>0$ & $\alpha^*$ attained & $\min_A\kappa(A)<\tau^*$\\
\midrule
1 & 1 & 1 & 0 & 0 & 0\\
2 & 4 & 3 & 1 & 1 & 0\\
3 & 18 & 10 & 8 & 8 & 0\\
4 & 166 & 53 & 113 & 89 & 0\\
5 & 7579 & 686 & 6893 & 2849 & 660\\
\bottomrule
\end{tabular}
\end{center}
A second implementation reproduced the rows $m\le4$ exactly, including the $24$ families at $m=4$ whose endpoint is excluded
although $\min_A\kappa(A)=\tau^*$ (Example~\ref{ex:T1m4}), and checked the full definition
$\sup_{Q\in\cP_\alpha(\cD)}\VaR^Q_\alpha(X)=I_v(X)$ on all $X\in\{0,1,2\}^m$ at $\alpha=\alpha^*$.

\subsection{Number of priors (main text, Section~\ref{sec:priors})}

\emph{Profiles.} For a null family, the interval $[c_G,d_G]$ of every bundle is computed exactly; $k(v,\cdot)$ is evaluated at
every point of $\{c_G,d_G\}\cap(\alpha^*,1)$ and at every midpoint between consecutive such points, the least cover being found
by dynamic programming over subsets of $\cM$. By Proposition~\ref{prop:i}(a) this determines $k$ on $(\alpha^*,1)$.

\emph{Exhaustive classes.} All null families with $m=2,3,4,5$ up to relabelling ($3,8,28,208$ classes): no decrease of
$k(v,\cdot)$; $4$ classes at $m=5$ have a late bundle; $\alpha^*$ is attained in $1,4,17,92$ classes and then
$k(v,\alpha^*)=k(v,\alpha^*+)$; ``$k(v,\alpha^*+)=1\iff\cD$ weighted'' holds in all classes ($3,8,25,117$ weighted classes). A
second implementation, which certifies each decision ``$\alpha\in F_G$'' by a primal witness or a dual certificate, reproduced
these counts and the profiles of Proposition~\ref{prop:nonmono}(a) ($131$ levels, $2495$ certified decisions) and
Proposition~\ref{prop:cex7} ($145$ levels, $1861$ certified decisions). For $m=6$ with at most three minimal non-null sets ($112$
classes) the only decrease is Proposition~\ref{prop:nonmono}(b).

\emph{Weighted families at $m=6$.} All $1111$ classes of weighted null families with $m=6$ (collected from integer weights; the
count agrees with OEIS A000617 minus the two trivial classes) satisfy $c_\cM=\alpha^*$, hence $k(v,\alpha^*+)=1$.

\emph{Proposition~\ref{prop:nonmono}(b),(c).} The full profiles stated there; $k$ at $\tfrac58$ and $\tfrac34$ also by enumeration of all
set partitions of $\cM$; the representing priors checked against all $64$ subsets, and $\sup_j\VaR^{Q_j}_\alpha(X)=I_v(X)$ on
all $X\in\{0,1,2\}^6$.

\emph{Proposition~\ref{prop:cex7}.} The certificates in the proof, and $\kappa(A)=\tfrac75$ for the three sets $1234xy$; the priors
at $\tfrac{73}{100}$ and $\tfrac34$ checked against all $128$ subsets. The quota-$29$ control ($\cD=\{\mu\le28\}$) has
$\alpha^*=\tfrac23$ attained and $k=1$ on $[\tfrac23,\tfrac34]$.

\emph{Theorem~\ref{S-thm:iii}.} Over all $8+28+208=244$ classes with $m=3,4,5$, $k_\infty$ agrees with the exact profile near $1$,
and the criterion ``$d_G=1\iff\bigcap G\ne\emptyset$ and $G$ separable'' holds for all $12\,056$ bundles.

\subsection{Risk sharing (main text, Section~\ref{sec:sharing})}

\emph{Level sets of the common-prior examples.} The failures at level $\beta$ are proved in the text. The upper bounds
$\alpha_{A'}\le\alpha^*$ for all minimal non-null sets $A'$ are certified by exact rational primal witnesses, each checked
against every set of $\cD$: $112$ sets (Example~\ref{ex:common9}), $10$ and $10$ sets (Example~\ref{S-ex:common7}(a),(b)), $26$ and
$22$ sets (Example~\ref{S-ex:small7}(a),(b)). A second implementation pinned every $\alpha_{A'}$ by a primal witness and a dual
certificate and confirmed $\Lambda(\cD)=(\tfrac12,1)$, $(\tfrac35,1)$, $(\tfrac9{14},1)$; it also checked by brute force over
integer allocations that the inf-convolution in Example~\ref{ex:3pt} equals $\min X$ on random $X$.

\emph{Random search.} $400$ random instances per cell, $m\in\{3,4,5\}$, $n\in\{2,3\}$, one to three rational priors per agent,
levels at critical values. Failures of the level $\beta$ among finite-valued instances: general sets $25$ of $1818$; single priors
$137$ of $1022$; common sets of priors $0$ of $2398$; common single prior $0$ of $2399$. The direct test (positive margins at
$\beta$ and exact reconstruction of $\cD$) agreed with the prediction from $(\alpha^*,\text{attainment})$ in $7637$ of $7637$
instances.

\emph{Common single prior, $m\le6$.} Exhaustive grids (all priors with a given denominator $d$ up to permutation, $n\le3$, all
tuples of critical levels with $\beta<1$): the pairs $(m,d)$ equal to $(3,6)$, $(3,10)$, $(4,6)$, $(4,8)$, $(4,12)$, $(5,10)$, $(5,12)$ and $(6,10)$, with
$21$, $92$, $41$, $141$, $696$, $600$, $1479$ and $815$ instances; common pairs of priors with $d=8$ and $m=3,4,5$: $569,1494,2402$ instances. A second
search over integer weights with total $N$: two agents, $m\le6$, $N\le16$ ($13\,361$ instances); $m=6$, $N=17,\dots,22$ ($38\,609$);
three agents, $m\le6$, $N\le12$ ($2\,862$). No failure was found. This is not a proof for real-valued priors.

\emph{Seven states.} The second search, exhaustive for two agents, $m=7$ and $N\le16$, found Example~\ref{S-ex:small7}(a) as the only
strict failure, and Example~\ref{S-ex:small7}(b) as the smallest-denominator boundary failure. Examples~\ref{S-ex:common7}(a),(b)
were located by searches that included floating-point screening, and were certified exactly.

\emph{Proposition~\ref{prop:commonbound}.} The bound held for all $2140$ minimal non-null sets in $1314$ random common-prior
instances (a test of the proof, not part of it).

\subsection{Main text, Sections~\ref{sec:axioms} and~\ref{sec:general}}

These checks test the proofs on finite grids and are not part of them. \emph{Theorem~\ref{thm:T4}}:
for every set function $v$ on $2^{[m]}$ with $v(\emptyset)=0$, $v(\Omega)=1$ and $m\le4$ ($4$, $64$, $16\,384$ functions), the
monotone ones give maps satisfying (T), (M$^\pm$) on a grid of functions and constants, and for the non-monotone ones the
witness of Step~2 has no admissible value; the three maps of Proposition~\ref{prop:indep} satisfy exactly the claimed axioms on
$9477$ grid pairs. A separate exact constraint search over all maps on grid functions found exactly the Choquet quantiles ($4$
for $m=2$, $18$ for $m=3$). \emph{Theorem~\ref{thm:T5}}: all capacities on three points with values in
quarters ($1884$), thirds ($571$) and sixths ($11\,998$), and $300$ random capacities on four points; a second implementation
working from the definitions confirmed the quarter-valued case ($1884$). \emph{Section~\ref{sec:general}}: finite linear-programming checks of Lemma~\ref{lem:LP} ($3000$ random programmes) and of the finite
certificate in Proposition~\ref{prop:examples_fa}(ii) ($540$ programmes).

\end{document}